\documentclass[a4paper, 12pt]{article}
\usepackage{graphicx}
\usepackage{color}

\newcommand{\blind}{0}

\usepackage{amsmath, amssymb, amsthm, ascmac, authblk, bm, booktabs, caption, comment, enumerate, latexsym, lscape, longtable, mathabx, mathrsfs, mathtools, multirow, natbib, newtxtext, psfrag, setspace, subcaption, thmtools, paralist, enumitem}
\usepackage{tabularx}
\usepackage[figuresright]{rotating}
\usepackage[stable]{footmisc}
\definecolor{mycolor}{cmyk}{0.85, 0.21, 0, 0.06}
\usepackage[colorlinks=true, linkcolor=mycolor, filecolor=mycolor, urlcolor=mycolor, citecolor=mycolor, backref = page, driverfallback=dvipdfmx]{hyperref}
\usepackage[margin = 2.3cm]{geometry}
\usepackage{chngcntr}

\usepackage{xr}
\usepackage{clipboard}

\renewcommand{\hat}{\widehat}
\allowdisplaybreaks[1]

\theoremstyle{definition}

\newtheorem{assumption}{Assumption}
\newtheorem{definition}{Definition}
\newtheorem{corollary}{Corollary}

\newtheorem{proposition}{Proposition}

\declaretheorem[style=definition]{remark}

\numberwithin{equation}{section}

\newcommand*\diff{\mathop{}\!\mathrm{d}}

\def\spacingset#1{\renewcommand{\baselinestretch}%
{#1}\small\normalsize} \spacingset{1}

\begin{document}

\if0\blind
{
  \title{\bf An Equilibrium Analysis on China's Higher Education Market under Admission Uncertainty}
  \author{Lei Qin$^{*,\,\dagger}$\vspace{-0.35cm}\\
    Faculty of International Economic Studies, University of Niigata Prefecture\\
    and \\
    Xiwen Tang$^{*,\,\ddagger}$\\
    School of Liberal Arts and Sciences, Musashi University\\
    }
  \maketitle

  \makeatletter
  \renewcommand\@makefntext[1]{\noindent\@thefnmark.\ #1}
  \makeatother

  \vspace{-1em}
  \renewcommand{\thefootnote}{\fnsymbol{footnote}}
  \footnotetext[1]{These authors contributed equally to this work and are listed in alphabetical order.}
  \footnotetext[2]{\textbf{Corresponding author.} Lei Qin, Faculty of International Economic Studies, University of Niigata Prefecture, 471 Ebigase, Higashi-ku, Niigata, 950-8680, Japan. Email \href{mailto:qinlei6d@unii.ac.jp}{qinlei6d@unii.ac.jp}.}
  \footnotetext[3]{Xiwen Tang, 1-26-1 Toyotama-kami, Nerima-ku, Tokyo, 176-8534, Japan. Email \href{mailto:tang.xiwen.66e@gmail.com}{tang.xiwen.66e@gmail.com}.}
  \renewcommand{\thefootnote}{\arabic{footnote}}
  \maketitle
} \fi

\bigskip 
\begin{abstract}
    We develop a structural equilibrium model of China’s higher education market under admission uncertainty. 
    Before the National College Entrance Exam (NCEE), heterogeneous students choose educational investment and their optimal NCEE scores by comparing university-specific subjective expected utilities. 
    These utilities combine university attributes, including educational resources and reputation, with subjective admission probabilities formed from historical admission information. 
    After observing their NCEE scores, students treat university guidance cutoffs as score-eligibility signals and apply only to universities whose cutoffs do not exceed their scores. 
    Guidance cutoffs evolve through a bidirectional t{\^a}tonnement. 
    Vacancy leads to a lower cutoff, while excess proposal demand leads to an upward adjustment bounded by the realized admission cutoff. 
    Equilibrium is a fixed point of this cutoff-adjustment map. 
    For a simplified version of the model, we establish equilibrium existence and uniqueness, with uniquely determined enrollment composition and welfare despite possible vacancies. 
    We construct a fully simulated student population using distributional assumptions and aggregate provincial data. 
    We first estimate score-generation and school-preference primitives from aggregate score distributions, and then solve the centralized application-and-admission equilibrium conditional on those estimates. 

    The empirical results show that the model reproduces the broad patterns of provincial NCEE score distributions, while simulated admission cutoffs exhibit positive rank correlations with observed cutoffs within provinces. 
    Enrollment welfare displays substantial income-related inequality even among students with the same latent ability, with disparities persisting at high ability levels in some markets. 
    Counterfactual entry of a 500-seat local Project 211 university increases aggregate enrollment welfare in all five Science-track markets, primarily through the reallocation of existing first-tier admissions, with additional first-tier assignments in Henan and Hubei. 
\end{abstract}

\noindent%

\bigskip

\noindent%
\vfill

\newpage

\doublespacing

\maketitle

\bibliographystyle{tandfx}

\section{Introduction} \label{sec:introduction}

The National College Entrance Exam (NCEE, or \textit{Gaokao}) score and university\footnote{This paper uses the terminology `university' and `college' interchangeably, referring to the 4-year undergraduate level higher education division. } placement in China are widely regarded as indicators of the students' intellectual level, social mobility, and future earning potential. 
Thus, the NCEE is of paramount consideration in households' educational decision-making. 
To achieve a competitive NCEE score, prospective students need to spend enormous time and effort, and their households often provide substantial financial support for tutoring and other educational expenses. 
On the other hand, China's Ministry of Education (MOE) determines NCEE-related policies, including provincial admission quotas for all universities. 
These policies directly affect the students' application, university selectiveness, and enrollment equilibrium outcome. 
The number of NCEE candidates rose from 9.42 million to 13.35 million between 2015 and 2025. 
It means that the NCEE policies affect the educational planning and resource allocation of approximately 10 million households each year, as well as China's human capital accumulation and NCEE-related educational industries. 

This paper investigates student behavior, admission outcomes, and income inequality in test score acquirement and enrollment outcome in China's higher education market, with a particular focus on elite universities, that is, the Project 211 universities. 
We address the following research questions: 
(\romannumeral1) How do prospective students determine their NCEE scores? 
(\romannumeral2) How do prospective students choose which universities to apply to? 
(\romannumeral3) How do realized cutoffs reflect students' demands under limited university capacities? 
(\romannumeral4) To what extent does income affect NCEE score determination and enrollment outcome? 

To address these questions, we develop an equilibrium model of China’s higher education market. 
On the demand side, prospective students are heterogeneous in household income, innate ability, and university-specific tastes. 
Students invest in education to attain an NCEE score, with the required investment depending on the target score and individual innate ability. 
When determining their target scores, students use subjective admission beliefs formed from historical information. 
After observing their scores, students construct application portfolios based on the university guidance cutoffs assumed in the model. 

On the supply side, each university is given an exogenous capacity. 
After the NCEE test,  it announces a guidance cutoff that determines score eligibility. 
Guidance cutoffs adjust to proposal demand and realized admissions. 
A university with vacant seats lowers its guidance cutoff to expand the eligible pool, whereas a university facing excess proposal demand raises its guidance cutoff subject to its realized admission cutoff. 

The model comprises three stages. 
First, students choose their optimal NCEE scores under admission uncertainty. 
After observing their scores and current guidance cutoffs, they construct finite portfolios of score-eligible universities. 
Then, the sequential CP mechanism determines admissions, while guidance cutoffs adjust to proposal demand and capacity. 
We estimate the score-formation parameters from provincial score distributions and subsequently compute the application-and-admission equilibrium. 

Detailed student-level data on household characteristics, examination scores, and university application portfolios are difficult to obtain in China. 
Thus, we construct a fully simulated student population, using distributional assumptions for latent ability, household income, and university-specific preferences, together with aggregate provincial data for population calibration and structural parameter estimation. 
This approach allows us to analyze individual score choices, university applications, and admission outcomes within a unified structural framework, and to evaluate income-related welfare differences and policy counterfactuals without observing individual application histories. 
Despite the absence of student-level observations, the simulated NCEE score distributions reproduce the main patterns of the observed provincial distributions with relatively small fitting errors, as shown in Subsection \ref{subsec:first_estimation}. 

Due to the institutional separation between score formation and centralized allocation, we separate estimation from numerical equilibrium computation. 
The first step estimation matches each province-track simulated NCEE score distribution to its empirical counterpart. 
Based on those estimates, the second step numerical equilibrium solves the application-and-admission equilibrium through a guidance cutoff t{\^a}tonnement. 

\textbf{Related literature.}
This paper directly builds on \citet*{mun2026accessibility}, who establish an equilibrium model of Japan’s higher education market. 
A central feature of \citet*{mun2026accessibility} is the distinction between latent ability and endogenous test scores. 
The latent ability is an innate endowment, whereas the test score is an endogenous variable that is obtained by the student's utility maximization problem. 
This distinction permits educational investment and score formation to respond to student endowments and anticipated admissions. 

Departing from \cite{mun2026accessibility}, this paper makes three additional contributions. 
First, we introduce admission uncertainty into the pre-examination score-investment problem. 
Students form subjective admission beliefs from historical cutoffs before the NCEE test. 
After the NCEE test and acquiring their scores, they use current guidance cutoffs as hard score-eligibility signals. 

Second, we model the guidance cutoff as a price-like threshold that adjusts to proposal demand and capacity. 
Vacancy pushes the cutoff downward, whereas a filled university raises guidance cutoff toward its realized admission cutoff. 
Thus, the equilibrium is generated by a cutoff t{\^a}tonnement. 
We further establish existence and uniqueness in a simplified setting, showing that equilibrium enrollment and student composition are uniquely determined even when some universities have vacant seats. 

Third, this paper further investigates the role of household income in NCEE score determination and university enrollment outcomes. 
By incorporating income heterogeneity into the score-investment problem, we examine how household financial resources, together with student ability and preferences, shape optimal examination scores. 
We then conduct within-province welfare analysis to assess how these differences translate into welfare disparities across income groups. 
Counterfactual simulations further examine how changes in the admission environment affect enrollment outcomes and the distribution of student welfare. 

This paper relates to college application and admission under uncertainty \citep*{chade2014student, fu2014equilibrium}. 
\citet*{chade2014student} develop a decentralized Bayesian model in which students choose application portfolios under application costs and uncertain college evaluations, while colleges set admission standards. 
\citet*{fu2014equilibrium} estimates a structural equilibrium model that jointly determines tuition, applications, admissions, and enrollment, and examines capacity and admission-information counterfactuals. 
Unlike these decentralized models, this paper combines endogenous NCEE score determination with centralized CP admission and relies primarily on aggregate provincial distributions and university-level data. 

This paper relates to the realm of higher education market literature \citep*{epple2006admission, epple2017general, mun2026accessibility}.
To our knowledge, \citet*{epple2006admission} is the first to use a continuum to represent the prospective students, that are heterogeneous with respect to their family income and ability level.
Under the framework of this ability-income coordinate, the application, admission, and enrollment decisions of heterogeneous students and hierarchical colleges in the higher education market can be analyzed. 
This ability-income coordinate is adopted by \citet*{epple2017general} and \citet*{mun2026accessibility}. 

We examine student application portfolios under the CP mechanism. 
\citet*{chen2017chinese} show that CP is more stable and less manipulable than the Immediate Acceptance (IA) mechanism, while \citet*{chen2019chinese} provide experimental evidence on preference reporting. 
\citet*{bo2018admission} find that the transition from IA to CP reduces student--college mismatch. 

The cutoff representation also relates to the supply-and-demand approach to matching markets. 
\citet{azevedo2016supply} interpret admission cutoffs as price-like objects and characterize stable assignments through supply and demand. 
\citet{westkamp2025tatonnement} studies iterative cutoff adjustment in response to demand-capacity imbalance and shows why moderate adjustment is important for convergence and cycling. 
The proposed model of this paper differs by incorporating finite application portfolios and sequential CP proposal demand. 

Evidence on the role of household resources in examination performance is mixed. 
Using student data from Jinan, \citet{zhang2013gaokaotutoring} and \citet{zhangzhou2017gaokaospending} find no statistically significant average NCEE score effects of private tutoring or household education expenditure, although the effects vary across student groups. 
Admission incentives can affect educational investment. 
\citet{zhao2026placebased} find that reserved seats at selective universities encouraged educational investment and increased college attendance in targeted rural areas. 
\citet{li2024englishrequirement} show that English listening requirements widened rural--urban disparities in college access, while \citet{liu2011earlyaid} find that early financial-aid commitments influenced college choices without detectable changes in exam scores. 

Evidence on college applications suggests that knowing one's NCEE score does not eliminate admission uncertainty. 
\citet{chenjiangkesten2020reform} find that parallel-admission reforms encouraged longer application lists and more ambitious first choices. 
\citet{liqiu2025heuristics} document conservative application behavior just below ten-point score thresholds. 
Meanwhile, \citet{ye2024precisepredictions} and \citet{kang2026informationaccess} show that better information about admission prospects can improve student--college matching and access to more selective universities. 

Another strand examines unequal access to elite universities and its economic consequences. 
\citet{li2015unequalaccess} document substantial urban--rural disparities in Project~211 admissions, while \citet{jia2021examcutoff} find that crossing the elite-tier eligibility cutoff increases elite college attendance and first-job wages. 
\citet{jia2025elitesocialmobility} find that elite college attendance is associated with higher income ranks, although intergenerational income-rank persistence remains. 
Structural analyses of admission quotas further highlight distributional tradeoffs. 
\citet{pu2020poolingquotas} find that pooling provincial quotas can increase aggregate student welfare while reducing welfare in some provinces, whereas \citet{yang2026spatialseats} shows that nationwide merit-based allocation can increase aggregate human capital at the cost of greater regional inequality in college access. 

\textbf{Outline.} The remainder of the paper is organized as follows. 
Section \ref{sec:model} constructs the equilibrium model of China’s higher education market under uncertainty. 
Section \ref{sec:data} introduces the data used in empirical analysis. 
Section \ref{sec:empirical} discusses the model fit and empirical findings. 
Section \ref{sec:welfare_equilibrium} examines income-related inequality in enrollment benefits within province-track markets. 
Section \ref{sec:counterfactual} evaluates the effects of adding a local Project 211 university within each province-track market.
Appendix \ref{ap:sec:background} describes the institutional background of China’s higher education system. 

\section{The Model} \label{sec:model}

Throughout this paper, we use uppercase letters (e.g., $A$) to refer to random variables, and the lowercase letters (e.g., $a$) to refer to their realizations or non-random variables such as symbols of region $i$ and university $n$. 
In addition, script letters (e.g., $\mathscr{A}$) represent the support of random variables or the range of non-random variables. 
Denote $\sup{\mathscr{A}}$ and $\inf{\mathscr{A}}$ the supremum (or maximum value) and the infimum (or minimum value) of $\mathscr{A}$, respectively. 

\subsection{The Pre-application Stage} \label{subsec:preapplication}

In this subsection, we introduce the students' status before they make application decisions. 
Specifically, we describe the students' preferences and the joint distribution of ability, income, and preference type, and how they decide their NCEE score. 

\subsubsection{Preferences and technologies} \label{subsubsec:preference}

We assume that each prospective student in region $i$ seeking higher education comes from an independent household. 
Following \cite{mun2026accessibility}, we assume that latent ability $A$ in the underlying student population follows the same distribution across regions. 
Students are endowed with income $Y$, whose distribution is different across regions. 
In addition, students are assigned a preference type $S$, capturing heterogeneity in preferences across universities. 

Each student obtains utility $u(C, \varphi_n)$ from consumption $C$ and from enrollment in university $n$, where $\varphi_n$ summarizes the university characteristics relevant for enrollment utility. 

The household's budget constraint is as follows.
\begin{equation}
    Y = C + H(G | A),
    \label{eq:budget_constraint}
\end{equation}
where $H(G | A)$ is the education investment to achieve an NCEE score $G$ for a student endowed with $A$.
We assume that the education investment cannot exceed the household income: 
\begin{equation}
    Y - H(G | A) \geq 0. 
    \label{eq:npg}
\end{equation}

We suppose that the $H(G | A)$ is lower when $A$ is higher. 
We further assume that $H(G | A)$ is continuous and monotonically increasing in $G$ at all points of $A$ with increasing marginal cost. 
\begin{gather*}
    \frac{\partial H(G | A)}{\partial G} > 0 \quad \text{and} \quad \frac{\partial^2 H(G | A)}{\partial G^2} > 0 \quad \text{for all } A \in \mathscr{A}.
\end{gather*}
Using Equation \eqref{eq:budget_constraint} to substitute $C$ in the utility function, and further assuming that the utility is quasi-linear in consumption, we have the enrollment utility $u_n$ of a student of type $(A, Y, S = s)$ from enrolling in university $n$, as follows. 
\begin{equation}
    \label{eq:utility_quasi_linear}
    u_n = Y - H(G | A) + \phi(\varphi_n) + \varepsilon_{sn},
\end{equation}
where $\phi(\cdot)$ is a generic function of $\varphi_n$ that reflects the enrollment utility gain of university $n$, and $\varepsilon_{sn}$ the individual preference component of a student of type $s$ towards university $n$. 
Define $v_{sn}$ as the university-specific enrollment value. 
\begin{equation}
    \label{eq:student_school_value}
    v_{sn} = \phi_n + \varepsilon_{sn}, 
\end{equation}
where $\phi_n \equiv \phi(\varphi_n)$. 

\subsubsection{Ability, income, and student type distribution} \label{subsubsec:ability_distribution}

We assume that $A$, $Y$, and $S$ are independently distributed. 
Let $f_U (u)$ denote the density or probability mass function of a generic random variable $U$ at a point $u$. 
Assuming independence, we have 
\begin{gather*}
    f_{A, Y, S} (a, y, s) = f_{A} (a) f_{Y} (y) f_{S} (s).
\end{gather*}

We normalize latent ability using an IQ-type scale and assume a normal distribution with location $100$ and scale $15$, truncated to $[50,150]$. 
Thus, $A \sim \mathrm{TN}(100, 15, 50, 150)$. 

We define prospective NCEE students as the top proportion $\beta \in (0,1)$ admitted to regular high schools through the High School Entrance Examination (HSEE, or \textit{Zhongkao}). 
Assuming that HSEE scores increase monotonically with $A$, this selects the upper $\beta$ tail of the underlying ability distribution. 
Together with the independence of $A$ and $Y$, the observed $\beta$ determines the joint distribution of prospective students. 
Appendix \ref{ap:subsec:ay:a_solely} provides the derivation, while Appendix \ref{ap:subsec:ay:ay_jointly} considers selection depending jointly on $A$ and $Y$. 
 
Household income $Y$ is approximated by a generalized beta distribution of the second kind (GB2). 
We divide the distribution into 20 equal-probability intervals, each with probability $0.05$. 
The income level of each interval is represented by its conditional mean. 

Preference type $S$ indexes a complete vector of university-specific tastes, $(\varepsilon_{s1},\ldots,\varepsilon_{sN})$. 
We assume that $\varepsilon_{sn}$ is independently drawn from $\text{Normal}(0,25000^2)$. 
The simulation uses 100 fixed taste vectors, each with probability $0.01$, and the same set of taste vectors is used for every ability-income cell within a market.
These draws remain fixed throughout all stages. 

\subsubsection{The universities} \label{subsubsec:universities}

In this paper, we treat Project 211 universities as separate alternatives with university-specific capacities and guidance cutoffs. 
Each Project 211 university is indexed by a unique label $n$. 
Its capacity (the maximum number of students it can admit) is denoted by $k_n$, which is assumed to be exogenous (determined by the government). 
For each province, a small set of influential local non-Project 211 universities is preserved as separate alternatives and treated in the same manner as Project 211 universities. 
These institutions represent province-specific competitors near the lower or even middle portion of the first-tier market. 
All remaining non-Project 211 first-tier universities, second-tier universities, and third-tier universities are aggregated into three synthetic universities. 
We assume that these three synthetic universities have infinite capacities. 
Besides, their admission cutoffs are deterministic. 
The cutoffs for the synthetic non-Project 211 first-tier and second-tier universities are the first-tier cutoff and second-tier cutoff, respectively, while the synthetic third-tier university is considered open-admission (i.e., without a cutoff). 
The data-based classification rule is reported in Appendix \ref{ap:subsec:local_influential}. 

\subsubsection{NCEE Score determination} \label{subsubsec:score_determination}

\noindent Students determine their NCEE scores to maximize their subjective expected utility (SEU), based on the previous year's realized admission cutoffs. 
Let $I_{-1}$ denote the historical admission information of the previous year, including all universities' cutoffs. 
\begin{equation}
    \label{eq:historical_information}
    I_{-1} = \left\{ g_{-1,n} \right\}_{n \in \mathscr{N}},
\end{equation}
where $g_{-1,n}$ is the realized admission cutoff of university $n$ in the previous year. 
The subjective probability (SP) is defined as follows: 
\begin{equation}
    \label{eq:pre_ncee_sp}
    \mathbb{P}_{n} (G) \coloneqq \mathbb{P} \{ D(n) = 1 | G, I_{-1} \},
\end{equation}
where $D(n)$ is the indicator of whether a student is admitted by university $n$.
Then, the SEU is defined as follows: 
\begin{equation}
    \label{eq:pre_ncee_seu_formula}
    \mathbb{E}_{n} (G) \coloneqq Y - H(G | A) + v_{sn} \cdot \mathbb{P}_{n} (G).
\end{equation}

The optimal NCEE score of a student endowed with $(A,Y, S)$, denoted $G^* (A,Y, S)$ or simply $G^*$, is given by
\begin{equation}
    \label{eq:ncee_score}
    G^* (A,Y, S) = \arg \max_{G \in \mathscr{G}} \max_{n \in \mathscr{N}} \mathbb{E}_{n} (G). 
\end{equation}
For each feasible score $G$, the inner maximization in Equation \eqref{eq:ncee_score} takes the upper envelope of university-specific SEU over the university set $\mathscr{N}$. 

The NCEE score distribution of all students is generated after all students determine their $G^*$. 
We hereafter focus on students whose realized NCEE scores are at or above the first-tier cutoff. 

\subsection{The Application Stage} \label{subsec:application_stage}

At the beginning of this stage, students observe their NCEE scores and the guidance cutoffs announced for the current application market. 
We focus on students in the first-tier applicant pool. 

We formulate the students' response to the guidance cutoffs in the following assumption. 
\begin{assumption}[Score eligible set]
\label{ass:score_eligible}
Students apply only to universities whose guidance cutoffs are no higher than their NCEE scores. 
Let $\mathscr{E} (\mathbf{q})$ denote the score-eligible set of a student given the guidance cutoff vector $\mathbf{q}$. 
Then 
\begin{equation}
    \label{eq:score_eligible_set}
    n \in \mathscr{E} (\mathbf{q}) \quad \text{iff} \quad G^* \geq q_n. 
\end{equation}
\end{assumption}

\begin{remark}
\label{rm:guidance_cutoff}
The guidance cutoffs in our model differ from actual NCEE admission practices in two respects.
First, we assume that all students know the guidance cutoffs of all universities, whereas such information is not fully available in practice.
Second, the guidance cutoffs are adjusted through a t{\^a}tonnement process, as described in Subsection \ref{subsec:equilibrium}, which does not take place in the actual admission system.
Appendix \ref{ap:subsec:guidance_cutoff_practice} describes the institutional practices in more detail.
\end{remark}

When constructing portfolios, we assume that the students follow a
\textit{truncation of true preference strategy}, described as follows. 
\begin{assumption}[Truncation of true preferences]
\label{ass:truncation}
Let $\Pi = (W_1, \dots, W_{m^{\max}})$ denote the ordered portfolio of a student, where $W_m$ is the university in position $m$, $j^{\max}$ is the maximum allowed portfolio length, and $m^{\max} \equiv \min \{ j^{\max}, |\mathscr{E}(\mathbf{q})| \}$. 
First, the student orders all score-eligible universities by $v_{sn} \cdot \mathbb{P}_{n} (G^*)$ and selects the first $m^{\max}$ universities to apply to. 
Then, the student reorders these $m^{\max}$ universities by $v_{sn}$ to construct $\Pi$. 
\end{assumption}

\begin{remark} 
\label{rm:truncation_strategy}
Assumption \ref{ass:truncation} is a behavioral restriction on portfolio construction. 
Conditional on the selected universities, ordering them by enrollment values is consistent with the CP priority determined by NCEE scores \citep{chen2017chinese, chen2019chinese}. 
See Appendix \ref{ap:subsec:cp} and \ref{ap:subsec:portfolio_manipulation} for further discussion of why portfolio manipulation under the CP mechanism has low returns. 
\end{remark}

\subsection{The Admission Stage} \label{subsec:admission_stage}

The government collects the ordered portfolios and implements sequential CP admission. 
Students are processed from the highest $G^*$ downward, with a fixed tie-breaking order for students with identical scores. 
For each student, the mechanism examines the universities in the submitted portfolio in order. 
The student makes a proposal when reaching a university and is admitted if a seat remains available. 
Otherwise, the student proceeds to the next listed university. 
Once admitted, the student leaves the procedure. 

For a guidance cutoff vector $\mathbf q$, let $\ell_n(\mathbf q)$ denote the proposal demand, that is, the total student mass that actually proposes to university $n$. 
This demand includes proposals that arrive after capacity has been exhausted and is distinct from the mass of students who merely list the university in their portfolios. 
Given university capacity $k_n$, realized enrollment is 
\begin{equation}
    \label{eq:realized_enrollment}
    e_n(\mathbf{q}) = \min \{ \ell_n(\mathbf{q}), k_n \}. 
\end{equation}

Let $\mu(a, y, s | \mathbf{q})$ denote a student's final first-tier CP assignment, with $\emptyset$ indicating no assignment. 
For a university with positive enrollment, the realized admission cutoff $g_n(\mathbf{q})$ is the lowest $G^*$ among its admitted students. 
Because students can propose to $n$ only when their scores meet its guidance cutoff, 
\begin{equation}
    \label{eq:q_below_realized_cutoff}
    q_n \leq g_n(\mathbf{q}) \qquad \text{whenever } e_n(\mathbf{q}) > 0. 
\end{equation}
A university has vacant seats when $e_n(\mathbf{q}) < k_n$. 

\subsection{The Equilibrium} \label{subsec:equilibrium}

The government adjusts guidance cutoffs in response to proposal demand, capacity, and realized admission cutoffs. 
We measure cutoff adjustments in rank space instead of score itself, because the number of applicants represented by one score point varies across markets and score ranges. 
Let $\rho(g)$ be the total simulated mass of applicants with $G^* \geq g$. 
On the discrete score grid, $\rho(g)$ is weakly decreasing, and hence its generalized inverse converts changes in eligible applicant mass into guidance cutoffs. 

At a current cutoff vector $\mathbf q$, the adjustment rule operates as follows. 
When $\ell_n(\mathbf{q}) < k_n$, the guidance cutoff decreases to expand the eligible applicant mass by the demand shortfall, subject to the university's admissible lower bound. 
When $\ell_n(\mathbf{q}) > k_n$, the cutoff increases to reduce the eligible applicant mass by the excess proposal demand, without exceeding the current realized admission cutoff. 
When $\ell_n(\mathbf{q}) = k_n$ and the realized admission cutoff exceeds the guidance cutoff by more than the cutoff-consistency tolerance $\tau_Q$, the guidance cutoff moves toward the realized cutoff. 
In all other cases, the cutoff remains unchanged. 
The target is converted from rank space to the feasible score grid, so a rank adjustment that does not cross the next feasible score may leave the cutoff unchanged. 

Let $\mathcal{T}(\mathbf{q})$ denote the resulting cutoff target, and write $\widetilde{\mathbf{q}} = \mathcal{T}(\mathbf{q})$. 
The equilibrium is defined as follows. 
\begin{definition}
\label{def:equi}
An equilibrium is a fixed point of the guidance-cutoff adjustment map satisfying 
\begin{equation}
    \label{eq:cutoff_fixed_point}
    \mathbf q^* = \mathcal{T}(\mathbf{q}^*). 
\end{equation}
\end{definition}

At a fixed point, a university with vacant seats has reached a cutoff that cannot be lowered further on the feasible grid, typically its admissible lower bound. 
For a university without vacant seats, the realized and guidance cutoffs are sufficiently close or the rank adjustment produces no further cutoff movement. 

We iterate the cutoff map and assess numerical convergence using the fixed-point gap 
\begin{equation}
    \label{eq:condition}
    \Delta_{\mathcal{T}}^{(k)} = \max_{n \in \mathscr{N}_{\mathrm{active}}} \left| \widetilde q_n^{(k)} - q_n^{(k)} \right| \leq \tau_{\mathcal{T}}, 
\end{equation}
where $\mathscr{N}_{\mathrm{active}}$ denotes the set of individually modeled universities whose guidance cutoffs are subject to adjustment, including Project 211 universities and selected local non-211 universities, but excluding synthetic alternatives and institutions with fixed cutoffs. 
The tolerance $\tau_{\mathcal{T}}$ determines numerical acceptance. 
Additional implementation details and convergence diagnostics are presented in Appendix \ref{ap:sec:numerical_equilibrium_diagnostics}. 

For the simplified version without computational tolerances, Proposition \ref{prop:equilibrium} and its corollaries establish the stated equilibrium and enrollment properties. 
Proofs are provided in Appendix \ref{ap:proof}. 

\begin{proposition}[Existence and uniqueness of equilibrium]
\label{prop:equilibrium}
Suppose that Assumptions \ref{ass:score_eligible} and \ref{ass:truncation} hold, 
$(A, Y, S)$ has finite support with fixed $G^*$ and positive divisible masses, and $\mathscr{N}$ is finite with fixed $k_n$ and $\phi_n$. 
Then there exists a unique $\mathbf q^*$ satisfying Definition 1, with uniquely determined $\mu(\cdot \mid \mathbf{q}^*)$ and $\ell_n(\mathbf{q}^*)$. 
\end{proposition}

\begin{corollary}[Equilibrium cutoff and capacity]
\label{coro:vacancy}
At equilibrium, an underfilled university has its guidance cutoff at the admissible lower bound, while 
\begin{equation*}
e_n(\mathbf{q}^*) = k_n \quad \Longrightarrow \quad q_n^* = g_n(\mathbf q^*). 
\end{equation*}
\end{corollary}

\begin{corollary}[Uniqueness of enrollment composition]
\label{coro:uniqueness}
Under Proposition 1, the enrollment of each university and the composition of admitted students by ability, income, and preference type are uniquely determined.
Consequently, conditional on the structural parameters, enrollment welfare is also uniquely determined.
\end{corollary}

\section{The Data} \label{sec:data}
We combine data on examination outcomes, household income, regional conditions, university characteristics, and admission outcomes in China over 2013--2018. 

\subsection{Student-related Data} \label{subsec:student}
\textbf{NCEE score distributions (\textit{yifen-yiduan} Tables).}
These annual provincial tables report examinee counts by NCEE score, separately for the Liberal and Art (\emph{wen-ke}) and Science (\emph{li-ke}) tracks. 
We collect the 2016--2018 tables from China Education Online (\textit{Zhongguo Jiaoyu Zaixian}), yielding 78,466 score-level records. 

\textbf{Provincial Admission Cutoffs.} 
Provinces set minimum score thresholds, known as tier lines, that determine eligibility to apply for universities in different tiers. 
Admission is divided into several tiers, first-tier (\emph{yi-ben}), second-tier (\emph{er-ben}), and vocational college (\emph{zhuan-ke}). 
For each tier, provinces also publish separate cutoffs for students in the Liberal and Art track and the Science track. 
Typically, first-tier cutoffs are much higher than second-tier cutoffs, showing that universities are divided into different levels of selectivity. 
We collect data for 2016 to 2018 similarly from China Education Online. 
The sample contains 851 province-year-track-tier observations. 

\subsection{Household and Regional Background} \label{subsec:household}

\textbf{High School Admission Rate.} 
This measures the share of junior high school graduates admitted to regular high schools in a given year. 
It captures the supply of secondary education and the opportunity for students to progress to the NCEE track. 
We use national province-level data for 2013-2014 covering all 31 mainland provincial-level units, for 62 province-year observations. 
The 2014 admission rate is assigned to the cohort entering high school in 2014 and sitting the 2017 NCEE. 

\textbf{Household Income Distribution.} 
Official province-level statistics report average disposable income and mean income within five equally sized household groups. 
The five income observations are conditional group means. 
We combine observed overall, urban, and rural means with reported group means, recover missing distributional shapes using a documented adjacent-year and regional donor hierarchy, and fit province-level GB2 approximations to the grouped conditional means. 
The resulting data cover all 31 mainland provincial-level units in 2016 and 2017. 
For structural simulation, each province-year distribution is represented by 20 equal-probability bins whose representative income is the within-bin conditional mean. 
The principal 2017 NCEE specification uses the 2016 income distribution. 

\textbf{Regional Prosperity (Economic Vitality).} 
To capture regional economic conditions, we collect annual GDP and per capita GDP at both the provincial and prefecture-level city scale. 
These indicators measure the overall size of the economy and the average level of economic activity. 

\subsection{University Capacity and Quality} \label{subsec:university}

\textbf{Minimum Admission Scores.} 
For each university, we collect the lowest admission score by province and track (the Liberal and Art track versus the Science track). 
These data reflect the competitiveness of each institution across provinces and cohorts. 
Information is sourced from universities' official undergraduate admissions websites for 2016 to 2018. 
The sample contains 17,028 university-province-year-track records. 

\textbf{Enrollment Plans and Realized Admissions.} 
We also collect the planned number of students to be admitted and the actual realized admissions for each university from 2016 to 2018. 
These are published annually in universities' \emph{Undergraduate Teaching Quality Reports}. 

\textbf{University Rankings.} 
We use the \emph{Shanghai Ranking of Chinese Universities} for 2016 to 2018 to measure institutional reputation and quality. 
The ranking, developed by the ShanghaiRanking Consultancy, covers all regular universities and is based on multiple dimensions, including teaching resources, academic disciplines, research output, talent development, and international influence. 
The sample contains 1,100 university-year records. 

\section{Empirical Results} \label{sec:empirical}

This section presents the first-step parameter estimates and the fit of simulated NCEE scores, followed by the application-and-admission equilibrium results for the Science Track of Beijing, Hebei, Henan, Hubei, and Guangdong. 
The functional forms are given in Appendix \ref{ap:sec:functional_form}. 

\subsection{Distribution of Estimated Parameters across Provinces} \label{subsec:parameter_distribution}

\begin{figure}[!t]
    \centering
    \includegraphics[width=\linewidth]{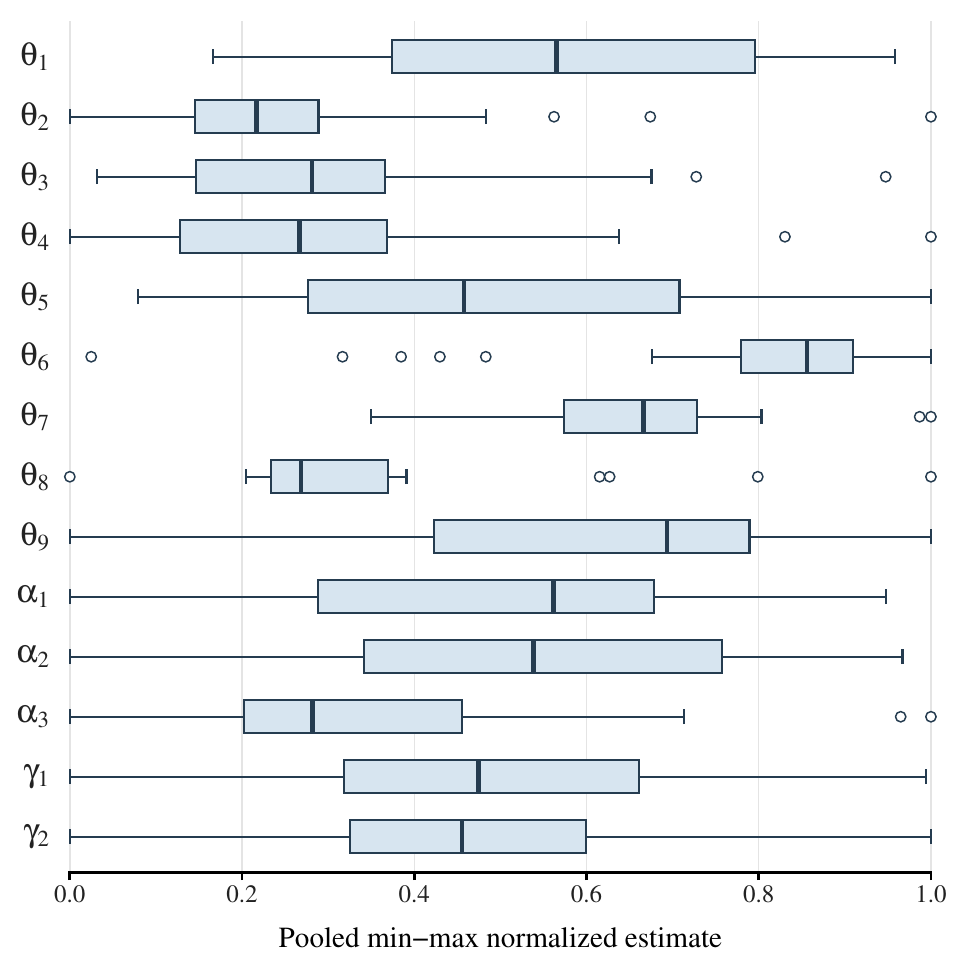}
    \captionsetup{font=normalsize,labelfont=normalsize, textfont=normalsize}
    \caption{
    Distribution of normalized parameter estimates across 25 provinces in the Science track. 
    Each box spans the interquartile range, the central line denotes the median, whiskers extend to observations within 1.5 times the interquartile range, and circles indicate outliers. 
    Parameters are normalized using extrema across all 50 province-track markets. 
    }
    \label{fig:stage1_parameters_science}
\end{figure}

Figure \ref{fig:stage1_parameters_science} shows the distributions of 14 first-step parameter estimates across 25 provinces in the Science track. 
The estimates comprise nine university-value coefficients, $\theta_1,\ldots,\theta_9$, three education-investment parameters, $\alpha_1,\alpha_2,\alpha_3$, and two subjective admission probability parameters, $\gamma_1,\gamma_2$. 
To compare their distributions on a common scale, we normalize each parameter using its minimum and maximum among all 50 province-track markets. 

In the Science track, the university-quality coefficient $\theta_1$, the Project 985 coefficient $\theta_5$, and the local-university coefficient $\theta_9$ exhibit relatively wide interquartile ranges. 
The C9 coefficient $\theta_6$ is concentrated toward the upper end of its normalized range, with several lower outliers. 
By contrast, $\theta_2$ and $\theta_8$ have more concentrated central distributions. 
The medians of the education-investment parameters $\alpha_1$ and $\alpha_2$ are near the middle of their respective ranges, with considerable variation across provinces, while $\alpha_3$ has a lower median. 
Both probability parameters, $\gamma_1$ and $\gamma_2$, have medians near the midpoint of their normalized ranges. 

The Liberal and Art estimates differ in the distribution of the Project 985, local-university, and education-investment coefficients. 
Detailed results appear in Appendix \ref{ap:subsec:liberal_parameters}. 

\subsubsection{Parameter Estimates and Identification Robustness}
\label{subsubsec:stage1_parameter_identification}

Table \ref{tab:stage1_estimates_science} reports the fourteen first-step Science-track estimates for the five provinces, together with conditional near-optimal intervals. 
The corresponding Liberal and Art estimates are presented in Appendix \ref{ap:subsec:liberal_estimates}. 
The nine university-value coefficients measure the quality, institutional-group, prosperity-gap, and local-university effects specified in Appendix \ref{ap:subsec:utility_function}. 
The remaining coefficients govern education investment and pre-NCEE admission probabilities. 
Writing $p_i = (\theta_i, \alpha_i, \gamma_i)$ for the parameter vector in province-track market $i$ and $\operatorname{RMSE}_i(p_i)$ for its CDF RMSE, the coordinatewise acceptance condition is 
\begin{equation}
    \mathscr C_{ij}(\tau) = \left\{ x \in [\ell_{ij}, u_{ij}] | \frac{\operatorname{RMSE}_i(x, \hat p_{i, -j})}{\operatorname{RMSE}_i(\hat p_i)} \leq 1 + \tau \right\}, 
    \qquad 
    \tau \in \{0.001, 0.0005\}, 
    \label{eq:stage1_coordinate_sensitivity}
\end{equation}
where $\hat p_i$ is the estimate value and $[\ell_{ij}, u_{ij}]$ is the estimation bound for coordinate $j$. 
Table \ref{tab:stage1_estimates_science} reports the locally connected values in $\mathscr{C}_{ij}(0.001)$ around $\hat p_{ij}$, holding the other thirteen coordinates fixed. 

\begin{landscape}
\begin{table}[!t]
\centering
\caption{First-step parameter estimates and 0.1\% near-optimal intervals for Science}
\label{tab:stage1_estimates_science}
\begingroup\normalsize
\setlength{\tabcolsep}{7pt}
\renewcommand{\arraystretch}{0.9}
\begin{tabular}{@{}lccccc@{}}
\toprule
Parameter & Beijing & Hebei & Henan & Hubei & Guangdong \\
\midrule
$\theta_{1}$ & \shortstack{$1.1212$\\$[1.1183, 1.1215]$} & \shortstack{$1.4676$\\$[1.4599, 1.6223]$} & \shortstack{$1.4149$\\$[1.4094, 1.5040]$} & \shortstack{$1.1491$\\$[1.1484, 1.1519]$} & \shortstack{$0.5197$\\$[0.5187, 0.5205]$} \\
$\theta_{2}$ & \shortstack{$1.4951$\\$[1.2677, 1.8008]$} & \shortstack{$3.3473$\\$[1.0000^{\dagger}, 7.6456]$} & \shortstack{$2.4679$\\$[1.8929, 2.7062]$} & \shortstack{$2.4429$\\$[2.4236, 2.5033]$} & \shortstack{$2.5316$\\$[2.5005, 3.4295]$} \\
$\theta_{3}$ & \shortstack{$3.6169$\\$[3.5327, 6.9131]$} & \shortstack{$3.9962$\\$[1.0000^{\dagger}, 8.2941]$} & \shortstack{$5.6661$\\$[5.0862, 15.0000^{\dagger}]$} & \shortstack{$5.9409$\\$[5.9011, 6.3565]$} & \shortstack{$6.1497$\\$[6.1165, 6.6665]$} \\
$\theta_{4}$ & \shortstack{$4.1092$\\$[4.0249, 6.1414]$} & \shortstack{$10.3093$\\$[9.9669, 20.0000^{\dagger}]$} & \shortstack{$5.5750$\\$[2.6050, 7.2181]$} & \shortstack{$6.3378$\\$[6.2405, 6.7345]$} & \shortstack{$5.8659$\\$[2.8700, 5.9964]$} \\
$\theta_{5}$ & \shortstack{$12.3807$\\$[12.2678, 13.2076]$} & \shortstack{$11.1458$\\$[10.7962, 21.9755]$} & \shortstack{$12.2925$\\$[9.9791, 12.9092]$} & \shortstack{$15.9746$\\$[15.7530, 16.3164]$} & \shortstack{$8.2653$\\$[1.0000^{\dagger}, 8.7341]$} \\
$\theta_{6}$ & \shortstack{$8.4252$\\$[7.8633, 8.4762]$} & \shortstack{$7.4166$\\$[6.8205, 10.0000^{\dagger}]$} & \shortstack{$7.9569$\\$[0.0000^{\dagger}, 9.2398]$} & \shortstack{$8.0315$\\$[0.0000^{\dagger}, 8.7557]$} & \shortstack{$6.6561$\\$[0.0000^{\dagger}, 8.7376]$} \\
$\theta_{7}$ & \shortstack{$8.5187$\\$[7.6533, 8.7226]$} & \shortstack{$7.1267$\\$[6.5308, 10.0000^{\dagger}]$} & \shortstack{$7.2821$\\$[0.0000^{\dagger}, 10.0000^{\dagger}]$} & \shortstack{$8.5637$\\$[0.0000^{\dagger}, 10.0000^{\dagger}]$} & \shortstack{$8.2996$\\$[0.0000^{\dagger}, 10.0000^{\dagger}]$} \\
$\theta_{8}$ & \shortstack{$0.0990$\\$[0.0921, 0.1098]$} & \shortstack{$0.0818$\\$[0.0704, 0.4330]$} & \shortstack{$0.0984$\\$[0.0000^{\dagger}, 0.1025]$} & \shortstack{$0.1472$\\$[0.0000^{\dagger}, 0.1568]$} & \shortstack{$0.1136$\\$[0.0759, 0.1141]$} \\
$\theta_{9}$ & \shortstack{$4.9219$\\$[4.8310, 4.9398]$} & \shortstack{$5.7678$\\$[-12.0000^{\dagger}, 6.3311]$} & \shortstack{$1.7086$\\$[-12.0000^{\dagger}, 1.7789]$} & \shortstack{$1.7054$\\$[0.0021, 1.7185]$} & \shortstack{$-4.6230$\\$[-4.8720, -4.6128]$} \\
$\alpha_{1}$ & \shortstack{$1.448770$\\$[1.448770, 1.448770]$} & \shortstack{$1.287316$\\$[1.286833, 1.287603]$} & \shortstack{$1.395790$\\$[1.395627, 1.396759]$} & \shortstack{$1.271784$\\$[1.271537, 1.271973]$} & \shortstack{$0.577864$\\$[0.577696, 0.578023]$} \\
$\alpha_{2}$ & \shortstack{$0.0040766$\\$[0.0040766, 0.0040780]$} & \shortstack{$0.0029456$\\$[0.0027007, 0.0029476]$} & \shortstack{$0.0034065$\\$[0.0034036, 0.0034174]$} & \shortstack{$0.0055247$\\$[0.0055223, 0.0055262]$} & \shortstack{$0.0087714$\\$[0.0087692, 0.0087735]$} \\
$\alpha_{3}$ & \shortstack{$0.030703$\\$[0.030703, 0.030703]$} & \shortstack{$0.089083$\\$[0.089018, 0.089269]$} & \shortstack{$0.068098$\\$[0.068079, 0.068192]$} & \shortstack{$0.053280$\\$[0.053255, 0.053298]$} & \shortstack{$0.058236$\\$[0.058219, 0.058243]$} \\
$\gamma_{1}$ & \shortstack{$1.8718$\\$[1.8708, 1.8728]$} & \shortstack{$1.8913$\\$[1.8550, 1.9213]$} & \shortstack{$0.5180$\\$[0.1462, 0.5285]$} & \shortstack{$-0.2298$\\$[-0.2338, -0.2292]$} & \shortstack{$1.0486$\\$[1.0483, 1.0489]$} \\
$\gamma_{2}$ & \shortstack{$0.010406$\\$[0.010401, 0.010406]$} & \shortstack{$0.005532$\\$[0.005460, 0.005613]$} & \shortstack{$0.029881$\\$[0.028984, 0.029981]$} & \shortstack{$0.009803$\\$[0.009792, 0.009838]$} & \shortstack{$0.018304$\\$[0.018293, 0.018308]$} \\
\bottomrule
\end{tabular}
\par\smallskip
\begin{minipage}{\linewidth}\normalsize
\textit{Notes.} 
Each cell reports the saved estimate above its 0.1\% near-optimal interval, holding the other thirteen coordinates fixed. 
$\dagger$ marks a bound-censored endpoint. 
The $\theta$ coefficients are in thousands of yuan per attribute unit. 
Coincident endpoints can arise from finite search resolution. 
\end{minipage}
\endgroup
\end{table}
\end{landscape}

Appendix \ref{ap:subsec:pooled_parameter_sensitivity} reports the pooled coordinate-wise diagnostics across all fifty province-track markets. 

To examine how strongly the simulated NCEE score distribution constrains the estimated cost parameters, we conduct joint parameter perturbations in Hebei and Guangdong Science while holding the simulation design fixed. 
Each exercise retains the original population weights, complete university sets, 100 fixed taste draws per ability-income cell, and 1,000 score-grid points. 
We first investigate whether changes in $\alpha_1$ and $\alpha_3$ can offset each other, since both enter the cost denominator $d(A) = \alpha_1 + \alpha_3 \sqrt{A}$. 
Specifically, we impose $\Delta\alpha_1 = -c_i \Delta \alpha_3$, where $c_i$ is the population-weighted mean of $\sqrt{A}$, so that the denominator remains unchanged at the representative ability level. 
For each province, we consider $\Delta \alpha_1 = \pm 0.03$, yielding four perturbations in total. 
Relative to the estimated baseline, the RMS changes in the simulated CDF range from 0.000598 to 0.000694, while RMSE changes range from $-0.107\%$ to $+0.414\%$. 
Although three perturbations exceed the 0.1\% RMSE tolerance, the overall changes in fit remain small. 
These results suggest that the two cost parameters can partially compensate for each other, making their separate identification relatively weak along this direction. 

We next investigate whether changes in university values can be compensated by corresponding changes in education costs. 
To test this possibility, we multiply all nine university-value coefficients by $\exp(t)$ and both $\alpha_1$ and $\alpha_3$ by $\exp(-t / 2)$, while holding $\alpha_2$ and the admission-probability coefficients fixed. 
Unlike the first exercise, this perturbation changes the relative scale of university values and education costs across the entire student population. 
At $t = \pm 0.05$, RMSE increases by 11.9\%–15.4\% in Hebei and 45.4\%–46.6\% in Guangdong, with RMS CDF changes of approximately 0.014 and 0.018–0.019, respectively. 
These substantial deteriorations in fit indicate that the estimated model is sensitive to joint rescaling of university values and education costs, partly because fixed additive taste heterogeneity and income constraints prevent such changes from being neutralized. 

These results indicate potential joint identification weakness. 
Although simulated cutoffs are positively correlated with observed cutoffs within provinces, some simulated Project 211 cutoffs in Hebei fall below those in Guangdong, reversing the observed ordering. 
Thus, we focus on within-province welfare and counterfactual comparisons. 

\subsection{First Step Estimation Results} \label{subsec:first_estimation}

\begin{figure}[t]
    \begin{minipage}[b]{\textwidth}
        \centering
        \includegraphics[width=\linewidth]{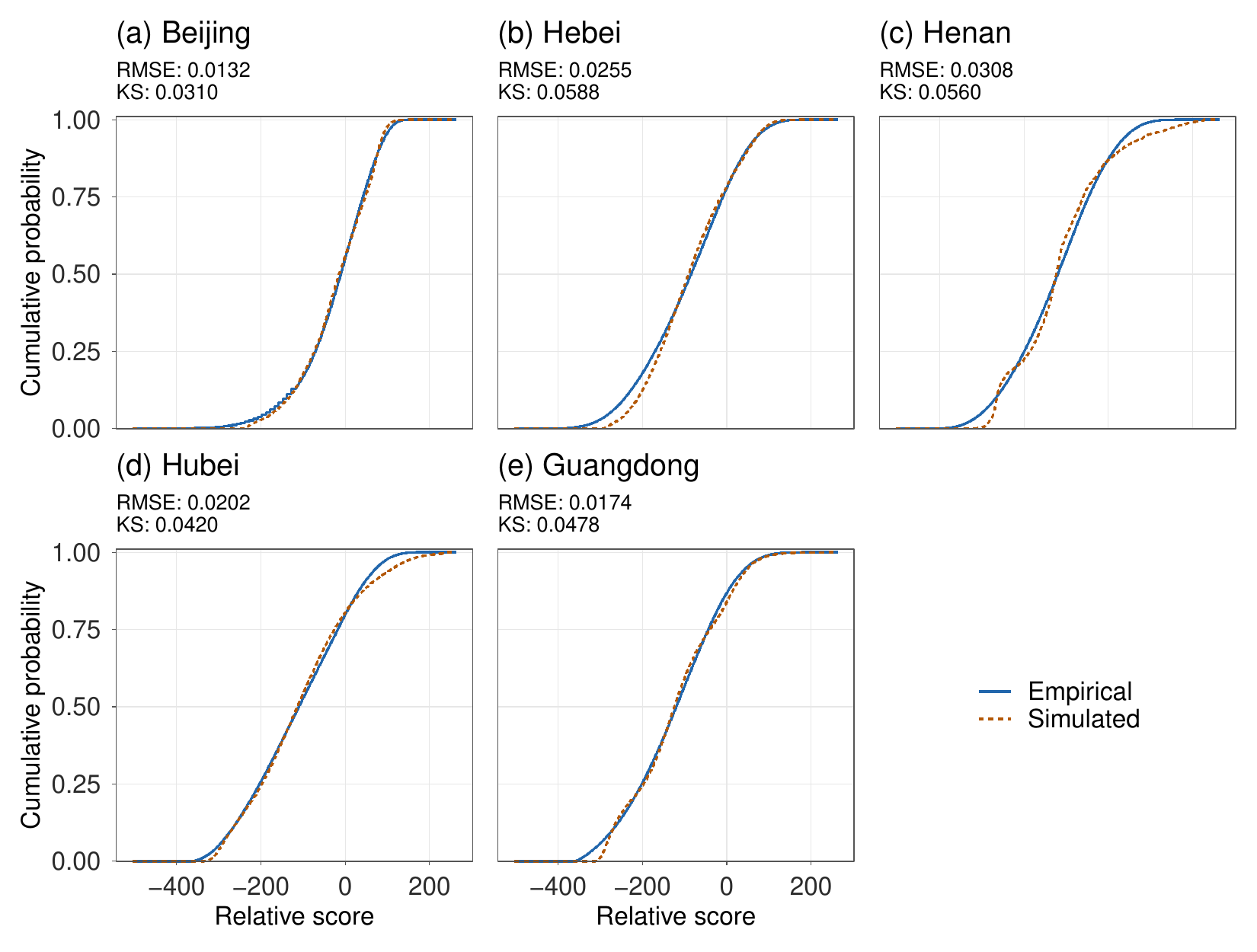}
        \captionsetup{width=.95\textwidth, font=normalsize}
        \captionof{figure}{
        Empirical and simulated NCEE score cumulative distributions for the Science track in five provinces, 2017. Panels use the same axis scales.
        } 
        \label{fig:stage1_cdf_science}
    \end{minipage}
\end{figure}

Figure \ref{fig:stage1_cdf_science} compares empirical and simulated Science-track NCEE score distributions. 
The RMSE ranges from 0.0132 to 0.0308 and the Kolmogorov--Smirnov (KS) statistic from 0.0310 to 0.0588 across the five provinces. 
Beijing has the lowest values on both measures. 

\begin{figure}[t]
    \begin{minipage}[b]{\textwidth}
        \centering
        \includegraphics[width=\linewidth]{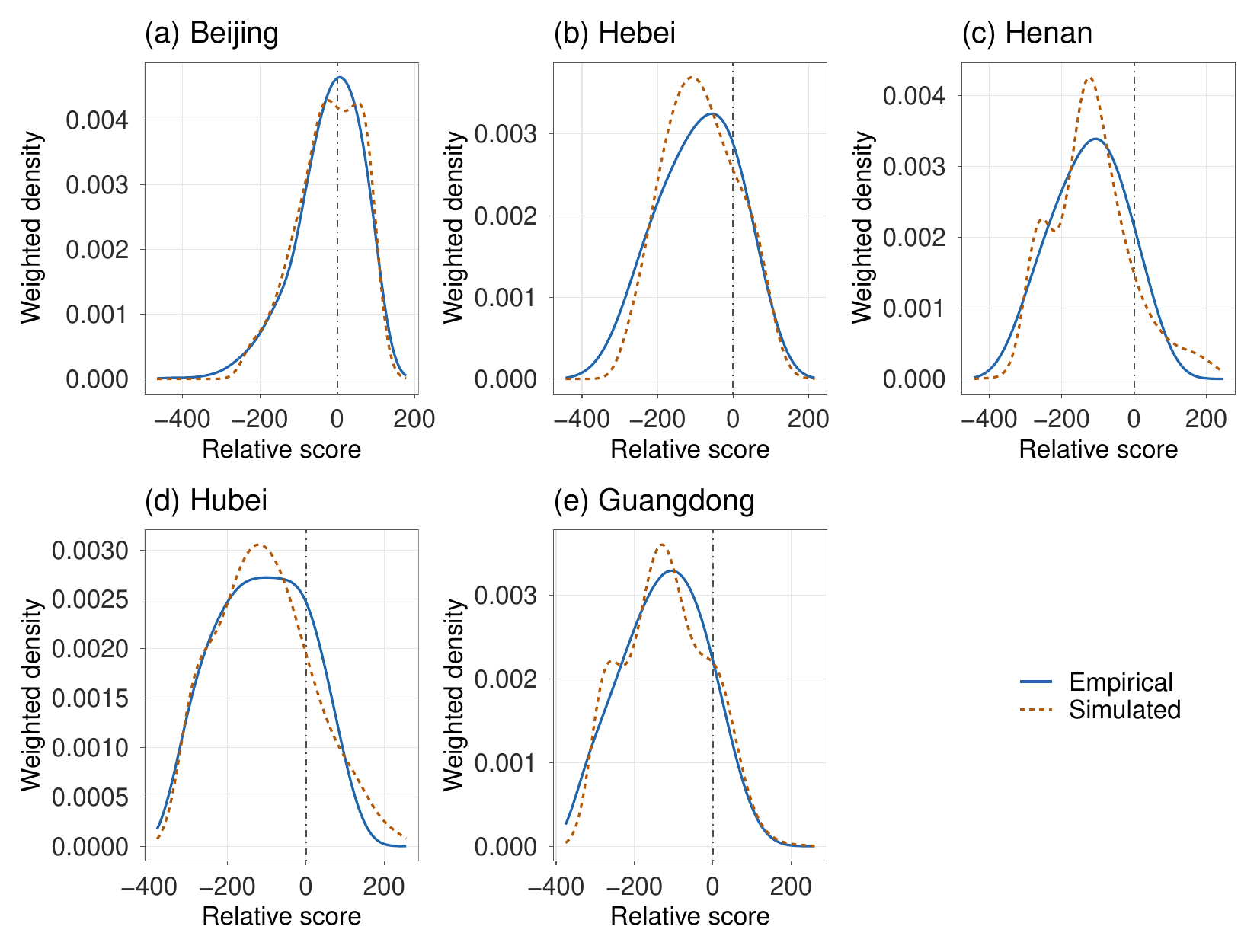}
        \captionsetup{width=.95\textwidth, font=normalsize}
        \captionof{figure}{
        Empirical and simulated NCEE score densities for the Science track in five provinces, 2017. Axes vary by province. The dot-dash line marks the previous-year empirical first-tier cutoff.
        } 
        \label{fig:stage1_pdf_science}
    \end{minipage}
\end{figure}

Figure \ref{fig:stage1_pdf_science} shows the same comparison in density form. 
The simulated distributions reproduce the main location and shape of the empirical distributions, while the remaining differences appear mainly in peak height and the surrounding shoulders of the distributions. 

The Liberal and Art track exhibits an RMSE range of 0.0136 to 0.0356, compared with 0.0132 to 0.0308 for Science. Its distributional fit is reported in Appendix \ref{ap:subsec:liberal_firststep}.

Figure \ref{fig:ay_gopti_science} illustrates the cell-level mean of $G^*$ over the simulated $(A, Y)$ support in the Science track. 
In each Science-track province, the color gradient moves toward higher optimal NCEE scores as ability and household income increase. 
The second-tier and first-tier boundaries trace the combinations of ability and income at which the cell-level mean crosses the corresponding score threshold. 
Downward-sloping portions of these boundaries display the trade-off between ability and household resources along a given threshold, while the local slope varies substantially across provinces and tracks. 
The horizontal gaps in some panels reflect the discrete income support used in the simulation. 

\begin{figure}[t]
    \begin{minipage}[b]{\textwidth}
        \centering
        \includegraphics[width=\linewidth]{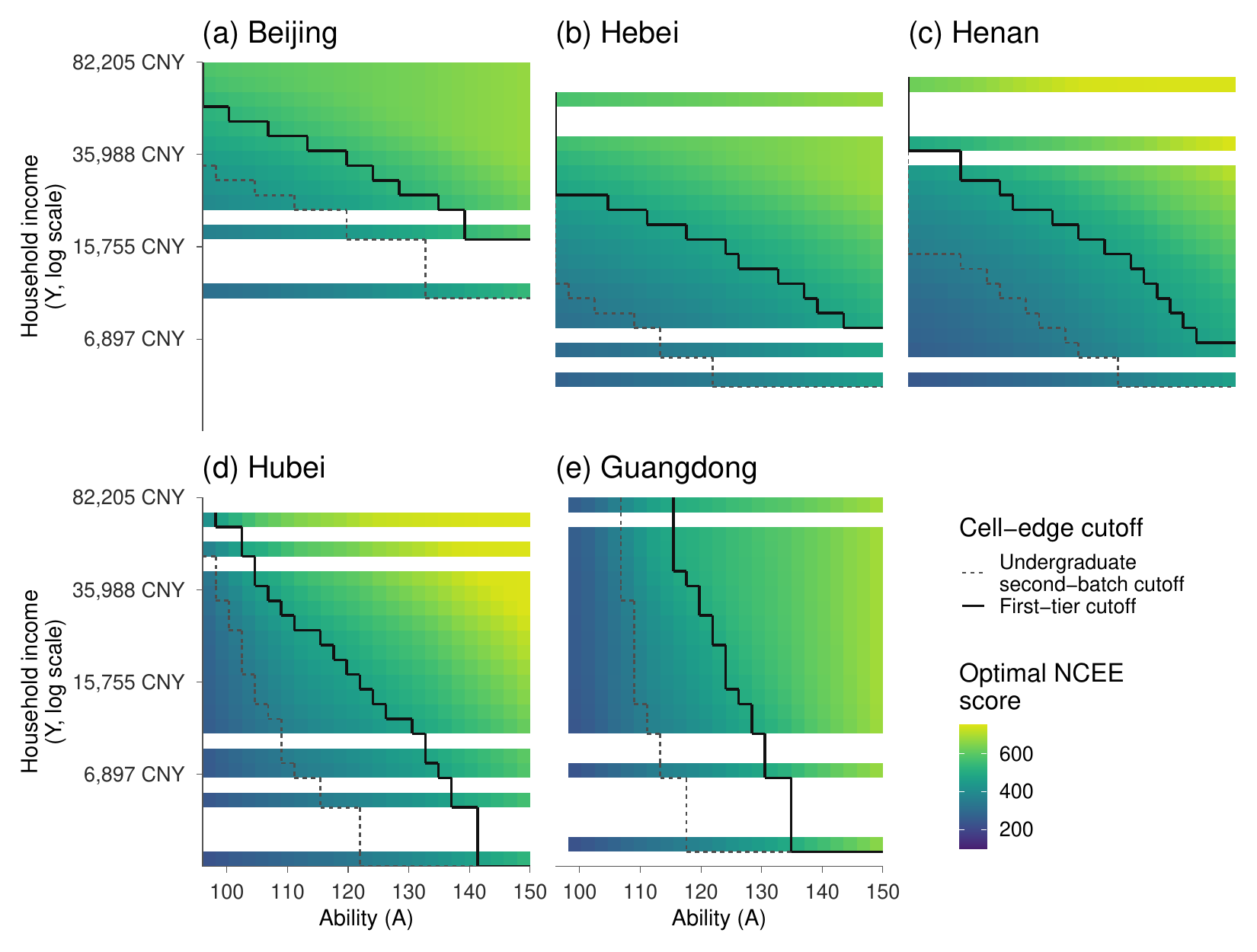}
        \captionsetup{width=.95\textwidth, font=normalsize}
        \captionof{figure}{
        Cell-level mean optimal NCEE scores over the simulated ability-income support for the Science track, 2017. Panels use the same axis scales. The boundaries mark the undergraduate second-tier and first-tier score thresholds.
        }
        \label{fig:ay_gopti_science}
    \end{minipage}
\end{figure}

In the Science track, Hebei, Henan, and Hubei display extended downward-sloping first-tier boundaries, while Guangdong has a steeper boundary and Beijing combines sloping and nearly vertical segments. 
The Liberal and Art boundaries are steeper in Beijing and Guangdong and flatter in Hubei, as shown in Appendix \ref{ap:subsec:liberal_firststep}. 

Appendix \ref{ap:sec:first_step_diagnostics} summarizes the model-implied associations between ability, income, and optimal scores using reconstructed student-population weights. 
In the five Science markets, both associations are positive, and $\operatorname{Corr}(Y, G^*)$ exceeds $\operatorname{Corr}(A, G^*)$ in every case. 
The same ordering holds in Liberal and Art. 
These correlations quantify the sorting patterns in Figure \ref{fig:ay_gopti_science}, with the corresponding Liberal and Art surfaces in Appendix \ref{ap:subsec:liberal_firststep}. 

Figure \ref{fig:ay_admission_science} translates the Science-track score surfaces into admission-tier contours and overlays the population-mass contours. 
Within each province-track panel, the second-tier, first-tier, 211, 985, C9, and Top-2 thresholds are progressively shifted toward combinations of higher ability, higher household income, or both as selectivity rises. 
The spacing and curvature of these contours differ across markets. 
Some panels show relatively steep upper-tier boundaries, while others show broader downward-sloping trade-offs between ability and income. 
The population contours further show where these admission thresholds intersect the main mass of the simulated student distribution. 

\begin{figure}[t]
    \begin{minipage}[b]{\textwidth}
        \centering
        \includegraphics[width=\linewidth]{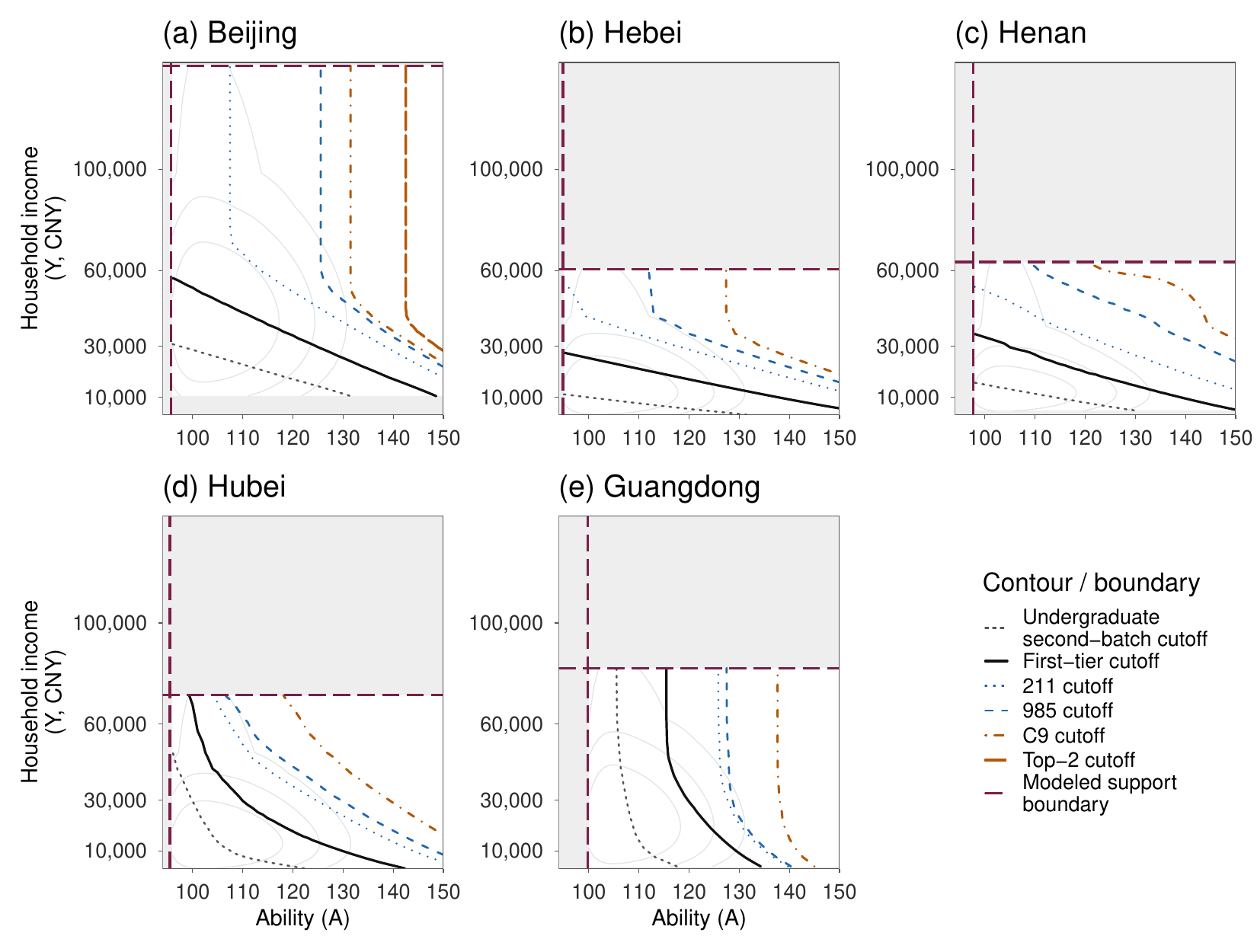}
        \captionsetup{width=.95\textwidth, font=normalsize}
        \captionof{figure}{
        Admission-tier contours over the simulated ability-income distribution for the Science track, 2017. 
        Very light grey curves are population-weighted joint-density contours enclosing approximately 50\%, 75\%, and 90\% of population mass. 
        Light grey background shading marks regions outside the bounds of the saved simulated $(A, Y)$ support. 
        Admission contours use minimum valid cutoffs within each institutional group. 
        }
        \label{fig:ay_admission_science}
    \end{minipage}
\end{figure}

Nearly vertical contours correspond to locally non-binding budget constraints, whereas downward sloping contours indicate substitution between $A$ and $Y$ in attaining a given score. 
The population contours show where these boundaries intersect substantial student mass. 

\subsection{Application and Admission Equilibrium} \label{subsec:empirical_achieve}

\begin{figure}[t]
    \begin{minipage}[b]{\textwidth}
        \centering
        \includegraphics[width=\linewidth]{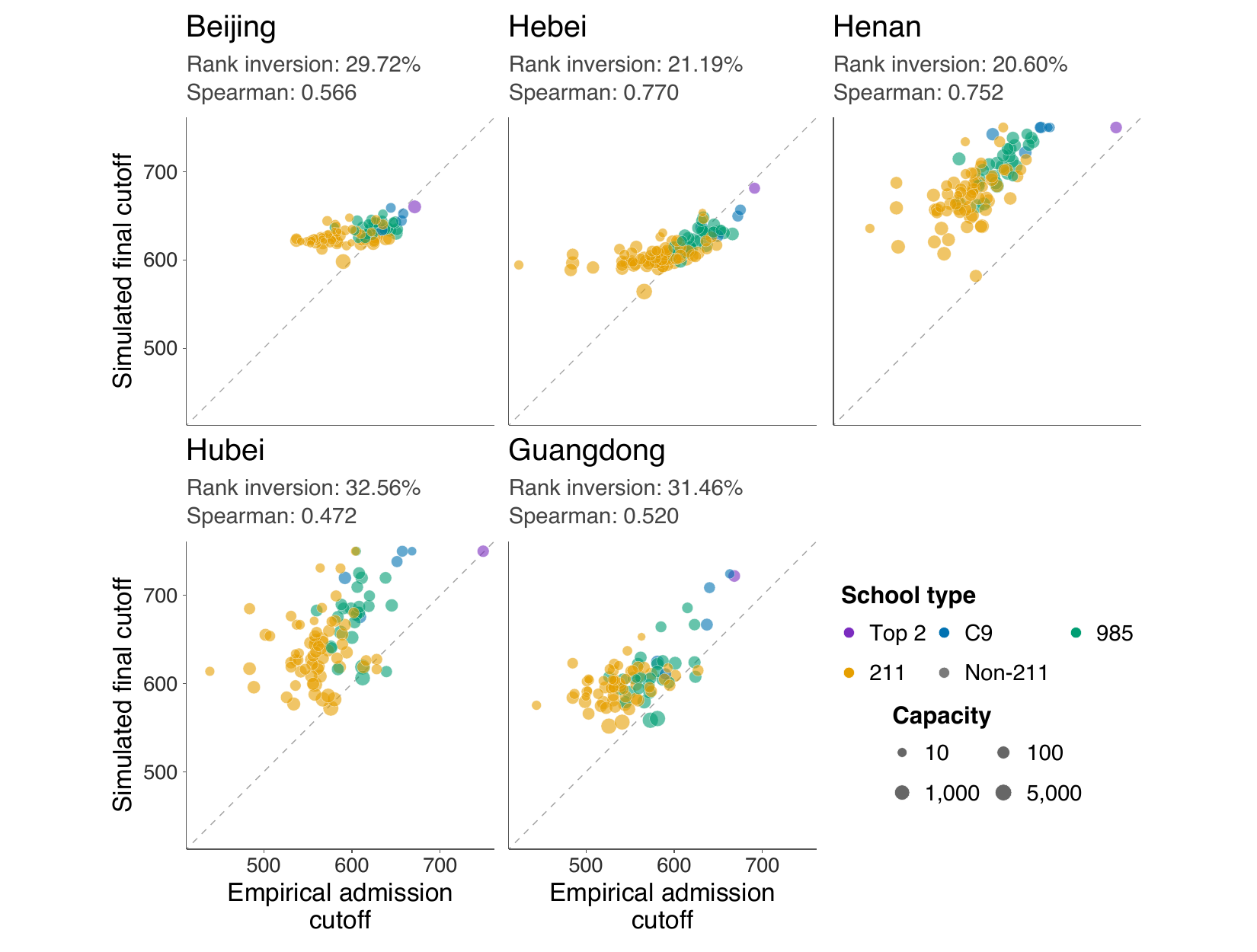}
        \captionsetup{width=.95\textwidth, font=normalsize}
        \captionof{figure}{
        Observed 2017 first-batch and simulated realized admission cutoffs for the Science track in five provinces. Each point is a matched Project 211 university, and point size represents modeled capacity. 
        Panels report the pairwise rank-inversion rate and Spearman correlation for the same matched universities. 
        Empirical cutoffs include imputed values where original 2017 observations are unavailable. 
        The historical baseline comparison uses only universities with directly observed cutoffs in both 2016 and 2017. 
        }
        \label{fig:stage23_cutoff_science}
    \end{minipage}
\end{figure}

Figure \ref{fig:stage23_cutoff_science} compares simulated realized admission cutoffs with observed 2017 first-batch admission cutoffs for matched Project 211 universities in the Science track.

The pairwise rank-inversion rate measures the proportion of comparable university pairs whose simulated admission cutoff ordering is reversed relative to the observed ordering. 
We use this as the primary measure of the second-step simulation fit because it directly evaluates whether the model reproduces the within-province hierarchy of university selectivity, without requiring an exact match in cutoff levels. 
Spearman's rank correlation provides a complementary measure of overall ranking consistency. 

Figure \ref{fig:stage23_cutoff_science} shows positive but heterogeneous ordering agreement, with the strongest fit in Hebei and Henan and the weakest in Hubei. 
On the common sample of universities with observed cutoffs in both 2016 and 2017, the historical baseline outperforms the structural model in all five Science-track markets. 
The historical Spearman correlations range from 0.8693 to 0.9532, compared with 0.4373 to 0.7791 for the structural model. 
The corresponding rank-inversion rates range from 6.79\% to 12.33\% and from 20.90\% to 33.76\%, respectively.

For Liberal and Art, the correlations range from 0.403 to 0.633, compared with 0.472 to 0.770 in Science. 
Appendix \ref{ap:subsec:liberal_admission} provides the province-level comparisons. 

\section{Within-province Welfare Analysis} \label{sec:welfare_equilibrium}
\renewcommand{\theHequation}{\thesection.\arabic{equation}}

We examine income-related differences in enrollment welfare conditional on $A=a$, ranking the complete simulated NCEE population by $Y$ within each province-track market. 
The main results cover the five Science-track markets, with Liberal and Art results in Appendix \ref{ap:subsec:liberal_welfare}. 

Enrollment welfare is evaluated at the accepted guidance-cutoff fixed point $\mathbf q^*$. 
Students admitted through first-tier CP retain their assigned universities in the welfare calculation. 
For students without a first-tier CP assignment, we use the highest-valued alternative among the representative first-, second-, and third-tier universities for which they meet the score requirements, with the third-tier alternative treated as open-admission. 
These representative destinations are used for welfare accounting and do not constitute additional CP admissions. 
Let $B_i(a, y, s)$ denote the resulting enrollment value $v_{sn}$ for a student of type $(a, y, s)$ in market $i$, evaluated at the assigned or representative destination using the estimated coefficients and fixed preference-type draws. 
Expressed in the consumption numeraire, this measure excludes household income and education expenditure, although income influences enrollment outcomes through optimal NCEE scores. 

To examine income-related welfare inequality, we calculate the income-ranked Gini coefficient at each ability level. 
We first average enrollment welfare over preference types within each of the twenty equally weighted income groups, then construct the Lorenz curve by ranking these groups in ascending order of household income. 
The Gini coefficient is calculated as twice the signed area between the equality line and the Lorenz curve. 
A positive value indicates that higher-income groups receive a greater share of enrollment welfare. 
Because students are ranked by income rather than welfare, the curve may cross the equality line. 
The coefficient is calculated only when all income-group mean welfare values are nonnegative and total enrollment welfare is positive. 

\subsection{Lorenz Curves and Gini Coefficients at \texorpdfstring{$A=120$}{A=120}} \label{subsec:within_welfare_lorenz}

\begin{figure}[!t]
    \begin{minipage}[b]{\textwidth}
        \centering
        \includegraphics[width=\linewidth]{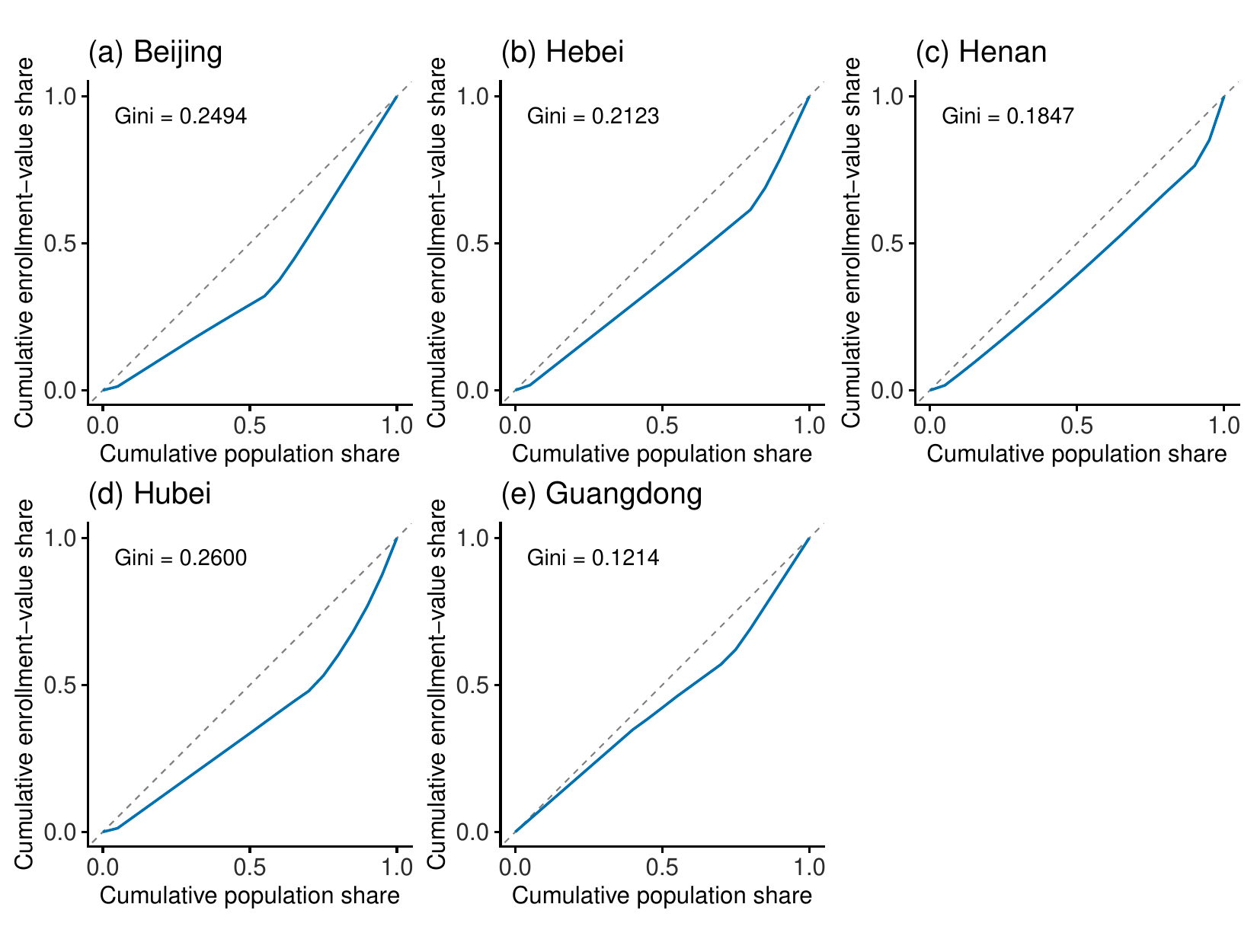}
        \captionsetup{width=.95\textwidth, font=normalsize}
        \captionof{figure}{
        Lorenz curves of enrollment welfare at $A = 120$, Science track. 
        Each panel uses the complete simulated NCEE population at this ability level and ranks students by household income from low to high. 
        The dashed line represents equality across income groups.
        }
        \label{fig:within_province_lorenz_A120_science}
    \end{minipage}
\end{figure}

Figure \ref{fig:within_province_lorenz_A120_science} compares the income-ranked Lorenz curves at $A = 120$ for the five Science-track provinces. 
The income-ranked Gini coefficient ranges from 0.1214 in Guangdong to 0.2600 in Hubei. 
The lower-income half receives 42.25\% of enrollment welfare in Guangdong, compared with 29.08\% in Beijing. 

The ordering differs in the Liberal and Art track. 
Hubei again has the highest Gini coefficient at $A = 120$, at 0.23959, but Guangdong ranks second at 0.20859, followed by Beijing at 0.19741 and Henan at 0.18005. 
Hebei's Liberal and Art coefficient is only 0.00158874, compared with 0.21229 in Science. 
The corresponding Lorenz curves and assignment composition are reported in Appendix \ref{ap:subsec:liberal_welfare}. 

\subsection{Gini Coefficient by Ability} \label{subsec:within_welfare_ability}

\begin{figure}[!t]
    \begin{minipage}[b]{\textwidth}
        \centering
        \includegraphics[width=\linewidth]{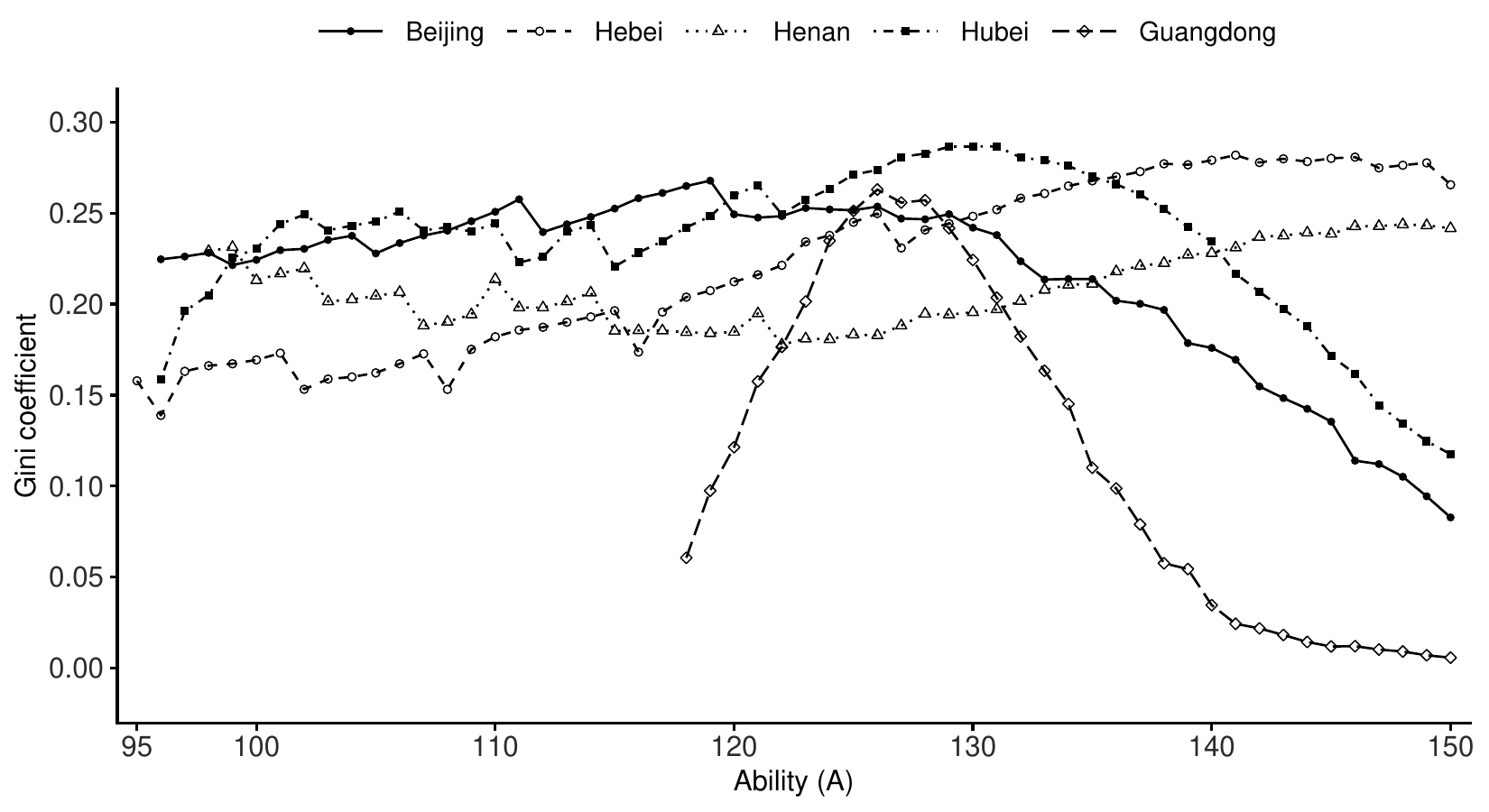}
        \captionsetup{width=.95\textwidth, font=normalsize}
        \captionof{figure}{
        Income-related Gini coefficient by latent ability in the Science track. 
        The panel overlays the five provinces using monochrome line styles and point symbols. 
        Values use all saved ability nodes, including $A = 120$. 
        Guangdong has no defined Gini coefficient from $A = 100$ to $A = 117$. 
        }
        \label{fig:within_province_gini_ability_science}
    \end{minipage}
\end{figure}

Figure \ref{fig:within_province_gini_ability_science} reveals heterogeneous and non-monotonic ability profiles. 
In Beijing, the Gini coefficient reaches 0.2678 at $A = 119$ before declining to 0.0828 at $A = 150$. 
In contrast, Hebei's coefficient rises from 0.2123 at $A = 120$ to 0.2818 at $A = 141$ and remains at 0.2656 at $A = 150$. 
Henan exhibits a U-shaped profile, with a minimum around $A = 120$ to $125$, whereas Hubei maintains relatively high concentration over the lower and middle ability ranges before declining at higher ability levels. 

In Guangdong, the coefficient is undefined for $A=100$ to $117$ because some income groups have negative mean enrollment welfare. It increases from 0.1214 at $A = 120$ to 0.2630 at $A = 126$, before falling to 0.0057 at $A = 150$. Across the common defined support, Guangdong's coefficient remains below Hubei's. 

At $A = 150$, Project 985 admission rates are 40.70\% in Hebei and 15.04\% in Henan, compared with 74.15\% in Guangdong. 
In Hebei and Henan, the lowest income quartile receives no Project 211 admissions, while the highest quartile has substantially greater access. 
In Guangdong, Project 985 admission rates are similar across income quartiles. 
These differences are consistent with the persistence of income-related welfare concentration among high-ability students in Hebei and Henan. 

The Liberal and Art profiles also vary across provinces, particularly in Hebei, whose coefficient rises from 0.0016 at $A = 120$ to 0.2624 at $A = 133$ before falling again. 
Appendix \ref{ap:subsec:liberal_welfare} reports the full Liberal and Art results. 

\section{Local University Entry Counterfactual} \label{sec:counterfactual}

We examine how a 500-seat local Project 211 university changes admission opportunities and enrollment welfare within each of the five Science-track markets. 
The entrant is a non-985 institution with a common quality index of 41.648, the unweighted mean across 71 distinct non-985 Project 211 universities in the reference group. 
It is local to the province and has a provincial-prosperity difference of zero, so its market-specific systematic enrollment value is $\phi_i^{\text{entry}} = \theta_{i1}\bar\varphi_1 + \theta_{i3} + \theta_{i4} + \theta_{i9}$. 
Thus, the same institutional characteristics can have different values under the preferences estimated for each market. 
The experiment adds 500 seats in each province, yielding province-specific changes relative to the size of the NCEE population. 

The comparison holds the student population, $G^*$, $H(G^* | A)$, incumbent $k_n$, university characteristics, and incumbent preference draws fixed. 
Entry changes the university set, $\mathbf{q}^*$, $\Pi$, and the CP assignment $\mu(\cdot \mid \mathbf{q}^*)$, with portfolios constructed according to Assumption \ref{ass:truncation}. 
For the entrant, $g_{-1, n}$ is the 2016 provincial Science-track first-tier cutoff, while incumbent historical cutoffs remain unchanged. 
The entrant has its own fixed preference draw. All five counterfactuals satisfy Definition \ref{def:equi}. 

\subsection{The Entrant and Comparable Project 211 Universities}
\label{subsec:entry_comparable_211}

For each province, we select three incumbent non-985 Project 211 universities whose baseline $g_n^{\text{base}}$ are closest to the entrant's $g_n^{\text{entry}}$. 
Ties are resolved by a fixed university identifier, and the same incumbents are followed after entry. 
Table \ref{tab:local_211_entry_peer_science} reports their characteristics and realized cutoffs. 

The entrant fills all 500 seats in every market. 
Table \ref{tab:local_211_entry_peer_science} shows that its realized cutoffs are comparable to those of the selected incumbents, whose quality indices range from 27 to 47. 

\begin{table}[!t]
\centering
\normalsize
\caption{The new local university and comparable non-985 Project 211 universities, Science track}
\label{tab:local_211_entry_peer_science}
\setlength{\tabcolsep}{4pt}
\begin{tabularx}{\textwidth}{lXrrrr}
\toprule
Province & University & Quality index & Baseline $g_n^{\text{base}}$ & Entry $g_n^{\text{entry}}$ & $\Delta g_n$ \\
\midrule
Beijing & New local Project 211 & 41.648 & N/A & 606.523 & N/A \\
& Dalian Maritime University & 40.000 & 612.214 & 610.506 & -1.708 \\
& Beijing University of Technology & 43.000 & 598.121 & 594.565 & -3.557 \\
& Ningxia University & 32.000 & 615.721 & 609.105 & -6.616 \\
\midrule
Hebei & New local Project 211 & 41.648 & N/A & 590.064 & N/A \\
& Zhengzhou University & 37.000 & 590.064 & 588.619 & -1.445 \\
& Xinjiang University & 27.000 & 590.133 & 590.064 & -0.070 \\
& Hainan University & 34.000 & 591.388 & 589.640 & -1.748 \\
\midrule
Henan & New local Project 211 & 41.648 & N/A & 637.355 & N/A \\
& Dalian Maritime University & 40.000 & 637.355 & 633.007 & -4.349 \\
& Central China Normal University & 47.000 & 637.854 & 637.294 & -0.560 \\
& Wuhan University of Technology & 47.000 & 638.137 & 637.854 & -0.283 \\
\midrule
Hubei & New local Project 211 & 41.648 & N/A & 593.650 & N/A \\
& Qinghai University & 28.000 & 595.925 & 590.453 & -5.472 \\
& Ningxia University & 32.000 & 597.873 & 593.552 & -4.321 \\
& Huazhong Agricultural University & 44.000 & 599.017 & 595.934 & -3.083 \\
\midrule
Guangdong & New local Project 211 & 41.648 & N/A & 566.618 & N/A \\
& Hainan University & 34.000 & 565.963 & 565.963 & $\approx 0$ \\
& Central China Normal University & 47.000 & 570.959 & 570.959 & $\approx 0$ \\
& Shaanxi Normal University & 40.000 & 572.541 & 572.541 & $\approx 0$ \\
\bottomrule
\end{tabularx}
\par\smallskip
\parbox{0.96\textwidth}{\small
\textit{Notes.} 
Incumbents are selected by proximity of their baseline realized cutoffs to the entrant's counterfactual realized cutoff. 
$\Delta g_n$ is counterfactual minus baseline realized cutoff in NCEE points. 
$\approx 0$ denotes an absolute change below $10^{-5}$ points. 
The entrant has no baseline cutoff or cutoff change. 
The quality index is an institutional characteristic, distinct from the NCEE cutoff. 
}
\end{table}

\subsection{Changes in University Admission Cutoffs}
\label{subsec:entry_cutoff_changes}

\begin{figure}[!t]
    \centering
    \includegraphics[width=\linewidth]{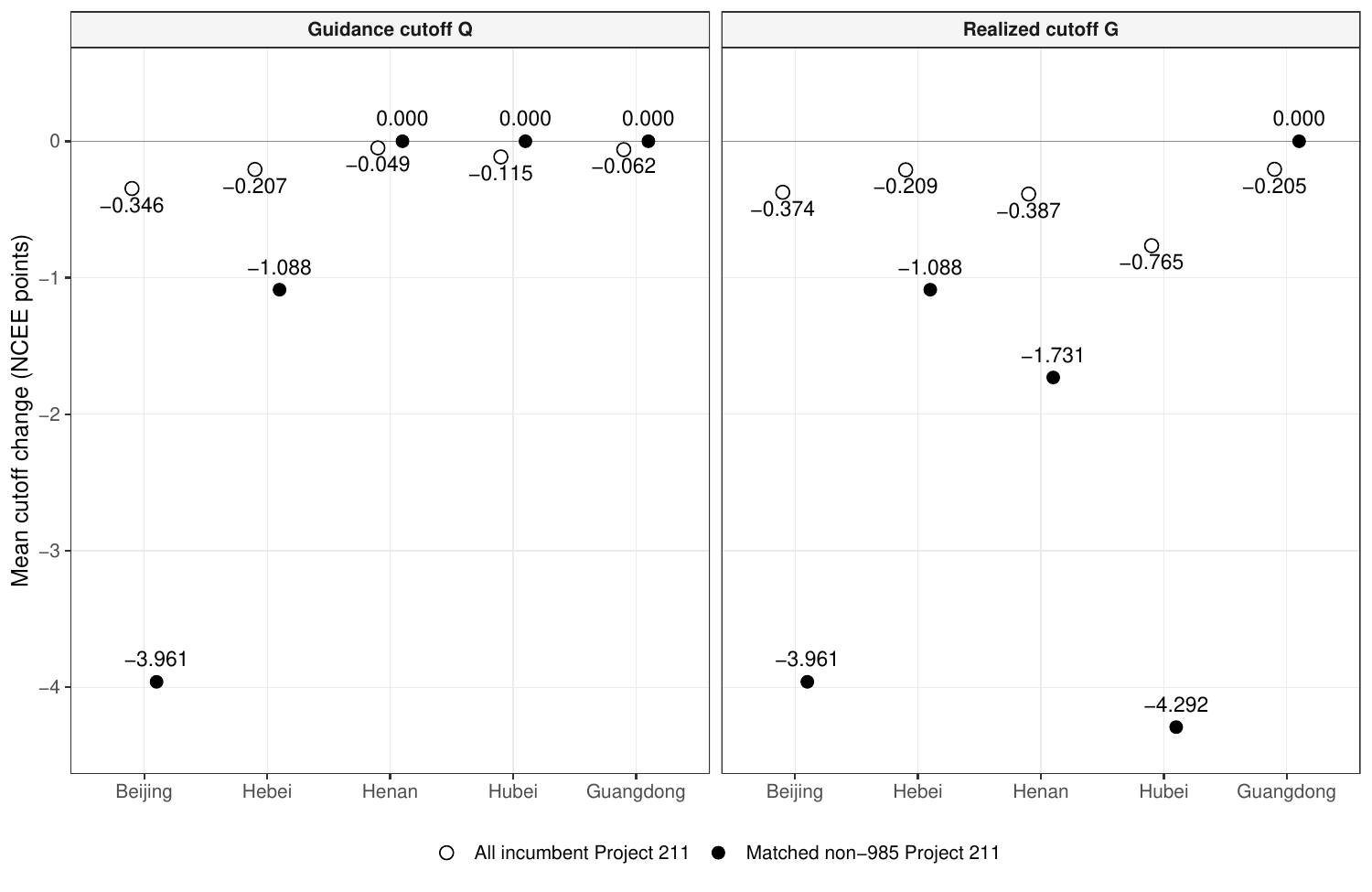}
    \captionsetup{width=.95\textwidth,font=normalsize}
    \caption{
    Mean changes in guidance cutoffs (left) and realized admission cutoffs (right) after entry of a 500-seat local Project 211 university, Science track. 
    Filled markers denote the three matched non-985 Project 211 incumbents. 
    Open markers denote all 109 incumbent Project 211 universities. 
    Each statistic is an unweighted mean of school-level counterfactual-minus-baseline differences in NCEE points. 
    The entrant is displayed separately. 
    }
    \label{fig:local_211_entry_cutoff_summary_science}
\end{figure}

Figure \ref{fig:local_211_entry_cutoff_summary_science} compares changes in $q_n$ and $g_n$ for the three matched incumbents and all 109 incumbent Project 211 universities. 
Among matched incumbents, mean realized cutoffs decline by 3.961 points in Beijing, 1.088 in Hebei, 1.731 in Henan, and 4.292 in Hubei, while Guangdong shows negligible changes. 
In Henan and Hubei, the matched guidance cutoffs remain unchanged despite reductions in realized cutoffs. 
The corresponding marketwide mean changes are smaller, with heterogeneous university-level responses documented in Appendix \ref{ap:sec:counterfactual_results}. 

For the entrant, $(q_n,g_n)=(628.721,637.355)$ in Henan and $(586.455,593.650)$ in Hubei, illustrating that $q_n<g_n$ can persist at a fixed point under the discrete rank mapping $\rho$. 
The same feature appears among incumbent universities. The score ceiling of 750 also affects the realized cutoffs of some highly selective institutions. 

Entry primarily reallocates first-tier CP assignments. 
In Beijing, Hebei, and Guangdong, synthetic first-tier enrollment decreases by 499.66, 498.55, and 499.72, respectively, while incumbent real-university enrollment changes by less than two students in each market. 
Total first-tier CP enrollment remains unchanged. 

In Henan and Hubei, synthetic first-tier enrollment falls by 408.27 and 391.10, with no change among incumbent real universities. 
Net first-tier CP enrollment consequently increases by 91.73 and 108.90, respectively. 
These additional assignments arise because $\Pi$ may exclude the unlimited-capacity synthetic alternative, leaving some eligible students unassigned before entry. 

\subsection{Compensating Variation by Ability}
\label{subsec:entry_cv_ability}

With $G^*$ and $H(G^*|A)$ fixed, compensating variation is 
\begin{equation*}
CV_i(a, y, s) = B_i^{entry}(a, y, s)-B_i^{base}(a, y, s), 
\end{equation*}
using the welfare-accounting rule in Section \ref{sec:welfare_equilibrium}. 
Mean and total CV are calculated over the complete simulated NCEE population. 
Table \ref{tab:local_211_entry_cf} shows positive mean and total CV in all five markets. 
In Beijing, Hebei, and Guangdong, these gains arise entirely from changes in enrollment destinations, without an increase in total first-tier CP enrollment. 

\begin{table}[!t]
\centering
\small
\caption{Entry outcomes and enrollment-welfare changes under a common 500-seat capacity, Science track}
\label{tab:local_211_entry_cf}
\setlength{\tabcolsep}{3.5pt}
\begin{tabular}{lrrrrrr}
\toprule
Province & \shortstack{Entrant\\enrollment} & Entrant $g_n^{\text{entry}}$ & \shortstack{Net CP\\enrollment} & \shortstack{Peer ability\\range} & \shortstack{Mean CV\\(CNY)} & \shortstack{Total CV\\(million CNY)} \\ 
\midrule
Beijing & 500 & 606.523 & 0.00 & [99, 124] & 1000.99 & 32.334 \\
Hebei & 500 & 590.064 & 0.00 & [101, 129] & 167.23 & 34.804 \\
Henan & 500 & 637.355 & +91.73 & [98, 134] & 98.00 & 36.576 \\
Hubei & 500 & 593.650 & +108.90 & [100, 132] & 194.34 & 35.626 \\
Guangdong & 500 & 566.618 & 0.00 & [129, 139] & 108.80 & 37.166 \\
\bottomrule
\end{tabular}
\par\smallskip
\parbox{0.96\textwidth}{\small
\textit{Notes.} 
Entrant capacity is 500 in every market. 
Enrollment counts are sequential CP assignments. Net CP enrollment is the change in the total number assigned to real and synthetic first-tier alternatives. 
The ability range is the baseline enrollment-weighted P10 to P90 interval at the three comparators. 
Mean and total CV use the same full NCEE population in both scenarios, with 32,302 students in Beijing, 208,124 in Hebei, 373,210 in Henan, 183,324 in Hubei, and 341,611 in Guangdong. 
Positive CV indicates a welfare gain. 
}
\end{table}

\begin{figure}[!t]
    \centering
    \includegraphics[width=\linewidth]{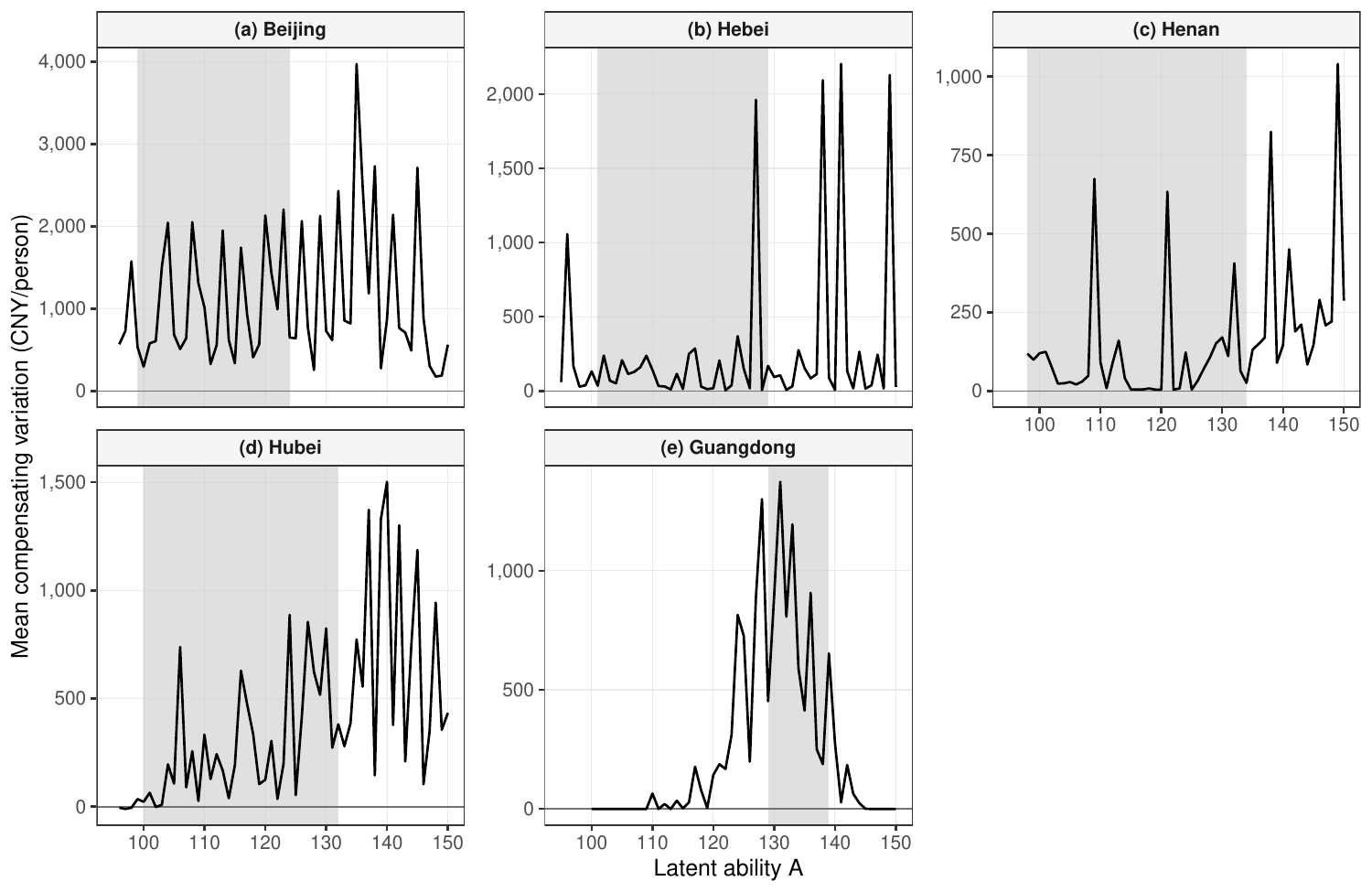}
    \captionsetup{width=.95\textwidth,font=normalsize}
    \caption{
    Mean CV by latent ability after entry of a 500-seat local Project 211 university, Science track. Panels (a) to (e) show Beijing, Hebei, Henan, Hubei, and Guangdong. 
    Vertical scales differ across panels. 
    Units are CNY per student and positive values indicate welfare gains. 
    Each curve averages over income and preference types conditional on ability and retains all ability nodes and negative values. 
    Shading marks the descriptive P10 to P90 ability interval, weighted by baseline enrollment at the three matched non-985 Project 211 incumbents. 
    }
    \label{fig:local_211_entry_cv_ability_science}
\end{figure}

Figure \ref{fig:local_211_entry_cv_ability_science} shows non-monotonic mean CV profiles conditional on $A$. 
The highest mean CV occurs at $A = 135$ in Beijing, 141 in Hebei, 149 in Henan, 140 in Hubei, and 131 in Guangdong, reaching approximately CNY 3,973, 2,204, 1,040, 1,503, and 1,373 per student, respectively. 
Hubei has negative mean CV at $A = 96$ to $98$ and $A = 102$, with a minimum of CNY -11.08 at $A = 97$, while the other four markets have nonnegative conditional means throughout the observed support. 

The shaded intervals represent the population-weighted P10–P90 of $A$ among baseline enrollees at the three matched incumbents. 
In Henan, [98, 134] covers 98.17\% of the simulated population and 95.30\% of total CV. 
In contrast, Guangdong's interval [129, 139] covers only 4.77\% of students but accounts for 33.71\% of total CV, with mean CV of CNY 768.57 per student. 
Appendix \ref{ap:sec:counterfactual_results} reports the corresponding results for all five markets. 

For Guangdong Science, reducing $\theta_5$ from CNY 8,265.31 to CNY 1,000 lowers the CDF RMSE by 1.09\% and mean enrollment value by 1.16\%. 
At $A = 120$, the income-ranked Gini coefficient changes from 0.121375 to 0.121649. 
Mean CV from the 500-seat entry remains positive, decreasing from CNY 108.80 to CNY 102.73, although its distribution across $(A,Y)$ changes. 
Appendix \ref{app:gd_p985_sensitivity} provides the full sensitivity results. 

\section{Conclusion} \label{sec:conclusion}

This paper develops a structural equilibrium model linking optimal NCEE score choice $G^*$, finite application portfolios $\Pi$, and sequential CP admission through the guidance-cutoff fixed point $\mathbf{q}^*=\mathcal{T} (\mathbf{q}^*)$. 
In the simplified version, the unique equilibrium determines $\mu(\cdot \mid \mathbf{q}^*)$, enrollment composition, and the associated welfare measures, even when $e_n(\mathbf{q}^*) < k_n$ for some universities. 
We estimate the score-formation parameters from aggregate provincial score distributions and compute the resulting application-and-admission outcomes. 
The simulations reproduce the broad patterns of observed score distributions and reveal substitution between $A$ and $Y$ along admission-threshold boundaries. 

The within-province welfare analysis shows that enrollment welfare is unevenly distributed across household income groups even among students with the same latent ability. 
At the reference ability level, higher-income groups receive a disproportionate share of enrollment welfare in all five Science-track markets. 
The income gradient also changes with ability within each province. 
It narrows sharply among high-ability students in some markets but remains pronounced in others, indicating that higher ability does not uniformly eliminate income-related disparities in enrollment welfare. 
Differences across provinces further illustrate how these within-province patterns vary in their magnitude and persistence. 

The local university entry counterfactual shows that additional Project 211 capacity improves aggregate enrollment welfare through changes in students' university assignments. 
Across all five markets, the entrant primarily attracts students who would otherwise enroll in existing first-tier alternatives, while in Henan and Hubei it also expands the total number of first-tier assignments. 
The resulting welfare gains vary across ability groups, reflecting differences in who benefits from the new university and from the adjustment of incumbent admissions. 
These findings show that capacity expansion can improve welfare without a comparable increase in total enrollment, with the distributional effects depending on the existing allocation within each provincial market. 

The empirical analysis estimates score formation, enrollment preferences, and subjective admission beliefs primarily from aggregate score distributions, and then conditions on these estimates to solve the application and admission equilibrium. 
This sequential approach provides limited independent information for jointly identifying educational investment costs, enrollment preferences, and admission beliefs. 
Future research can jointly estimate these components using linked student-level NCEE scores, ordered application portfolios, and realized admission outcomes. 
A common identification framework and normalization of enrollment values across provincial markets would provide a consistent basis for comparing welfare across provinces and evaluating policies that affect inter-provincial access and student mobility. 

\section*{Acknowledgements}

We thank Takaaki Aoki, Shota Fujishima, Naoya Fujiwara, Se-il Mun, Minoru Osawa, Michio Yamada, and participants at the 2025 Annual Meeting of the Applied Regional Science Conference and the 2026 Regional Complexity Workshop for their helpful discussions. 

\section*{Declaration of generative AI and AI-assisted technologies}

During the preparation and final review of this manuscript, the authors used OpenAI’s ChatGPT and Codex for three supporting tasks. 
First, these tools assisted with proofreading and language
review, including the identification of typographical errors and improvements in fluency, clarity, and consistency of academic style. 
Second, they assisted in reviewing code previously developed
by the authors and checking its consistency with the methods described in the manuscript, including possible implementation errors, conceptual discrepancies, and methodological steps not adequately reflected in the manuscript. 
Third, they assisted with adjustments to the color schemes, visual style, and layout of figures originally developed by the authors. 
These presentation adjustments did not change the underlying data, calculations, or reported results. 
The authors reviewed and verified the AI-assisted suggestions and edits as needed and take full responsibility for the content of the manuscript. 

\clearpage

\bibliography{ref.bib}

\clearpage

\appendix 

\counterwithin{table}{section}
\counterwithin{equation}{section}
\renewcommand{\thetable}{\Alph{section}\arabic{table}}
\renewcommand{\theequation}{\Alph{section}\arabic{equation}}
\renewcommand{\theHequation}{\Alph{section}.\arabic{equation}}
\renewcommand{\theHtable}{\Alph{section}.\arabic{table}}

\section{Abbreviation and Notation} \label{ap:abbreviation}

For reference, Tables \ref{tab:abbreviation} and \ref{tab:notation} summarize the abbreviations and key symbols used in the paper. 

\begin{table}[!ht]
\normalsize
    \centering
    \caption{Abbreviations used in the paper.}
    \label{tab:abbreviation}
    \begin{tabular}{ll}
        \toprule
        Abbreviation & Full Form \\
        \midrule 
        NCEE & The National College Entrance Exam. \\
        MOE & China's Ministry of Education. \\
        CP & The Chinese Parallel admission mechanism. \\
        IA & The Immediate Acceptance admission mechanism. \\
        SEU & Subjective expected utility. \\
        HSEE & The High School Entrance Exam. \\
        SP & Subjective probability. \\
        DA & The Delayed Acceptance admission mechanism. \\
        CCSS & The China College Student Survey. \\
        TAL & Tomorrow Advancing Life Education Group. \\
        CNY & Chinese yuan. \\
        \bottomrule
    \end{tabular}
\end{table}

\begin{table}[!htbp]
\centering
\caption{List of the key symbols introduced in the main text. }
\label{tab:notation}
\begin{tabular}{lll}
    \toprule
    Symbol & Description & Reference \\
    \midrule
    $i$ & Province index. & \\
    $s$ & Student preference-type index. & \\
    $n$ & University index. & \\
    $\mathscr{N}$ & Set of universities. & \eqref{eq:historical_information} \\
    $A$ & Latent ability. & \\
    $Y$ & Household income. & \\
    $S$ & Preference type. & \\
    $C$ & Consumption. & \eqref{eq:budget_constraint} \\
    $G$ & NCEE score. & \eqref{eq:budget_constraint} \\
    $\mathscr{G}$ & Set of feasible NCEE scores. & \eqref{eq:ncee_score} \\
    $H(G | A)$ & Education investment for score $G$ given ability $A$. & \eqref{eq:budget_constraint} \\
    $u_n$ & Enrollment utility from university $n$. & \eqref{eq:utility_quasi_linear} \\
    $\varphi_n$ & University characteristics entering enrollment utility. & \eqref{eq:utility_quasi_linear} \\
    $\phi_n$ & Systematic enrollment-value component. & \eqref{eq:student_school_value} \\
    $\varepsilon_{sn}$ & Type-$s$ preference component for university $n$. & \eqref{eq:student_school_value} \\
    $v_{sn}$ & University-specific enrollment value. & \eqref{eq:student_school_value} \\
    $\beta$ & Share of a cohort entering regular high schools. & \\
    $k_n$ & Capacity of university $n$. & \\
    $I_{-1}$ & Previous-year admission information. & \eqref{eq:historical_information} \\
    $g_{-1,n}$ & Previous-year realized admission cutoff of university $n$. & \eqref{eq:historical_information} \\
    $\mathbb{P}_n(G)$ & Subjective admission probability at score $G$. & \eqref{eq:pre_ncee_sp} \\
    $D(n)$ & Indicator for admission by university $n$. & \eqref{eq:pre_ncee_sp} \\
    $\mathbb{E}_n(G)$ & University-specific subjective expected utility. & \eqref{eq:pre_ncee_seu_formula} \\
    $G^*$ & Optimal NCEE score. & \eqref{eq:ncee_score} \\
    $q_n$ & Guidance cutoff of university $n$. & \eqref{eq:score_eligible_set} \\
    $\mathbf q$ & Vector of guidance cutoffs. & \eqref{eq:score_eligible_set} \\
    $\mathscr E(\mathbf q)$ & Score-eligible university set. & \eqref{eq:score_eligible_set} \\
    $j^{\max}$ & Maximum allowed portfolio length. & \S\ref{subsec:application_stage} \\
    $m^{\max}$ & Portfolio length subject to eligibility and application limit. & \S\ref{subsec:application_stage} \\
    $\Pi$ & Ordered finite portfolio. & \\
    $W_m$ & University in portfolio position $m$. & \\
    $\ell_n(\mathbf q)$ & Proposal demand reaching university $n$ under CP. & \S\ref{subsec:admission_stage} \\
    $e_n(\mathbf q)$ & Realized enrollment of university $n$. & \eqref{eq:realized_enrollment} \\
    $g_n(\mathbf q)$ & Realized admission cutoff of university $n$. & \S\ref{subsec:admission_stage} \\
    $\mu(\cdot|\mathbf q)$ & Final first-tier CP assignment under $\mathbf{q}$. & \S\ref{subsec:admission_stage} \\
    $\rho(g)$ & Upper-tail applicant-mass mapping. & \S\ref{subsec:equilibrium} \\
    $\tau_Q$ & Cutoff-consistency tolerance. & \S\ref{subsec:equilibrium} \\
    $\widetilde q_n^{(k)}$ & Cutoff target in iteration $k$. & \eqref{eq:condition} \\
    $\mathcal T$ & Cutoff adjustment map. & \eqref{eq:cutoff_fixed_point} \\
    $\mathbf q^*$ & Equilibrium guidance-cutoff vector. & \eqref{eq:cutoff_fixed_point} \\
    $\mathscr{N}_{\mathrm{active}}$ & Real universities with adjustable guidance cutoffs. & \eqref{eq:condition} \\
    $\Delta_{\mathcal T}^{(k)}$ & Fixed-point gap. & \eqref{eq:condition} \\
    $\tau_{\mathcal T}$ & Numerical fixed-point acceptance tolerance. & \eqref{eq:condition} \\
    $p_i$ & Structural parameter vector for province-track market $i$. & \S\ref{subsubsec:stage1_parameter_identification} \\
    $B_i(a,y,s)$ & Enrollment value under the welfare-accounting rule. & \S\ref{sec:welfare_equilibrium} \\
    $CV_i(a,y,s)$ & Compensating variation from local university entry. & \S\ref{subsec:entry_cv_ability} \\
    \bottomrule
\end{tabular}
\end{table}

\section{Background} \label{ap:sec:background} 

The National College Entrance Exam (NCEE) is a centrally administered examination organized by China's Ministry of Education (MOE) and held on fixed dates annually. 
Since the NCEE score is the primary criterion for university admission, achieving a competitive score and strategically constructing the application portfolio are central to students' educational decision-making. 
This section discusses some central concepts of the NCEE, including the college choice bands, the Project 211/985 universities, the admission mechanism (Chinese Parallel mechanism), and the shadow education to compete for universities' seats in the NCEE. 

\subsection{Regional Variation in First-tier Access and Capacity}
\label{ap:subsec:regional_access_capacity}

The five-province benchmark contains 113 separately modeled real universities in each province-track market, including 109 Project 211 universities and four influential local non-Project 211 universities.
Synthetic alternatives are excluded from these counts and from finite-capacity totals.
Table \ref{tab:pre_equilibrium_market_scale} compares access to the first-tier market and university capacity across the five provinces and two tracks.

\begin{table}[!ht]
\normalsize
\centering
\caption{First-tier access and university capacity across the five-province benchmark}
\label{tab:pre_equilibrium_market_scale}
\setlength{\tabcolsep}{4pt}
\begin{tabular}{lrrrrrr}
\toprule
Province & \shortstack{High School\\Entrance Rate} & \shortstack{First-tier Rate} & \shortstack{211 Rate} & \shortstack{985 Rate} & \shortstack{C9 Rate} & \shortstack{Top-2 Rate} \\
\midrule
\multicolumn{7}{l}{\textit{Science Track}} \\
Beijing & 61.22 & 50.585 & 17.754 & 5.978 & 1.375 & 0.827 \\
Hebei & 63.44 & 35.348 & 7.239 & 2.280 & 0.225 & 0.025 \\
Henan & 56.25 & 22.813 & 5.097 & 1.601 & 0.130 & 0.023 \\
Hubei & 61.89 & 27.934 & 8.117 & 3.087 & 0.261 & 0.037 \\
Guangdong & 50.38 & 19.125 & 4.670 & 2.486 & 0.151 & 0.024 \\
\addlinespace[4pt]
\multicolumn{7}{l}{\textit{Liberal and Art Track}} \\
Beijing & 61.22 & 27.082 & 10.751 & 3.625 & 0.794 & 0.468 \\
Hebei & 63.44 & 12.968 & 1.891 & 0.575 & 0.064 & 0.016 \\
Henan & 56.25 & 8.090 & 1.824 & 0.395 & 0.049 & 0.014 \\
Hubei & 61.89 & 9.934 & 2.734 & 0.898 & 0.077 & 0.016 \\
Guangdong & 50.38 & 5.504 & 1.298 & 0.463 & 0.037 & 0.007 \\
\bottomrule
\end{tabular}
\vspace{1mm}

\parbox{0.96\textwidth}{\small \textit{Notes.}
The High School Entrance Rate is the 2014 number of regular-high-school admissions divided by junior-high-school graduates and is common to both tracks within a province.
The denominator of the First-tier, 211, 985, C9, and Top-2 rates is the number of 2017 NCEE participants.
The First-tier Rate is the share scoring at or above the institutional first-tier threshold.
The 211, 985, C9, and Top-2 rates are modeled real-university capacities per 100 NCEE participants.
The university categories are nested.
}
\end{table}

The first-tier score-eligible share varies from 5.504\% in Guangdong Liberal and Art to 50.585\% in Beijing Science.
Project 211 capacity per 100 NCEE candidates is also highest in Beijing Science, at 17.754\%, and lowest in Guangdong Liberal and Art, at 1.298\%.
For every province, both first-tier access and selective-university capacity ratios are lower in Liberal and Art than in Science.

Capacity ratios decline substantially at the more selective university levels, particularly C9 and Top-2.
However, these aggregate capacity measures do not directly determine admission opportunities for students at a given latent-ability level.
Such opportunities depend on their optimal NCEE scores, score eligibility, application portfolios, and competition for the available university places, as illustrated by the income-related enrollment welfare analysis in Section \ref{sec:welfare_equilibrium}.

\subsection{College choice bands and Project 211 universities} \label{ap:subsec:college_choice_band} 
Unlike the more decentralized systems in the United States and Japan, where universities make admission decisions independently, college admissions in China are centrally organized and standardized. The process operates under the NCEE through a tiered structure known as “college choice bands,” also referred to as “admission batches.” Within each band, students submit ranked lists of universities, and admissions are conducted sequentially according to band-specific cutoffs determined by provincial education authorities under the supervision of the MOE.

The college choice band system divides universities into several tiers, such as the early admission, first-tier, second-tier, and vocational bands. Each band functions as an independent admission round, and students who are not admitted in a higher band may enter the next lower one. This hierarchical arrangement was designed to balance admission quotas across provinces and institutions and to allocate students efficiently within the unified NCEE framework. Over time, the multi-band structure became the standard admission format across provinces, although the organization of bands varies by region. In recent years, reforms have simplified this structure. Following the 2014 policy directive issued by the MOE encouraging the streamlining of admission procedures, many provinces simplified bands. 
For example, in 2016 the MOE reported that 15 provinces had eliminated the third undergraduate band, and Shanghai merged its first and second bands.

Within this band-based system, the hierarchy among universities plays an important role in shaping students’ application strategies. China’s higher education system is characterized by an administrative hierarchy in which centrally managed universities receive greater financial support, research funding, and policy attention than provincial or local institutions. This hierarchy corresponds closely to the band structure, most nationally funded or key universities are placed in the top admission band, while regional institutions are allocated to lower bands. 
As a result, admission scores and competition among applicants differ significantly across bands. The competitions are especially intense around the cutoff between the first and second bands, where small score differences can translate into large differences in economic return. Evidence from the China College Student Survey (CCSS) show this clearly, students just above the cutoff earn about 6\% more than those just below it at graduation. this wage gap widens to 24\% after five years and 34\% after ten years. Notably, the positive correlation between exam scores and later earnings appears only above the first band. Below it, even if a student missed the cutoff by just a few points, their long-term wages look much the same as those who scored far lower.

Among these tiers, the Project 211 universities form the top level of China’s higher education system. The initiative was launched in 1995 by the State Council and the MOE, with the name referring to “facing the 21st century and building about 100 key universities and disciplines.” Its aim was to concentrate national resources to strengthen research capacity, improve teaching quality, and enhance international competitiveness. Over time, about 115 universities were included in Project 211, receiving targeted funding, infrastructure investment, and faculty development support. 
The project laid the foundation for later national programs such as Project 985 (1998) and the Double First-Class Construction (2015), which further concentrated resources in elite universities.

Following Project 211, Chinese government launched Project 985 in 1998 to build a smaller group of world-class universities. 
The first batch included 9 institutions, Peking University, Tsinghua University, Fudan University, Shanghai Jiao Tong University, Zhejiang University, Nanjing University, Xi’an Jiaotong University, Harbin Institute of Technology, and the University of Science and Technology of China. These universities later formed the C9 League in 2009, representing the core of China’s elite higher education. 
Project 985 eventually covered 39 universities, all of which were also part of Project 211. 
Together, these two projects established a hierarchy in which Project 211 universities formed a broad group of nationally supported institutions, Project 985 universities constituted a more selective subset, and the C9 universities occupied its highest levels. 
At the very top stand Peking University and Tsinghua University, often called the \textit{Top 2}, which symbolize the highest level of prestige and opportunity in China’s university system. 

Most Project 211 universities are located in major cities and occupy the top admission band nationwide. Their prestige and strong resource base make them the primary target of high-scoring applicants. Attending these elite universities is widely associated with better labor-market outcomes and lasting reputation effects, prompting many top students to focus their applications on 211 institutions within the first-tier band. Together, the college choice band system and the 211 framework create a layered hierarchy that shapes how students compete for admission and how subsequent mechanisms, such as the Chinese Parallel (CP) system, function within it.

\subsection{Guidance cutoffs in practice}
\label{ap:subsec:guidance_cutoff_practice}

In China's NCEE admission system, students observe their examination scores and the provincial admission control cutoffs before submitting their application portfolios. 
These control cutoffs are determined by provincial education authorities for different admission batches and establish minimum score requirements for the corresponding batches. 
They do not represent university-specific admission cutoffs. 

When selecting universities, students refer to historical admission scores, score rankings, university admission quotas, and other publicly available information. 
Some universities also provide estimated admission scores or application advice through their admission offices. 
However, such information is indicative rather than binding, and its availability and accuracy vary across universities and students. 
Thus, unlike the assumption in our model, students do not observe a complete set of university-specific guidance cutoffs that determines their score eligibility. 

After students submit their portfolios, university-specific admission cutoffs are determined through the centralized admission procedure. 
The realized cutoffs depend on the submitted portfolios, applicants' NCEE scores, and university capacities. 
Universities with vacant seats may participate in supplementary admission rounds, in which eligible students submit new applications. 
However, these supplementary rounds do not constitute a continuous adjustment of guidance cutoffs in response to proposal demand. 

Thus, the guidance cutoffs in our model represent simplified score-eligibility thresholds, while the t{\^a}tonnement process provides a mechanism for determining their equilibrium values rather than describing the actual NCEE admission procedure. 

\subsection{Chinese Parallel (CP) mechanism} \label{ap:subsec:cp} 
Before introducing the CP mechanism, we first describe the Immediate Acceptance (IA) mechanism, also known as the Boston mechanism, which was prevalent in Chinese college admissions during the 1980s and 1990s. 
The algorithm of the IA mechanism can be summarized as follows. 
\begin{enumerate}[itemsep=0pt, topsep=0pt, parsep=0pt, partopsep=0pt]
    \item All students submit their portfolios. 
    The portfolio is a ranked list of universities that a student applies to, and its number of universities, denoted $j^{\text{max}}$, is predetermined. 
    \item In round 1, each university admits students who list it as their first choice by NCEE score ranking, up to its maximum quota. 
    \item In round $j$ ($2 \leq j \leq j^{\text{max}}$), if a university still has vacant seats, it admits students who list it as their $j$th choice according to the same rule as in round 1. 
\end{enumerate}

The Chinese Parallel (CP) mechanism was first adopted by Hunan province in 2001 and subsequently became prevalent nationwide. 
By the time of the 2017 NCEE, parallel admission procedures were already widely implemented, including in Beijing and Tianjin. 
The algorithm of the CP mechanism is as follows. 
\begin{enumerate}[itemsep=0pt, topsep=0pt, parsep=0pt, partopsep=0pt]
    \item The MOE sorts students by their NCEE scores and processes them from the highest score downward. 
    \item For each student, the mechanism checks the universities in portfolio order. 
    If the first-choice university has remaining capacity, the student is admitted. Otherwise, the mechanism proceeds to the second choice and continues in the same manner. 
    \item If none of the $j^{\text{max}}$ listed universities has remaining capacity, the student leaves the choice band without an assignment. 
\end{enumerate}
This procedure terminates when all students have been processed or all universities have filled their capacities. 
A student contributes to university $n$'s proposal demand $\ell_n$ only if all portfolio choices ranked above $n$ have rejected the student because their capacities were already exhausted. Thus $\ell_n$ can exceed $k_n$, while realized enrollment is capped at $k_n$.

Table \ref{tab:admission_example} illustrates an example of admission results under CP and IA mechanisms. 
There are 4 students, A, B, C, and D, with hierarchical NCEE scores, where A has the highest NCEE score. 
There are 3 universities, $n_1$, $n_2$, and $n_3$, with hierarchical qualities, where $n_1$ has the highest quality. 
The exogenous capacities of universities $n_1$, $n_2$, and $n_3$ are 1, 1, and 2, respectively. 
The columns named `CP' and `IA' in the Table \ref{tab:admission_example} give the admission results under the CP mechanism and the IA mechanism, respectively. 

\begin{table}[!t]
\normalsize
    \caption{A 4-student and 3-university Example of Admission Systems}
    \begin{center}
        \begin{tabular}{lrr||lrrr}
            \toprule
            {Student} & {$j_1$} & {$j_2$} & {University} & {Capacity} & {CP} & {IA} \\
            \midrule
            A & $n_1$ & $n_2$ & $n_1$ & 1 & A    & A \\
            B & $n_1$ & $n_2$ & $n_2$ & 1 & B    & C \\
            C & $n_2$ & $n_3$ & $n_3$ & 2 & C, D & D \\
            D & $n_2$ & $n_3$ &       &   &      &   \\
            \bottomrule
        \end{tabular}
    \end{center}
    \label{tab:admission_example}
\end{table}

\subsection{Portfolio manipulation} \label{ap:subsec:portfolio_manipulation} 
The example in Table \ref{tab:admission_example} illustrates application strategies under the two mechanisms. 
The high-score students (A and B) list the high-quality university $n_1$ as their first choice, while choosing the medium-quality university $n_2$ as their safeguard university. 
Meanwhile, low-score students (C and D) list the medium-quality university $n_2$ as their first choice, while choosing the low-quality university $n_3$ as their safeguard university. 
In addition, the admission results of CP and IA are very different. 
As the second highest scored student, B is not admitted by any university under IA. 

This example illustrates that students have less incentive to manipulate their portfolios under CP than under IA. 
\cite{chen2017chinese} investigate these mechanisms, and we conclude their findings as follows. 
\begin{itemize}[itemsep=0pt, topsep=0pt, parsep=0pt, partopsep=0pt]
\item When $j^{\text{max}} = 1$, the CP mechanism collapses to the IA mechanism. 
When $j^{\text{max}} = \infty$, the CP mechanism becomes the Delayed Acceptance (DA) mechanism. 
\item For $j^{\text{max}} \in \{1, \ 2, \ \dots, \ \infty \}$, DA is the only mechanism that is strategy irrelevant. 
Furthermore, DA is the only mechanism that is stable. 
\item Compared to IA, the CP mechanism is less manipulable and more stable. 
\end{itemize}
\cite{chen2017chinese} show that the CP mechanism is less manipulable and more stable than the IA mechanism. 
Motivated by this theoretical result and the experimental evidence in \cite{chen2019chinese}, we assume that students order the universities in their selected portfolios according to their true preferences. 

\subsection{Shadow education} \label{ap:subsec:shadow_education}
Shadow education refers to fee-based supplementary instruction outside regular school hours, including after-school classes, private tutoring, and online programs. 
The industry expanded rapidly with competition for selective-university admission, with its estimated market size increasing from approximately CNY 200 billion in 2011 to over CNY 560 billion by 2021. 
Government regulation intensified in 2018 and especially following the 2021 “Double Reduction” policy, which imposed substantial restrictions on for-profit academic tutoring. 
Nevertheless, household demand for supplementary education persisted. 

Families always spend a considerable share of their income on education, and the financial burden is particularly high in major cities. 
According to the 2017 China Household Survey on Educational Finance, annual household education expenditure per student averaged CNY 8,143 across preschool and primary and secondary education, with CNY 10,100 in urban areas and CNY 3,936 in rural areas.
By the 2018 to 2019 academic year, this figure rose to about 11,300 CNY, with urban families spending about 1.7 times more than rural ones. Among families who invest in shadow education, however, the cost is much higher. Media reports in 2018 indicated that parents who enrolled their children in after-school tutoring spent an average of 12,000 CNY per year, with some high-end cases reaching 300,000 CNY annually. By 2020, in major cities such as Beijing and Shanghai, prices for small-group or one-on-one tutoring had risen sharply, often costing several hundred to over 1,000 CNY per session, especially for exam-focused subjects and experienced tutors.

\section{Ability-income Distribution} \label{ap:sec:ay}
This section illustrates two ways to derive $(A, Y)$ distribution under different assumptions.
Specifically, we use the formula of Appendix \ref{ap:subsec:ay:a_solely} as in the main text.

\subsection{HSEE score determination, Ability solely} \label{ap:subsec:ay:a_solely}

Denote $Z$ and $z_0$ as the HSEE score and the regular high school admission cutoff, respectively.
The key assumption is that $Z$ is solely determined by the student's latent ability $A$ and is independent of disposable income $Y$.
Formally, let
\begin{equation*}
Z=h^{\text{HSEE}}(A), \quad h^{\text{HSEE}}\text{ is strictly increasing},
\end{equation*}
so that admission to regular high school occurs iff $Z\ge z_0$.
Define the implied ability threshold $a_0 \equiv (h^{\text{HSEE}})^{-1}(z_0)$.
Since $\beta$ is the observed share of a cohort that enters regular high school, under the monotone mapping $h^{\text{HSEE}}$, this share equals the upper-tail probability of $A$.
\begin{equation*}
\beta = \mathbb{P}(Z\ge z_0) = \mathbb{P}\bigl(A\ge a_0\bigr) = 1-F_A(a_0),
\end{equation*}
where $F_A$ is the population CDF of ability.
Hence the distribution of ability among NCEE participants (who we take to be those admitted to regular high school) is the right-tail truncation of $F_A$ at $a_0$.
\begin{equation*}
F_{A | A \geq a_0}(a) = \mathbb{P}(A\le a | A \geq a_0) = \frac{F_A(a) - F_A(a_0)}{1 - F_A(a_0)}, \quad a \geq a_0.
\end{equation*}

\subsection{HSEE score determination, Ability-income jointly} \label{ap:subsec:ay:ay_jointly}

When $Z$ depends jointly on $(A, Y)$, regular-high-school admission is indicated by $\mathbf{1} \{ Z\geq z_0 \}$. 
The joint distribution is 
\begin{gather*}
    f_{A, Y, Z} (a, y, z) = f_{Z | A, Y} (z | a, y) f_{A, Y} (a, y).
\end{gather*}
The joint distribution of $(A,Y)$ among prospective students is given by 
\begin{align*}
    f_{\mathbf{1}\left\{ Z \geq z_0 \right\} = 1}(a, y) &\coloneqq f_{A, Y | Z} (a, y | Z \geq z_0) \\
    &= \frac{f_{A, Y, Z} (a, y, Z \geq z_0)}{\mathbb{P} \{Z \geq z_0\}}. 
\end{align*}
Since $\mathbb{P} \{Z \geq z_0\} = \beta$, we conclude that
\begin{gather*} \label{eq:pop_density}
    f_{\mathbf{1} \left\{ Z \geq z_0 \right\} = 1}(a, y) = \frac{1}{\beta} f_{A, Y} (a, y) \int_{z_0}^{\infty} f_{Z | A, Y} (z | a, y) \diff z. 
\end{gather*}

\section{First-step descriptive diagnostics}
\label{ap:sec:first_step_diagnostics}

Table \ref{tab:stage1_population_weighted_correlations} reports population-weighted associations between student endowments and simulated optimal NCEE scores across the Science and Liberal and Art tracks.

\begin{table}[!t]
\normalsize
\centering
\caption{Population-weighted correlations between student endowments and simulated optimal NCEE scores}
\label{tab:stage1_population_weighted_correlations}
\normalsize
\begin{tabular}{lcccc}
\toprule
& \multicolumn{2}{c}{Science track} & \multicolumn{2}{c}{Liberal and Art track} \\
\cmidrule(lr){2-3}\cmidrule(lr){4-5}
Province & $\operatorname{Corr}(A,G^*)$ & $\operatorname{Corr}(Y,G^*)$ & $\operatorname{Corr}(A,G^*)$ & $\operatorname{Corr}(Y,G^*)$ \\
\midrule
Beijing   & 0.405 & 0.619 & 0.346 & 0.728 \\
Hebei     & 0.335 & 0.877 & 0.399 & 0.830 \\
Henan     & 0.464 & 0.787 & 0.501 & 0.728 \\
Hubei     & 0.396 & 0.861 & 0.410 & 0.841 \\
Guangdong & 0.649 & 0.706 & 0.607 & 0.711 \\
\bottomrule
\end{tabular}
\vspace{1mm}

\parbox{0.92\textwidth}{\small \textit{Notes.} Correlations are Pearson correlations calculated with the reconstructed population weights used in the first-step figures. Each cell's population mass is divided equally across its fixed simulation draws.}
\end{table}

\subsection{Pooled parameter-sensitivity diagnostics}\label{ap:subsec:pooled_parameter_sensitivity}

The diagnostics cover all fourteen parameters in fifty province-track markets. 
Normalizing each interval by its estimation-bound width, the median widths at the 0.1\% RMSE threshold are $2.17\times10^{-4}$, $3.56\times10^{-4}$, and $1.69\times10^{-4}$ for $\alpha_1$, $\alpha_2$, and $\alpha_3$. 
For $\theta_1$, $\gamma_1$, and $\gamma_2$, the corresponding widths are 1.36\%, 0.327\%, and 0.164\%. 
The $\theta_2$--$\theta_5$ medians range from 19.5\% to 32.0\%, while $\theta_6$ and $\theta_7$ reach 79.1\% and 94.3\%. 

At this threshold, 287 of 1,400 search directions are bound-censored, including 50\% of the $\theta_6$ directions and 62\% of the $\theta_7$ directions. 
Another five directions start at a parameter bound. 
Tightening the threshold to 0.05\% narrows 603 of the 700 intervals, while 97 remain unchanged. 
The median widths of $\theta_6$ and $\theta_7$ remain 73.7\% and 83.8\%, with censoring rates of 47\% and 57\%. 
The finite-simulation criterion also exhibits plateaus and jumps due to score rounding. 

\subsection{Sensitivity of Enrollment Welfare to University Valuation}
\label{app:gd_p985_sensitivity}

We consider the Guangdong Science-track market and reduce the Project 985 valuation coefficient $\theta_5$ from its reference estimate of CNY 8,265.31 to the lower parameter bound of CNY 1,000. 
The remaining thirteen parameters, student population weights, university characteristics, and preference draws are held fixed. 
We recompute optimal NCEE scores and solve the application-and-admission equilibrium under the alternative parameter vector. 
The 500-seat entry experiment is then evaluated relative to the corresponding baseline equilibrium under the same parameters. 

The alternative parameterization reduces the simulated NCEE score CDF RMSE from 0.017440 to 0.017250. 
Mean enrollment value for the full simulated population declines by 1.16\%. 
The income-ranked Gini coefficient remains positive at all 33 ability levels where it is defined, representing 23.64\% of the simulated population. 
Its peak remains at $A = 126$, while the rank correlation between the reference and alternative ability profiles is 0.9963. 
At $A = 120$, the coefficient changes by only 0.000274. 
However, the maximum absolute change across valid ability levels reaches 0.023988, indicating some sensitivity in the conditional welfare distribution. 

The mean CV from the 500-seat entry decreases by 5.58\%, from CNY 108.80 to CNY 102.73 per examinee. 
Under both parameter vectors, the entrant fills all 500 seats, approximately 500 assignments are displaced from the synthetic first-tier alternative, and total first-tier CP enrollment remains unchanged. The distribution of gains nevertheless changes. 
The ability level with the highest mean CV shifts from 131 to 123. 
Under the alternative parameters, negative CV occurs for simulated types representing only 0.0005\% of the population. 

The change in total enrollment value can be decomposed into a direct change in university valuations, evaluated at the reference assignments, and the remaining change in assignments and representative destinations under the alternative valuations. The direct component is CNY -61.385 million, while the assignment and representative-destination component is CNY 8.366 million. Their sum gives the total change of CNY -53.018 million. 

\section{Functional Form Specification}
\label{ap:sec:functional_form}

This section presents the functional forms used in the structural estimation and numerical simulations.

\subsection{Education investment function}
\label{ap:subsec:education_investment}

We specify NCEE score production as
\begin{equation}
    \label{eq:NCEE_determination}
    G = A + \alpha_2 \left( \frac{A}{10} \right)^4
    + \left( \alpha_1 + \alpha_3 A^{1/2} \right)H^{1/2},
\end{equation}
where $\alpha_1 > 0$, $\alpha_2 > 0$, and $\alpha_3 \geq 0$.
The parameters govern the contribution of education investment, latent ability, and their interaction to NCEE scores. 

The square-root term implies diminishing returns to educational investment in score production, while the fourth-power term allows the contribution of ability to increase nonlinearly. 
The scaling of $A$ by ten follows the parameterization used in estimation.
The corresponding coefficient on $A^4$ is $10^{-4}\alpha_2$. 

Inverting Equation \eqref{eq:NCEE_determination} gives the education investment required to attain score $G$: 
\begin{equation}
    \label{eq:education_investment}
    H(G | A) = \left( \frac{ \max \left \{0, G - A - \alpha_2(A / 10)^4 \right\}}{\alpha_1 + \alpha_3 A^{1/2}} \right)^2. 
\end{equation}
Equation \eqref{eq:education_investment} implies zero investment below the score attainable without additional expenditure and remains subject to the budget constraint \eqref{eq:npg}. 

\subsection{Utility function}
\label{ap:subsec:utility_function}

Enrollment utility is quasi-linear in consumption: 
\begin{equation}
    u_n = Y - H(G | A) + \sum_{r = 1}^{9}\theta_r \varphi_{n, r} + \varepsilon_{sn}, 
\end{equation}
where $\phi_n = \sum_{r = 1}^{9}\theta_r \varphi_{n, r}$ is the systematic enrollment value. 
The first university characteristic, $\varphi_{n, 1}$, is the university quality index. 

The characteristics $\varphi_{n, 2}$ through $\varphi_{n, 7}$ indicate second-tier status, first-tier status, Project 211, Project 985, C9, and Top-2 status, respectively. 
The eighth characteristic measures the difference in provincial prosperity between the university's location and the student's province. 
The ninth characteristic indicates a local university, including the synthetic first-tier alternative constructed for the corresponding province. 

\subsection{Subjective probability}
\label{ap:subsec:subjective_probability}

Students' subjective admission probabilities are specified by
\begin{equation}
    \mathbb{P}_n(G) = \frac{1}{1 + \exp \left[ -\left( \gamma_1 + \gamma_2(G-g_{-1, n}) \right) \right]}. 
\end{equation}
Parameter $\gamma_1$ determines the baseline probability, while $\gamma_2$ governs its response to the difference between the target score and the previous year's realized admission cutoff. 

At the application stage, $\mathbb{P}_n(G^*)$ enters portfolio construction as specified in Assumption \ref{ass:truncation}.

\section{Sequential CP proposal demand and cutoff adjustment}
\label{ap:subsec:cutoff_adjustment}

Given $\mathbf q$, Assumptions 1 and 2 determine $\mathscr E(\mathbf q)$ and $\Pi$. 
During sequential CP, only student mass that actually reaches university $n$ contributes to $\ell_n(\mathbf q)$, including proposals rejected after capacity is exhausted. 
The resulting $e_n(\mathbf q)$ and $g_n(\mathbf q)$ enter the cutoff map $\mathcal T(\mathbf q)$. 

\section{Numerical equilibrium search and diagnostics}
\label{ap:sec:numerical_equilibrium_diagnostics}

The numerical search starts from $q_n^{(0)}=g_{-1,n}$ for each real university, with an admissible lower bound equal to 0.90 times the current institutional first-tier cutoff. 
The synthetic first-tier cutoff is fixed at the current institutional threshold. 
At each iteration, $G^*$, population weights, and preference draws remain fixed, and portfolios follow Assumption 2 with $j^{\max}=6$. 

The rank map is constructed from the simulated first-tier score distribution.
If distinct simulated scores are ordered as $g_1>\cdots>g_B$ with population masses $m_b$, then 
\begin{equation*}
\rho(g) = \sum_{b = 1}^{B} m_b \mathbf{1} \{ g_b \geq g \}. 
\end{equation*} 
The generalized inverse of $\rho(g)$ implements the cutoff map $\mathcal{T} (\mathbf{q})$ described in Section \ref{subsec:equilibrium}, with $\tau_Q = 0.5$. 
Because $\rho(g)$ is a step function, a nonzero requested rank adjustment need not change $q_n$. 

Numerical acceptance follows Equation \eqref{eq:condition}, with $\tau_{\mathcal{T}} = 10^{-5}$, together with the CP accounting identities and $q_n\leq g_n$ whenever $e_n > 0$. 
The iteration limit is 500, and short cycles are checked at lags two through four. 
Non-converged cases retain their minimum-gap iterates for diagnostics. 

Of the 50 baseline province-track markets, 47 satisfy the fixed-point criterion. 
Jilin Science, Guangxi Science, and Qinghai Science remain non-converged, with minimum recorded gaps of approximately 0.000357, 0.001591, and 0.010658, respectively. 
All ten markets reported in the cutoff-comparison figures satisfy the criterion. 

\section{Liberal and Art Track Results}\label{ap:sec:liberal_results}

\subsection{Parameter distributions}\label{ap:subsec:liberal_parameters}
\begin{figure}[!t]
    \centering
    \includegraphics[width=\linewidth]{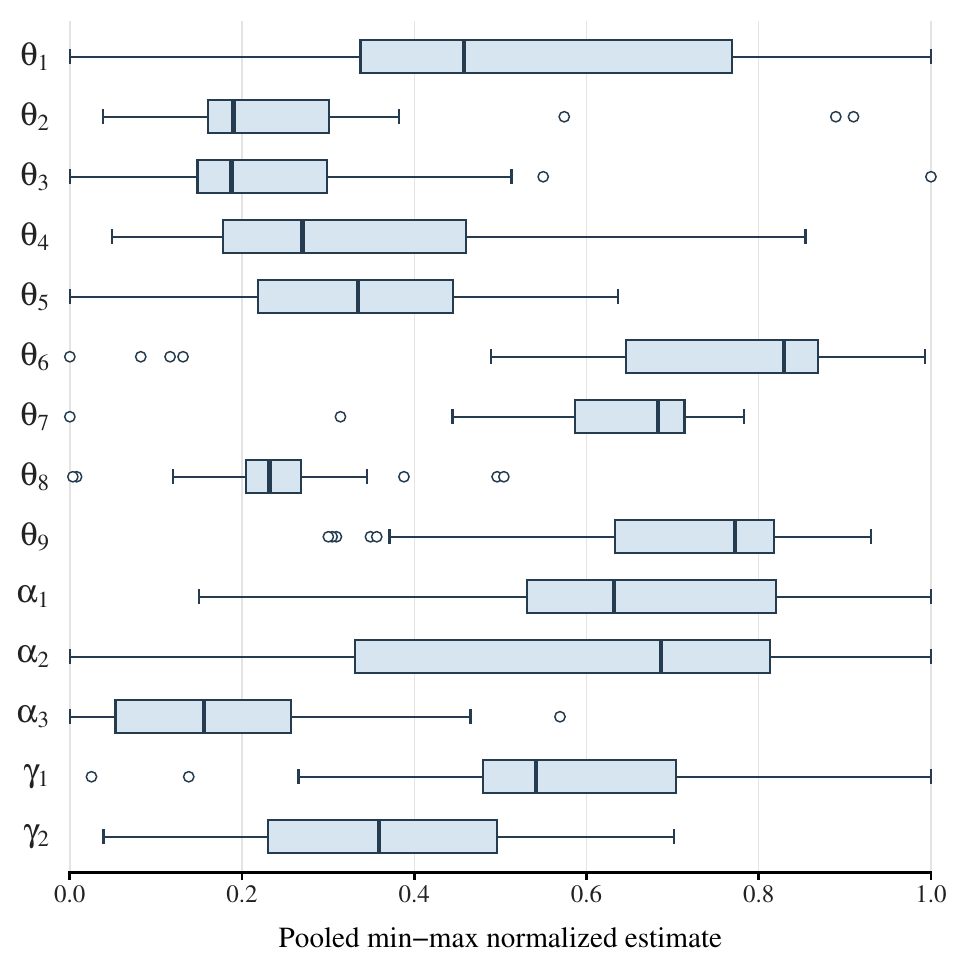}
    \captionsetup{font=normalsize,labelfont=normalsize, textfont=normalsize}
    \caption{Distribution of normalized parameter estimates across 25 provinces in the Liberal and Art track. Parameters are normalized across all 50 province-track markets, and the boxplot conventions match those in Figure \ref{fig:stage1_parameters_science}.}
    \label{fig:stage1_parameters_liberal}

\end{figure}

Figure \ref{fig:stage1_parameters_liberal} compares the Liberal and Art parameter distributions with the Science results in Section \ref{subsec:parameter_distribution}. 

In the Liberal and Art track, $\theta_1$ also exhibits substantial dispersion. 
Compared with Science, $\theta_5$ has a lower median and a narrower interquartile range, whereas $\theta_9$ has a higher median and a more concentrated central distribution. 
The medians of $\alpha_1$ and $\alpha_2$ are higher, and that of $\alpha_3$ is lower. 
The relatively wide interquartile range of $\alpha_2$ indicates pronounced variation across provinces. 
The Liberal and Art track also has a higher median for $\gamma_1$ and a lower median for $\gamma_2$, whose interquartile range is similar across tracks.

\subsection{First-step estimation and score surfaces}\label{ap:subsec:liberal_firststep}

\begin{figure}[t]
    \begin{minipage}[b]{\textwidth}
        \centering
        \includegraphics[width=\linewidth]{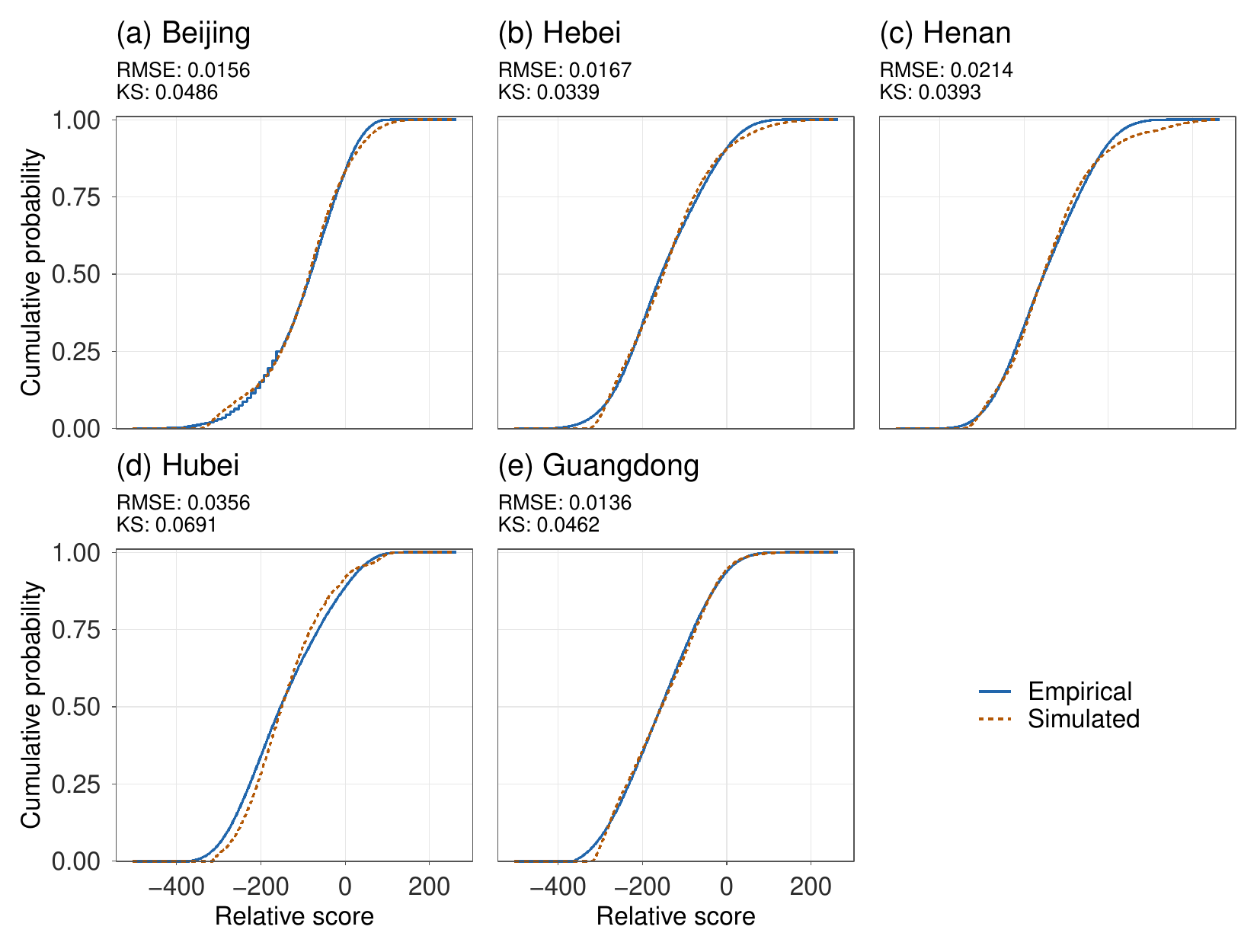}
        \captionsetup{width=.95\textwidth, font=normalsize}
        \captionof{figure}{
        Empirical and simulated NCEE score cumulative distributions for the Liberal and Art track in five provinces, 2017. Panels use the same axis scales.
        }
        \label{fig:stage1_cdf_liberal}
    \end{minipage}
\end{figure}

\begin{figure}[t]
    \begin{minipage}[b]{\textwidth}
        \centering
        \includegraphics[width=\linewidth]{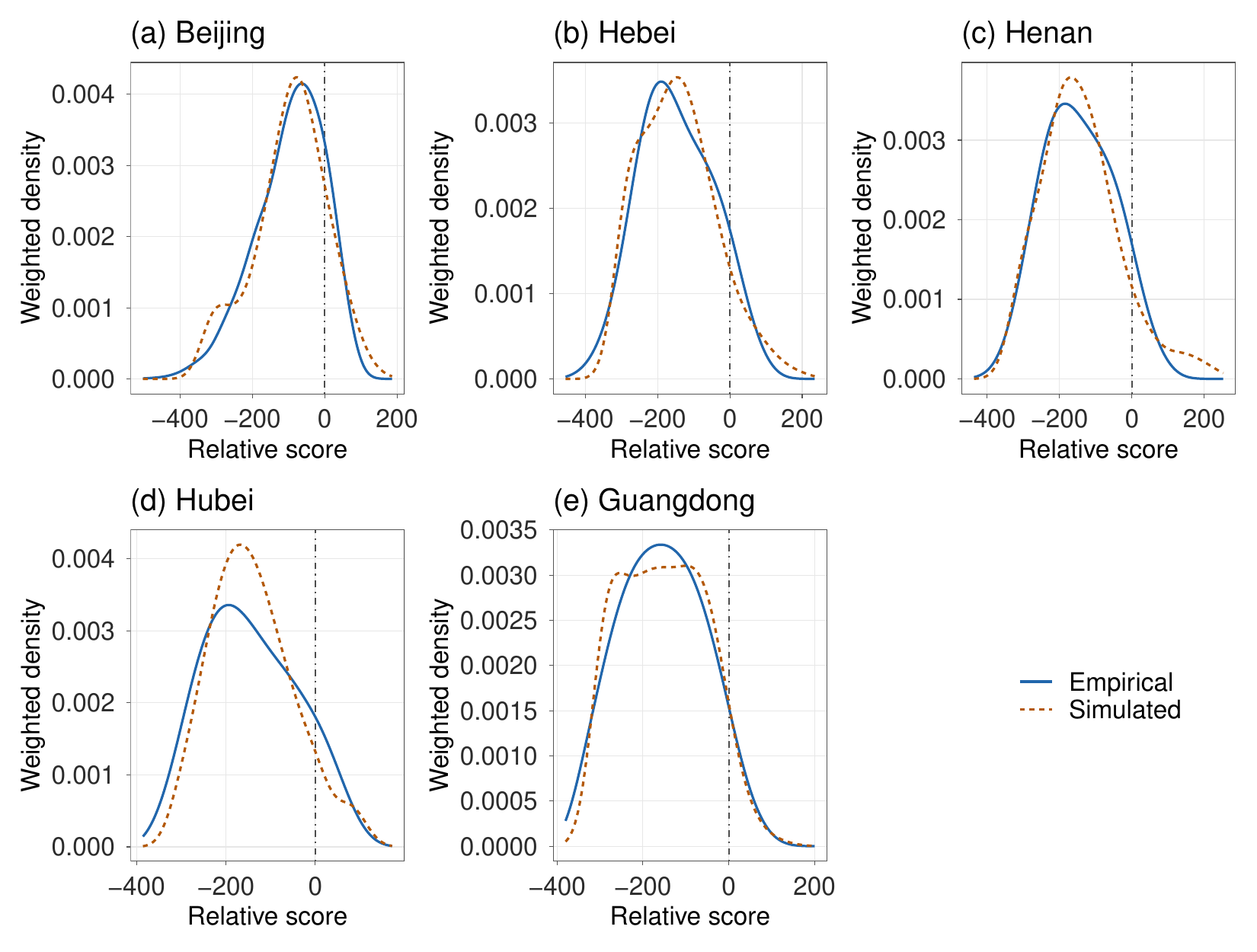}
        \captionsetup{width=.95\textwidth, font=normalsize}
        \captionof{figure}{
        Empirical and simulated NCEE score densities for the Liberal and Art track in five provinces, 2017. Axes vary by province. The dot-dash line marks the previous-year empirical first-tier cutoff.
        }
        \label{fig:stage1_pdf_liberal}
    \end{minipage}
\end{figure}

Figures \ref{fig:stage1_cdf_liberal} and \ref{fig:stage1_pdf_liberal} show that the Liberal and Art RMSE ranges from 0.0136 to 0.0356 and the KS statistic from 0.0339 to 0.0691. 
Guangdong has the lowest RMSE, while Hebei has the lowest KS statistic. 
The remaining density differences mainly concern peak shapes and tails. 

\begin{figure}[t]
    \begin{minipage}[b]{\textwidth}
        \centering
        \includegraphics[width=\linewidth]{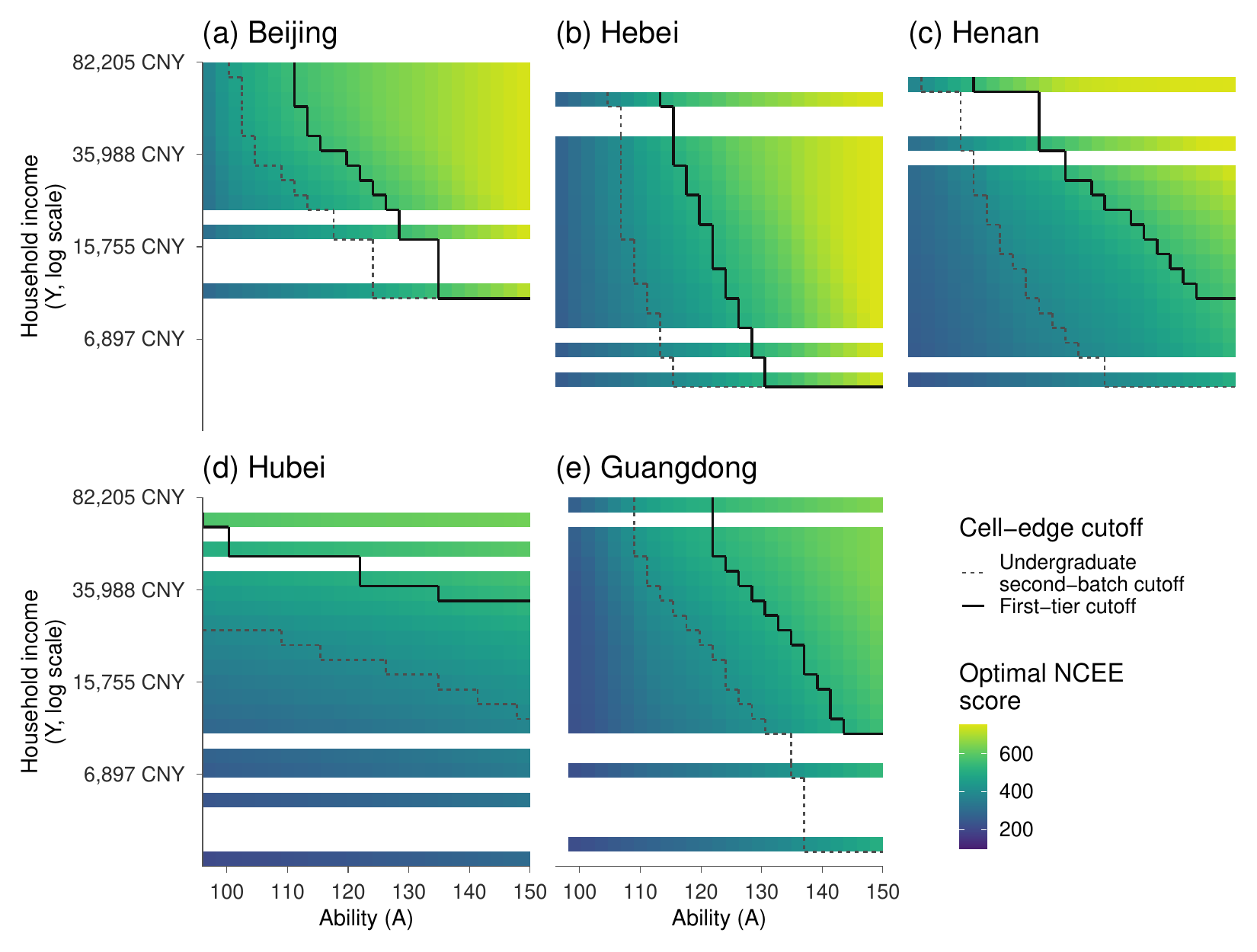}
        \captionsetup{width=.95\textwidth, font=normalsize}
        \captionof{figure}{
        Cell-level mean optimal NCEE scores over the simulated ability-income support for the Liberal and Art track, 2017. Panels use the same axis scales. The boundaries mark the undergraduate second-tier and first-tier score thresholds.
        }
        \label{fig:ay_gopti_liberal}
    \end{minipage}
\end{figure}

\begin{figure}[t]
    \begin{minipage}[b]{\textwidth}
        \centering
        \includegraphics[width=\linewidth]{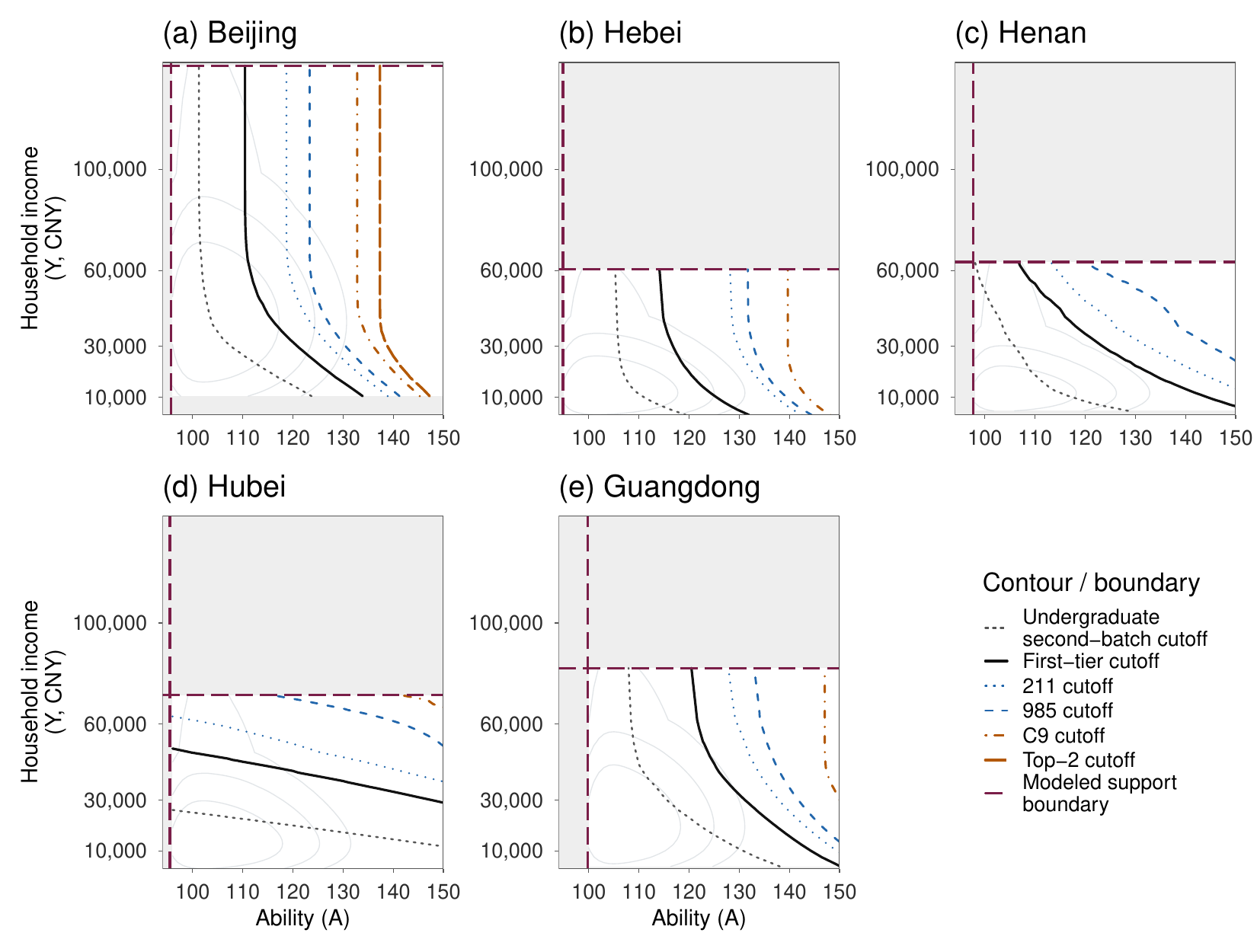}
        \captionsetup{width=.95\textwidth, font=normalsize}
        \captionof{figure}{
        Admission-tier contours over the simulated ability-income distribution for the Liberal and Art track, 2017. Very light grey curves are population-weighted joint-density contours enclosing approximately 50\%, 75\%, and 90\% of population mass. Light grey background shading marks regions outside the bounds of the saved simulated $(A,Y)$ support. Admission contours use minimum valid cutoffs within each institutional group.
        }
        \label{fig:ay_admission_liberal}
    \end{minipage}
\end{figure}

In the Liberal and Art track, the first-tier boundary is relatively steep in Beijing and Guangdong, while Hubei displays a comparatively flat boundary over much of the central support. 
These differences show that the ability-income combinations associated with reaching the first-tier threshold vary considerably across province-track markets.

\subsection{First-step parameter estimates}\label{ap:subsec:liberal_estimates}
Table \ref{tab:stage1_estimates_liberal} reports the estimated parameters and conditional near-optimal intervals for the Liberal and Art track, using the same definitions as Table \ref{tab:stage1_estimates_science}.

\begin{landscape}
\begin{table}[!t]
\centering
\caption{First-step parameter estimates and 0.1\% near-optimal intervals, Liberal and Art}
\label{tab:stage1_estimates_liberal}
\begingroup\normalsize
\setlength{\tabcolsep}{7pt}
\renewcommand{\arraystretch}{0.9}
\begin{tabular}{@{}lccccc@{}}
\toprule
Parameter & Beijing & Hebei & Henan & Hubei & Guangdong \\
\midrule
$\theta_{1}$ & \shortstack{$0.9851$\\$[0.9848, 0.9857]$} & \shortstack{$0.5897$\\$[0.5888, 0.5902]$} & \shortstack{$0.9810$\\$[0.9619, 0.9844]$} & \shortstack{$1.2127$\\$[1.1844, 1.6922]$} & \shortstack{$1.0290$\\$[1.0287, 1.0325]$} \\
$\theta_{2}$ & \shortstack{$2.8105$\\$[2.7848, 2.8309]$} & \shortstack{$3.5774$\\$[3.5598, 3.5823]$} & \shortstack{$3.1604$\\$[1.7358, 3.1945]$} & \shortstack{$4.1390$\\$[1.0000^{\dagger}, 10.0000^{\dagger}]$} & \shortstack{$2.9231$\\$[2.9097, 2.9635]$} \\
$\theta_{3}$ & \shortstack{$3.5169$\\$[3.4892, 3.5360]$} & \shortstack{$4.0262$\\$[4.0027, 6.3439]$} & \shortstack{$3.9835$\\$[1.0000^{\dagger}, 4.0935]$} & \shortstack{$4.3204$\\$[2.7228, 15.0000^{\dagger}]$} & \shortstack{$4.4914$\\$[4.0198, 4.5025]$} \\
$\theta_{4}$ & \shortstack{$7.5848$\\$[7.1959, 7.6082]$} & \shortstack{$8.2193$\\$[8.0971, 8.3289]$} & \shortstack{$5.6962$\\$[1.0000^{\dagger}, 5.8059]$} & \shortstack{$6.2618$\\$[5.2736, 20.0000^{\dagger}]$} & \shortstack{$6.5617$\\$[5.6830, 6.6685]$} \\
$\theta_{5}$ & \shortstack{$8.8997$\\$[8.8258, 8.9523]$} & \shortstack{$8.3686$\\$[1.0000^{\dagger}, 8.6280]$} & \shortstack{$10.1572$\\$[1.0000^{\dagger}, 10.5077]$} & \shortstack{$10.9942$\\$[10.0736, 25.0000^{\dagger}]$} & \shortstack{$14.4077$\\$[12.3114, 14.6329]$} \\
$\theta_{6}$ & \shortstack{$7.8637$\\$[7.5551, 7.9962]$} & \shortstack{$2.6549$\\$[0.0000^{\dagger}, 3.5636]$} & \shortstack{$7.4680$\\$[0.0000^{\dagger}, 8.0291]$} & \shortstack{$7.6711$\\$[1.3858, 10.0000^{\dagger}]$} & \shortstack{$8.0385$\\$[4.8391, 10.0000^{\dagger}]$} \\
$\theta_{7}$ & \shortstack{$7.5420$\\$[7.0714, 7.6290]$} & \shortstack{$8.4633$\\$[0.0000^{\dagger}, 10.0000^{\dagger}]$} & \shortstack{$7.6869$\\$[0.0000^{\dagger}, 9.6963]$} & \shortstack{$8.0956$\\$[0.0000^{\dagger}, 10.0000^{\dagger}]$} & \shortstack{$7.7208$\\$[2.7101, 10.0000^{\dagger}]$} \\
$\theta_{8}$ & \shortstack{$0.0750$\\$[0.0747, 0.0754]$} & \shortstack{$0.1375$\\$[0.0000^{\dagger}, 0.1462]$} & \shortstack{$0.0477$\\$[0.0000^{\dagger}, 0.0502]$} & \shortstack{$0.0915$\\$[0.0589, 0.5000^{\dagger}]$} & \shortstack{$0.0799$\\$[0.0781, 0.0923]$} \\
$\theta_{9}$ & \shortstack{$0.0140$\\$[-0.0095, 0.1091]$} & \shortstack{$5.3006$\\$[5.1422, 5.3187]$} & \shortstack{$0.9373$\\$[0.8203, 0.9966]$} & \shortstack{$7.3677$\\$[-12.0000^{\dagger}, 8.3624]$} & \shortstack{$-0.1264$\\$[-0.1331, 2.8191]$} \\
$\alpha_{1}$ & \shortstack{$1.407149$\\$[1.407149, 1.407149]$} & \shortstack{$1.204992$\\$[1.204846, 1.205097]$} & \shortstack{$1.302993$\\$[1.302719, 1.304041]$} & \shortstack{$1.820875$\\$[1.819787, 1.825199]$} & \shortstack{$1.063521$\\$[1.063521, 1.063640]$} \\
$\alpha_{2}$ & \shortstack{$0.0083189$\\$[0.0083175, 0.0083213]$} & \shortstack{$0.0099963$\\$[0.0099940, 0.0099990]$} & \shortstack{$0.0043723$\\$[0.0043698, 0.0043859]$} & \shortstack{$0.0010001$\\$[0.0010000^{\dagger}, 0.0010021]$} & \shortstack{$0.0056070$\\$[0.0055942, 0.0056086]$} \\
$\alpha_{3}$ & \shortstack{$0.004455$\\$[0.004455, 0.004472]$} & \shortstack{$0.015714$\\$[0.015699, 0.015724]$} & \shortstack{$0.066016$\\$[0.065994, 0.066116]$} & \shortstack{$0.000138$\\$[0.000036, 0.000587]$} & \shortstack{$0.016899$\\$[0.016874, 0.016909]$} \\
$\gamma_{1}$ & \shortstack{$0.8758$\\$[0.8752, 0.8764]$} & \shortstack{$0.6075$\\$[0.6065, 0.6075]$} & \shortstack{$-0.5723$\\$[-0.5728, -0.5701]$} & \shortstack{$1.4755$\\$[1.4242, 1.9219]$} & \shortstack{$0.9226$\\$[0.9226, 0.9255]$} \\
$\gamma_{2}$ & \shortstack{$0.009202$\\$[0.009202, 0.009208]$} & \shortstack{$0.011378$\\$[0.011247, 0.011381]$} & \shortstack{$0.009402$\\$[0.009283, 0.009421]$} & \shortstack{$0.010560$\\$[0.009122, 0.010818]$} & \shortstack{$0.012514$\\$[0.012505, 0.012522]$} \\
\bottomrule
\end{tabular}
\par\smallskip
\begin{minipage}{\linewidth}\normalsize
\textit{Notes.} Each cell reports the saved estimate above its 0.1\% near-optimal interval, holding the other thirteen coordinates fixed. $\dagger$ marks a bound-censored endpoint. The $\theta$ coefficients are in thousands of yuan per attribute unit. On the estimation scale, $\alpha_2$ multiplies $(A/10)^4$. Its equivalent coefficient on $A^4$ is $10^{-4}\alpha_2$. Coincident endpoints can arise from finite search resolution. The intervals report conditional numerical sensitivity along each parameter coordinate.
\end{minipage}
\endgroup
\end{table}
\end{landscape}

\subsection{Application and admission cutoffs}\label{ap:subsec:liberal_admission}
\begin{figure}[!t]
    \begin{minipage}[b]{\textwidth}
        \centering
        \includegraphics[width=\linewidth]{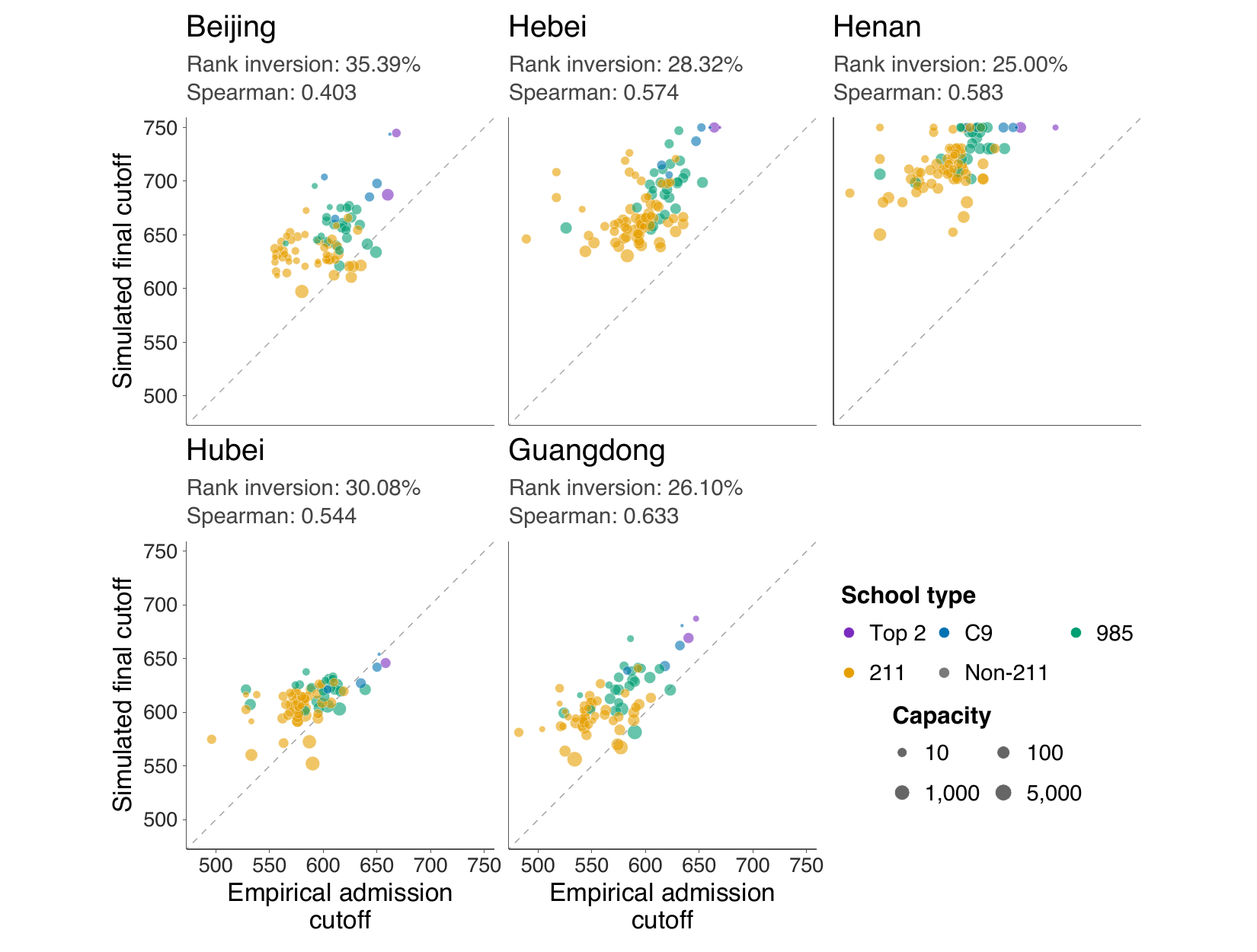}
        \captionsetup{width=.95\textwidth, font=normalsize}
        \captionof{figure}{
        Observed 2017 first-batch and simulated realized admission cutoffs for the Liberal and Art track in five provinces. Each point is a matched Project 211 university, and point size represents modeled capacity. Panels report the pairwise rank-inversion rate and Spearman correlation for the same matched universities.
        }
        \label{fig:stage23_cutoff_liberal}
    \end{minipage}
\end{figure}

Figure \ref{fig:stage23_cutoff_liberal} shows positive ranking agreement across the five Liberal and Art markets. 
The rank-inversion rate ranges from 25.00\% in Henan to 35.39\% in Beijing, while Spearman's correlation ranges from 0.403 in Beijing to 0.633 in Guangdong. 

\subsection{Income-related enrollment welfare}
\label{ap:subsec:liberal_welfare}

\begin{figure}[!t]
    \begin{minipage}[b]{\textwidth}
        \centering
        \includegraphics[width=\linewidth]{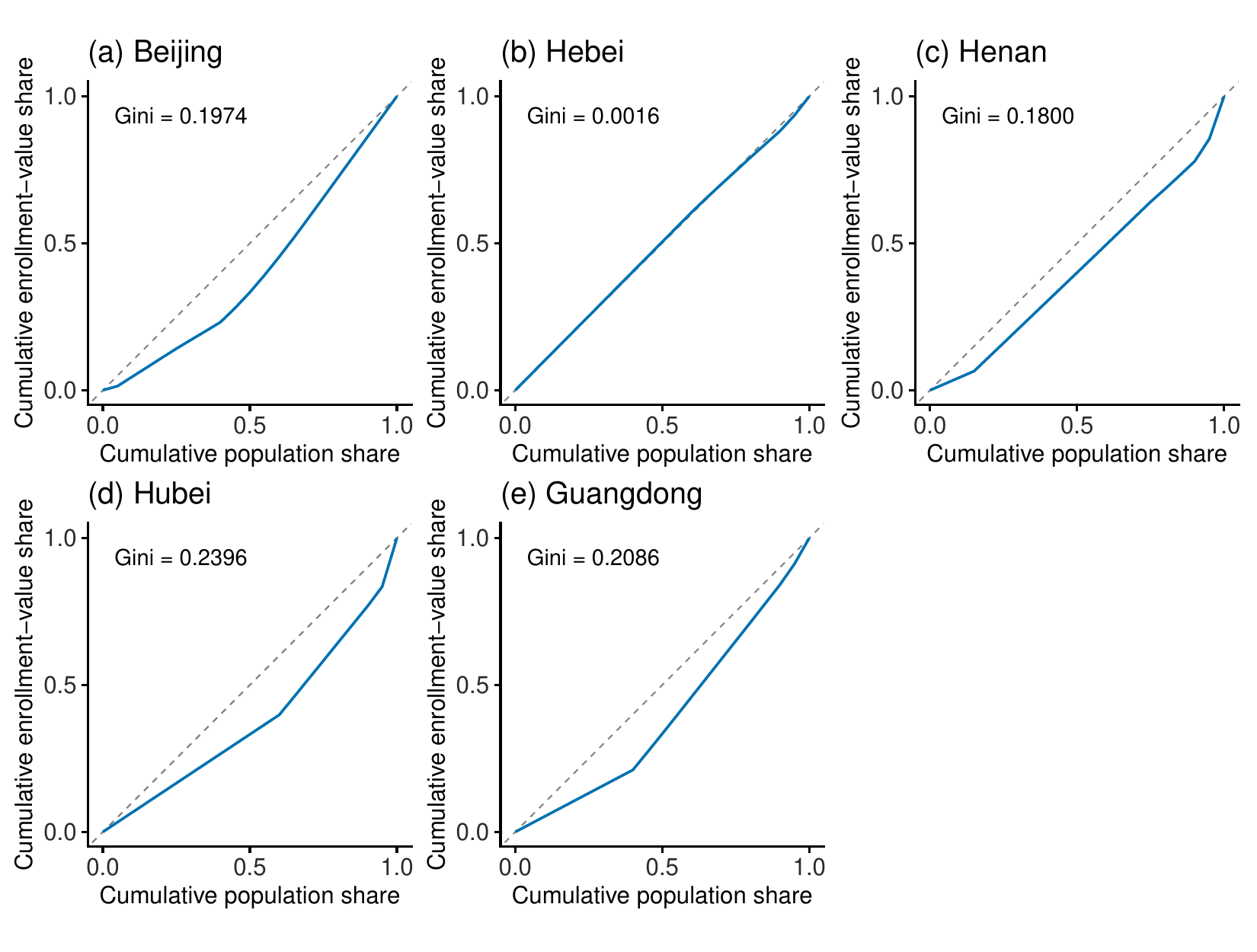}
        \captionsetup{width=.95\textwidth, font=normalsize}
        \captionof{figure}{
        Lorenz curves of enrollment welfare at $A=120$, Liberal and Art track.
        Population and welfare shares are accumulated in ascending household-income order over the complete simulated population at this ability level.
        The dashed line represents equality across income groups.
        }
        \label{fig:within_province_lorenz_A120_liberal}
    \end{minipage}
\end{figure}

\begin{figure}[!t]
    \begin{minipage}[b]{\textwidth}
        \centering
        \includegraphics[width=\linewidth]{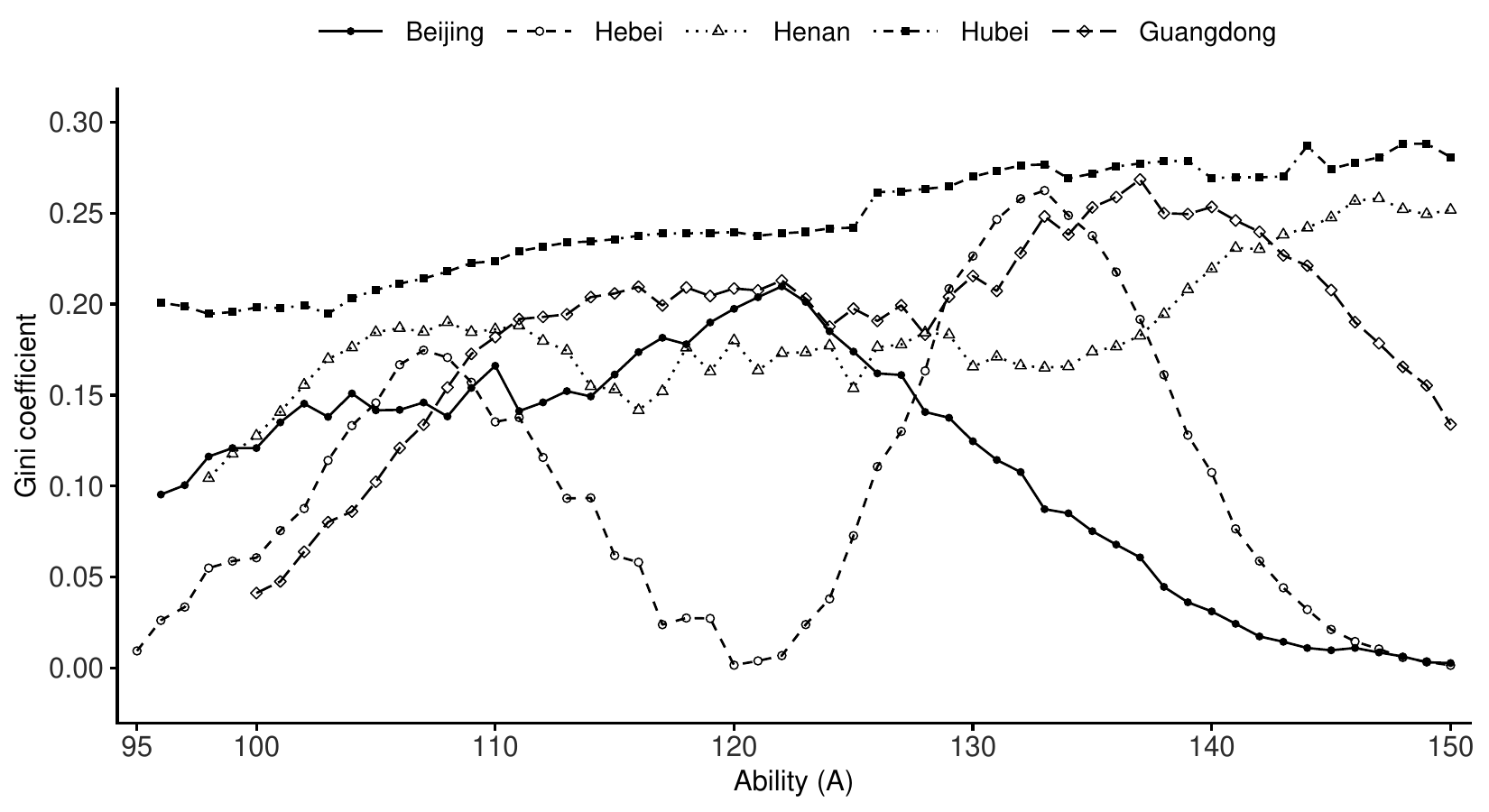}
        \captionsetup{width=.95\textwidth, font=normalsize}
        \captionof{figure}{
        Income-related Gini coefficient by latent ability in the Liberal and Art track.
        A single panel overlays the five provinces using monochrome line styles and point symbols.
        Values use all saved ability nodes, as in Figure \ref{fig:within_province_gini_ability_science}.
        }
        \label{fig:within_province_gini_ability_liberal}
    \end{minipage}
\end{figure}

Figures \ref{fig:within_province_lorenz_A120_liberal} and \ref{fig:within_province_gini_ability_liberal} report the Liberal and Art welfare results using the accounting rule in Section \ref{sec:welfare_equilibrium}. 

At $A = 120$, Hubei has the highest Gini coefficient, at 0.2396, followed by Guangdong at 0.2086, Beijing at 0.1974, and Henan at 0.1800. 
Hebei's coefficient is substantially smaller, at 0.0016, compared with 0.2123 in the Science track. 
The provincial ordering therefore differs considerably between the two tracks. 

Hebei Liberal and Art illustrates how enrollment assignments can generate offsetting income-related welfare differences. 
At $A = 120$, 26.85\% of students receive a first-tier CP assignment. 
The first twelve income groups receive no such assignment and have identical mean enrollment welfare. 
Beginning with the thirteenth group, an increasing share of students enters the synthetic first-tier alternative through CP. 

For some of these students, the assigned university has a lower enrollment value than an eligible representative second- or third-tier alternative evaluated using the same preference type. 
Among students receiving first-tier CP assignments, 53.26\% have an assigned enrollment value below at least one of these alternatives. 
Mean enrollment welfare consequently declines across some middle-income groups before increasing again as higher-income students gain access to individually modeled first-tier universities. 
The resulting Lorenz curve crosses the equality line, and the signed areas on opposite sides largely offset one another. 
This explains Hebei's Gini coefficient of 0.0016 at $A = 120$ without implying identical welfare across income groups. 

The income-related welfare concentration also varies with latent ability. 
In Beijing, the Gini coefficient falls to 0.0028 at $A = 150$, whereas Hebei exhibits a pronounced non-monotonic pattern, rising from 0.0016 at $A = 120$ to 0.2624 at $A = 133$ before declining to 0.0015 at $A = 150$. 
Henan's coefficient rises to 0.2581 at $A = 147$, while Hubei maintains a substantial income gradient at higher ability levels, reaching 0.2881 at $A = 149$. 
Guangdong also exhibits a non-monotonic profile, with a coefficient of 0.1338 at $A = 150$. 

\section{Additional Local University Entry Results}
\label{ap:sec:additional_cf}

\subsection{School-level cutoff changes in the five Science-track markets}
\label{ap:sec:counterfactual_results}

\begin{figure}[p]
    \centering
    \includegraphics[width=\linewidth]{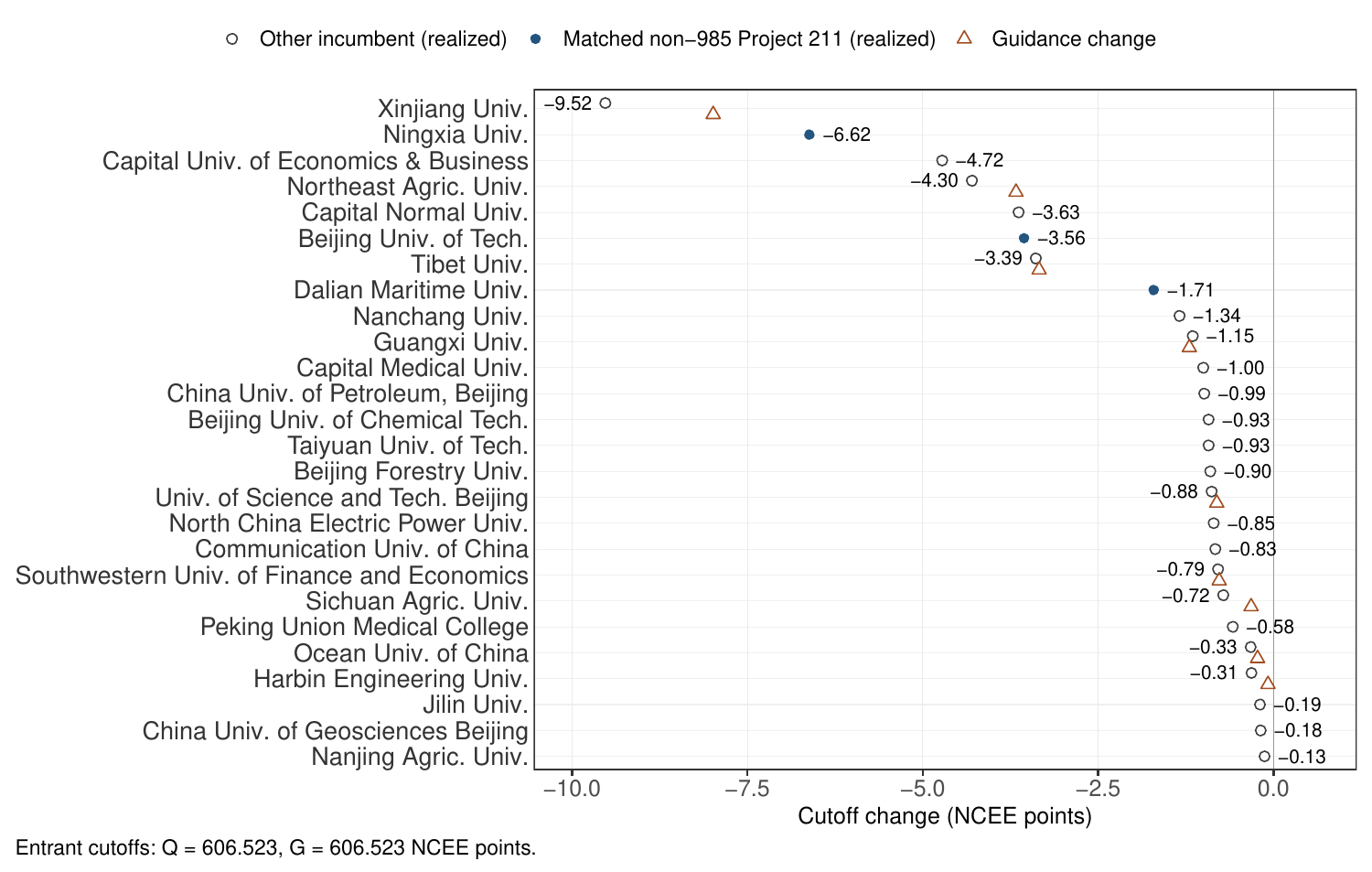}
    \caption{
    Incumbent cutoff changes after local Project 211 entry in Beijing, Science track.
    The figure displays 26 of 113 real incumbents, including all three matched non-985 Project 211 universities.
    The entrant's cutoff levels are annotated separately.
    }
    \label{fig:local_211_entry_beijing_cutoffs}
\end{figure}

\begin{figure}[p]
    \centering
    \includegraphics[width=\linewidth]{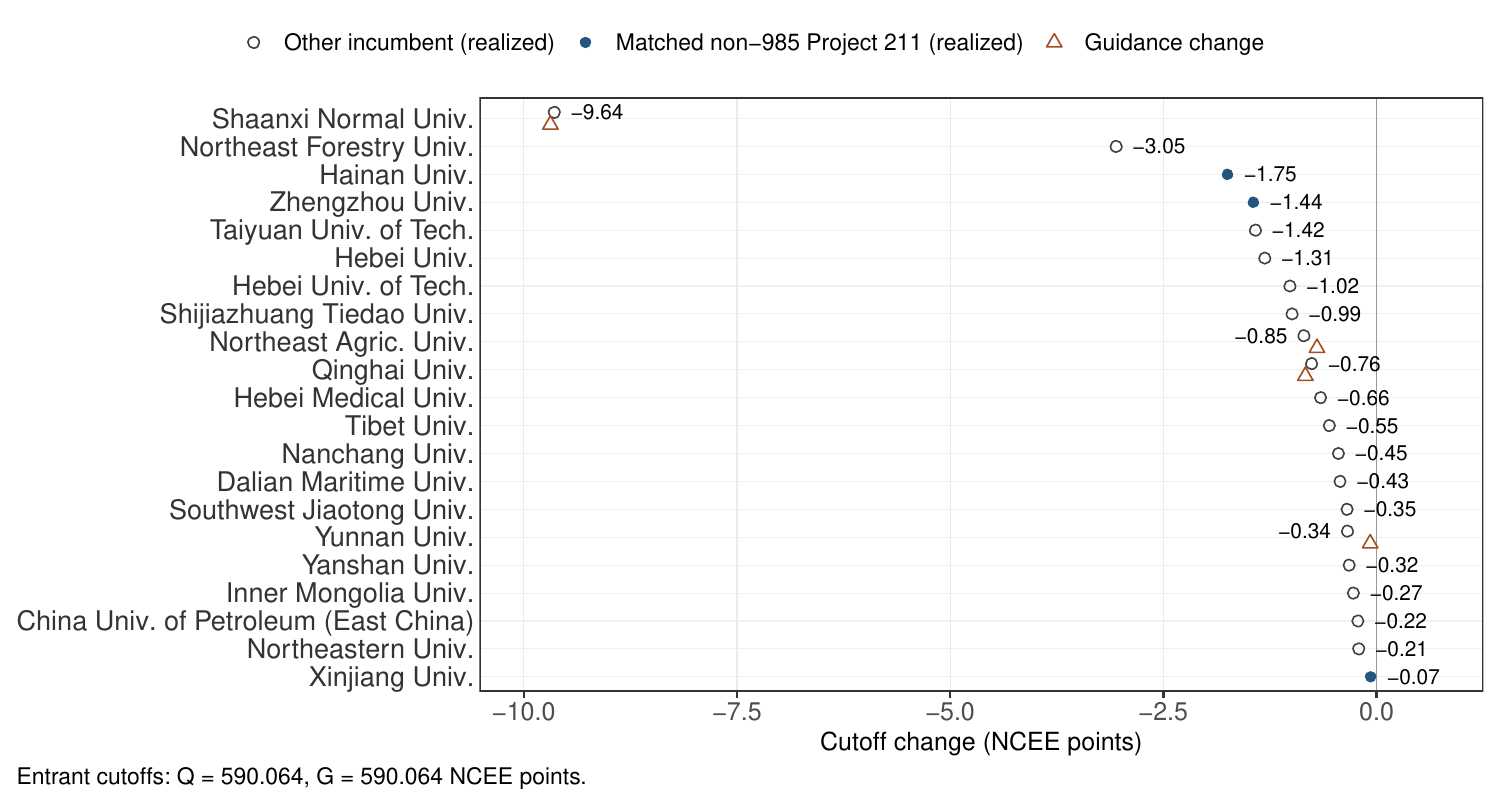}
    \caption{
    Incumbent cutoff changes after local Project 211 entry in Hebei, Science track.
    The figure displays 21 of 113 real incumbents, including all three matched non-985 Project 211 universities.
    The entrant's cutoff levels are annotated separately.
    }
    \label{fig:local_211_entry_hebei_cutoffs}
\end{figure}

\begin{figure}[p]
    \centering
    \includegraphics[width=\linewidth]{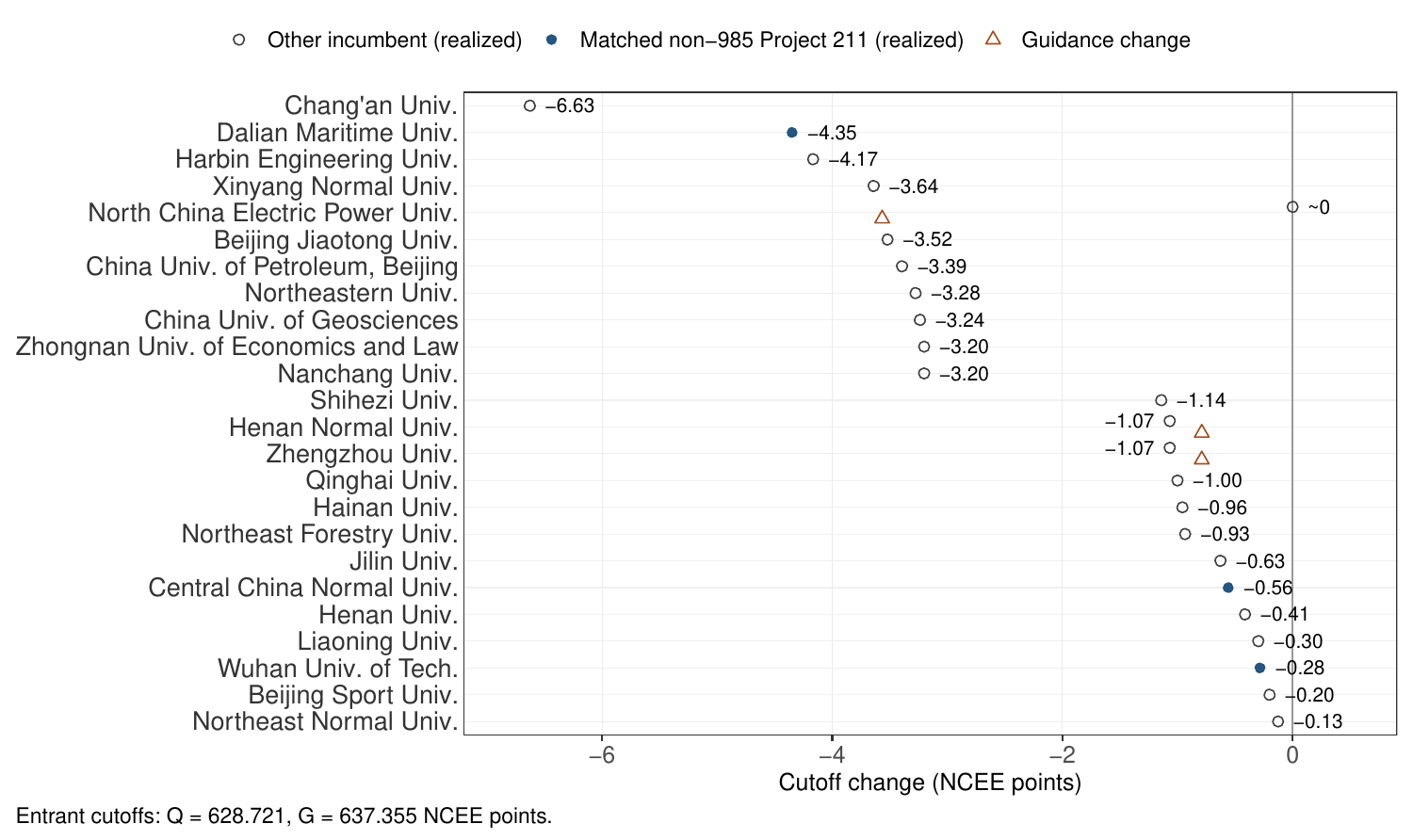}
    \caption{
    Incumbent cutoff changes after local Project 211 entry in Henan, Science track.
    The figure displays 24 of 113 real incumbents, including all three matched non-985 Project 211 universities.
    The entrant's cutoff levels are annotated separately.
    }
    \label{fig:local_211_entry_henan_cutoffs}
\end{figure}

\begin{figure}[p]
    \centering
    \includegraphics[width=\linewidth]{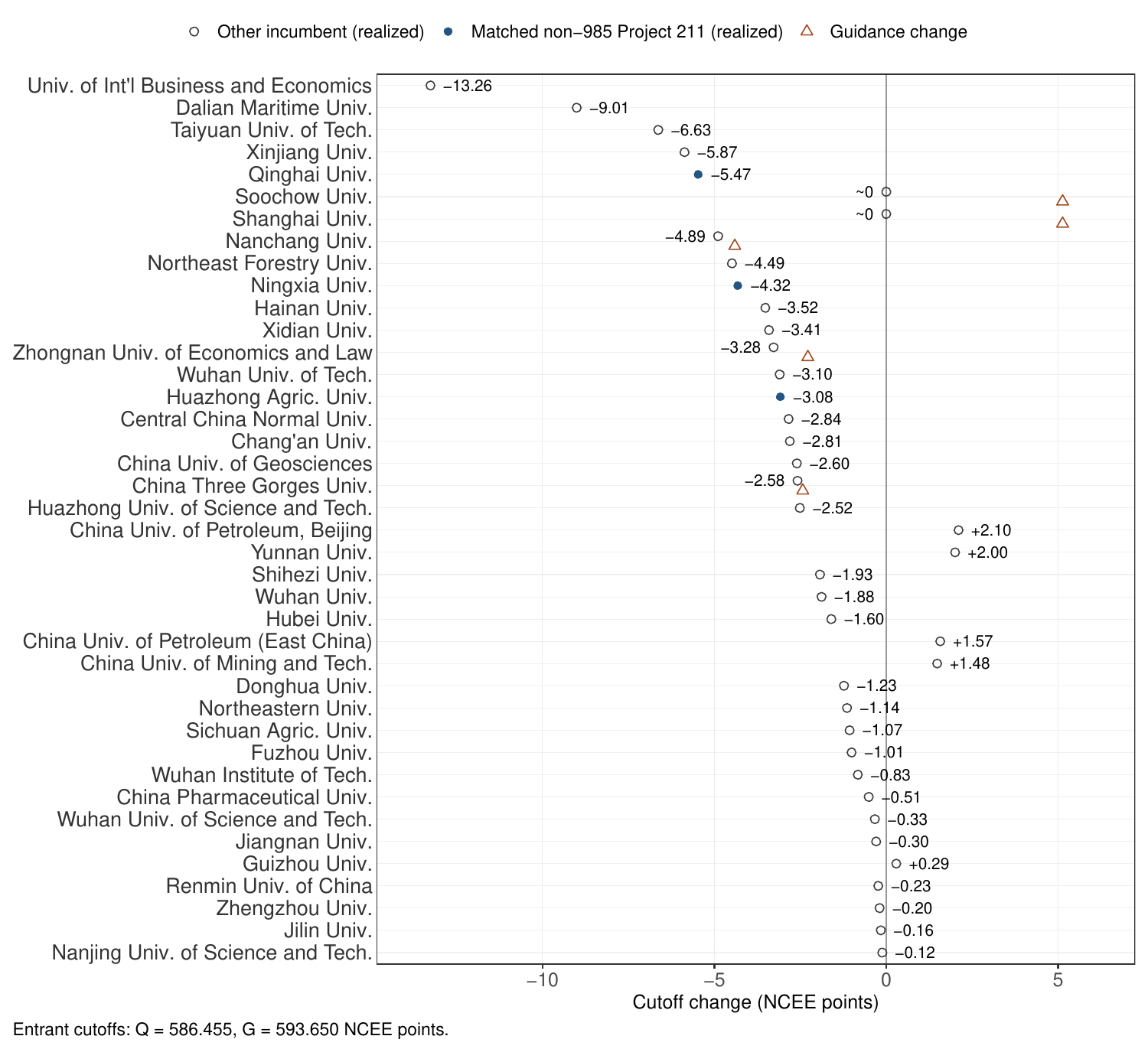}
    \caption{
    Incumbent cutoff changes after local Project 211 entry in Hubei, Science track.
    The figure displays 40 of 113 real incumbents, including all three matched non-985 Project 211 universities.
    The entrant's cutoff levels are annotated separately.
    }
    \label{fig:local_211_entry_hubei_cutoffs}
\end{figure}

\begin{figure}[p]
    \centering
    \includegraphics[width=\linewidth]{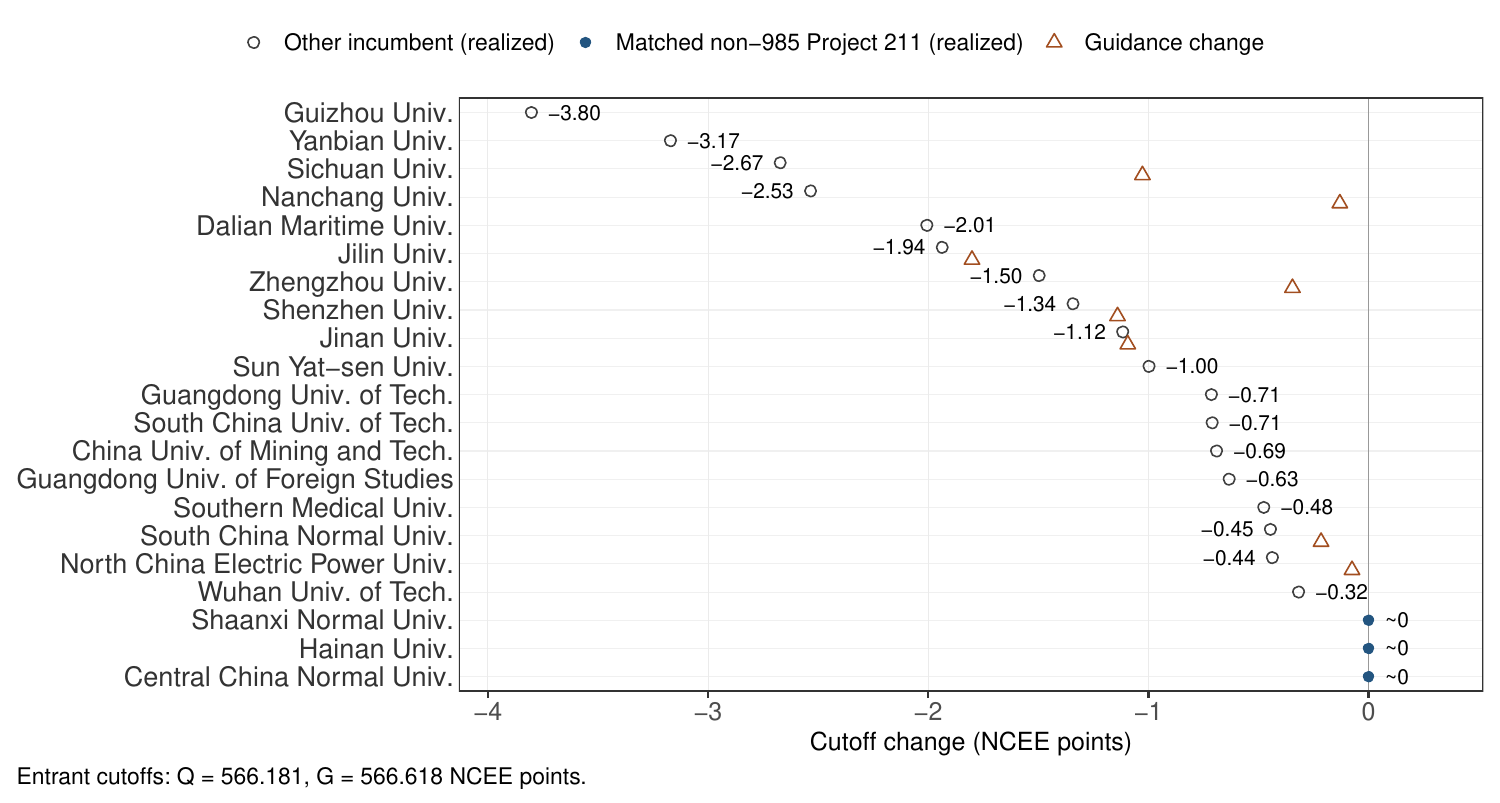}
    \caption{
    Incumbent cutoff changes after local Project 211 entry in Guangdong, Science track.
    The figure displays 21 of 113 real incumbents, including the three matched non-985 Project 211 universities with near-zero realized cutoff changes.
    The entrant's cutoff levels are annotated separately.
    }
    \label{fig:local_211_entry_guangdong_cutoffs}
\end{figure}

Figures \ref{fig:local_211_entry_beijing_cutoffs}, \ref{fig:local_211_entry_hebei_cutoffs}, \ref{fig:local_211_entry_henan_cutoffs}, \ref{fig:local_211_entry_hubei_cutoffs}, and \ref{fig:local_211_entry_guangdong_cutoffs} report changes in guidance and realized admission cutoffs following the entry of a 500-seat local Project 211 university. 

Each market contains 113 real incumbent universities, including 109 Project 211 universities and four selected local non-211 universities. 
The figures distinguish the three matched non-985 Project 211 incumbents from the remaining universities. 
A university is displayed when either absolute cutoff change exceeds 0.1 NCEE points, while all three matched incumbents are retained regardless of their changes. 
The entrant's cutoff levels are reported separately because it has no baseline counterpart. 

Realized cutoff changes are represented by filled circles for matched incumbents and open circles for other universities. 
Open triangles identify guidance cutoff changes when their absolute values and their differences from realized cutoff changes both exceed 0.01 points. 
All display thresholds are applied to unrounded values. 
The complete university set is retained when calculating the marketwide statistics reported in Section \ref{subsec:entry_cutoff_changes}. 

The figures show 26 incumbents in Beijing, 21 in Hebei, 24 in Henan, 40 in Hubei, and 21 in Guangdong. 
Changes are particularly heterogeneous in Hubei, whereas the three matched incumbents in Guangdong experience almost no change in realized cutoffs. 
These differences illustrate how the entry of a similarly selective institution can alter the distribution of admission opportunities across existing universities without necessarily producing large marketwide average cutoff changes. 

\clearpage

Table \ref{tab:local_211_entry_band_shares} examines the distribution of welfare changes within the shaded ability intervals in Figure \ref{fig:local_211_entry_cv_ability_science}. 

For each province, the three matched incumbents are pooled using their baseline CP enrollment weights. 
The 10th and 90th percentiles (P10–P90) refer to the latent-ability distribution of these baseline enrollees, rather than that of the full NCEE population. 
Because ability takes discrete values, both percentile endpoints are included and the resulting intervals may contain more than 80\% of baseline comparator enrollment. 

We separately calculate the share of the complete simulated NCEE population within each interval by aggregating the joint distribution of ability, household income, and preference types. 
Population coverage therefore depends on the location of the interval within the ability distribution, not simply on its width. 
The welfare share is the population-weighted sum of CV within the interval divided by the province's net total CV. 
It is distinct from the share of students receiving positive welfare gains. 

\begin{center}
\begin{minipage}{\textwidth}
\centering
\small
\captionsetup{hypcap=false}
\captionof{table}{Population and welfare shares within the baseline peer-enrollment ability bands}
\label{tab:local_211_entry_band_shares}
\setlength{\tabcolsep}{5pt}
\begin{tabular}{lrrrrr}
\toprule
Province & \shortstack{Baseline peer\\enrollment} & \shortstack{P10 to P90\\ability interval} & \shortstack{Peer enrollment\\in band (\%)} & \shortstack{Full population\\in band (\%)} & \shortstack{Net total CV\\in band (\%)} \\
\midrule
Beijing   & 1,317 & $[99, 124]$  & 82.47 & 79.13 & 77.37 \\
Hebei     & 470   & $[101, 129]$ & 84.82 & 71.90 & 58.63 \\
Henan     & 620   & $[98, 134]$  & 90.28 & 98.17 & 95.30 \\
Hubei     & 1,069 & $[100, 132]$ & 83.30 & 80.67 & 91.50 \\
Guangdong & 251   & $[129, 139]$ & 89.36 & 4.77  & 33.71 \\
\bottomrule
\end{tabular}
\par\smallskip
\parbox{0.96\textwidth}{\small
\textit{Notes.}
Baseline peer enrollment pools the three matched non-985 Project 211 universities under the baseline CP allocation. 
P10 and P90 are population-weighted quantiles of their pooled enrollees' latent ability.
Both interval endpoints are included. 
Full population shares use the complete simulated NCEE population, aggregated over household income and preference types. 
Net CV shares divide the population-weighted sum of CV within each interval by the corresponding province's net total CV. 
}
\end{minipage}
\end{center}

\section{Data processing, sample construction, and imputation}
\label{ap:sec:data_processing}

We harmonize province, university, and track identifiers across the empirical sources. 
Comprehensive reform records enter the relevant track only when applicable. 
Province-track markets are retained when the required income, HSEE, score-distribution, and provincial-cutoff inputs are available. 
Missing university-level cutoffs are imputed using local polynomial specifications, followed by generalized linear and median fallbacks where necessary. 
Missing university-quality scores are completed through smoothing and interpolation, and student-quality measures are imputed from the completed inputs. 

\subsection{Influential local non-Project 211 universities}
\label{ap:subsec:local_influential}

The separately retained local non-Project 211 universities follow the province-specific checklist in Table \ref{tab:local_influential_final_list}. 
Each market includes four designated local institutions in both tracks, with overrides to the 2017 ranking-based selection. 
These institutions are excluded from the synthetic first-tier reference pool to avoid double counting. 
Missing local-university quality measures use the corresponding reference-pool mean rather than the minimum defining the synthetic alternative. 

\begin{table}[!t]
\normalsize
\centering
\caption{Active influential local non-Project 211 universities}
\label{tab:local_influential_final_list}
\begin{tabularx}{\textwidth}{lrXrr}
\toprule
Province & Priority & University & 2017 rank & Quality score \\
\midrule
Beijing & 1 & Capital Medical University & 42 & 47 \\
Beijing & 2 & Peking Union Medical College & 52 & 46 \\
Beijing & 3 & Capital University of Economics \& Business & 92 & 42 \\
Beijing & 4 & Capital Normal University & 105 & 40 \\
\midrule
Hebei & 1 & Yanshan University & 109 & 40 \\
Hebei & 2 & Hebei Medical University & 133 & 38 \\
Hebei & 3 & Hebei University & 137 & 38 \\
Hebei & 4 & Shijiazhuang Tiedao University & 149 & 37 \\
\midrule
Henan & 1 & Henan University & 172 & 35 \\
Henan & 2 & Henan Normal University & 210 & 34 \\
Henan & 3 & Xinxiang Medical University & 214 & 33 \\
Henan & 4 & Xinyang Normal University & 223 & 33 \\
\midrule
Hubei & 1 & Hubei University & 125 & 39 \\
Hubei & 2 & Wuhan University of Science and Technology & 148 & 37 \\
Hubei & 3 & China Three Gorges University & 157 & 36 \\
Hubei & 4 & Wuhan Institute of Technology & 172 & 35 \\
\midrule
Guangdong & 1 & Shenzhen University & 89 & 42 \\
Guangdong & 2 & Guangdong University of Technology & 132 & 38 \\
Guangdong & 3 & Guangdong University of Foreign Studies & 82 & 43 \\
Guangdong & 4 & Southern Medical University & 66 & 44 \\
\bottomrule
\end{tabularx}
\vspace{1mm}

\parbox{0.94\textwidth}{\small \textit{Notes.} The fixed checklist order incorporates local-market overrides and consequently differs from national ranking order. The same four institutions enter the Science track and the Liberal and Art track for each province.}
\end{table}

The synthetic first-tier reference pool consists of 2017 Double First-Class institutions outside Project 211, excluding the full influential-local checklist. 
If this pool contains no finite quality score, the reference set expands to other non-Project 211 institutions with the same exclusion. 
The synthetic alternative uses the resulting reference-pool quality score. 

\subsection{Score-eligible portfolio implementation}
\label{ap:subsec:score_eligible_portfolio}

Under Assumptions \ref{ass:score_eligible} and \ref{ass:truncation}, the synthetic first-tier alternative enters $\mathscr{E} (\mathbf{q})$ when $G^*$ meets the institutional first-tier cutoff and competes for inclusion in $\Pi$. 
It is not automatically included. 
The resulting $\Pi$ enters sequential CP, with $\ell_n(\mathbf{q})$ counting only proposals that reach university $n$. 

\section{Proof of Proposition \ref{prop:equilibrium} and its Corollaries}
\label{ap:proof}

\subsection{Proof of Proposition \ref{prop:equilibrium}}
\label{ap:guidance_exact_proof}

\begin{proof}
We establish existence by construction. 
Process student types in descending $G^*$, using the fixed priority order for identical scores. 
At each score level, students construct $\Pi$ from universities satisfying their admissible lower bounds and having remaining capacity after higher-scoring students have been processed. 
Sequential CP then determines their assignments. 

After admission, set $q_n^*=g_n(\mathbf q^*)$ for each university with $e_n(\mathbf q^*) = k_n$, and set $q_n^*$ at its admissible lower bound when $e_n(\mathbf{q}^*) < k_n$. 

Under these cutoffs, $\mathscr{E} (\mathbf{q}^*)$ reproduces the eligible sets used in the construction. 
Universities reaching capacity remain eligible through the score group in which they fill, while underfilled universities remain eligible whenever their lower bounds are satisfied. 
By Assumptions \ref{ass:score_eligible} and \ref{ass:truncation}, students construct the same $\Pi$, and sequential CP reproduces $\mu(\cdot \mid \mathbf{q}^*)$ and $\ell_n(\mathbf{q}^*)$. 
The constructed vector therefore satisfies $\mathbf q^* = \mathcal{T}(\mathbf q^*)$. 

For uniqueness, the stated equilibrium conditions require $q_n^* = g_n(\mathbf{q}^*)$ when $e_n(\mathbf{q}^*) = k_n$, and the admissible lower bound otherwise. 
Under these conditions, the highest-$G^*$ students face the same $\mathscr{E}(\mathbf q^*)$ and construct the same $\Pi$ at every equilibrium. 
Their CP assignments and the remaining capacities are therefore uniquely determined.

Proceeding by induction over descending $G^*$ determines the subsequent portfolios, assignments, and remaining capacities. 
Thus, $\mu(\cdot \mid \mathbf q^*)$, $\ell_n(\mathbf{q}^*)$, $e_n(\mathbf{q}^*)$, and $g_n(\mathbf{q}^*)$ are unique. 
The stated equilibrium conditions then determine $\mathbf q^*$. 
\end{proof}

\begin{proof}[Proof of the Corollaries]
At $\mathbf{q}^*$, an underfilled university has $q_n^*$ at its admissible lower bound, while $e_n(\mathbf{q}^*) = k_n$ implies $q_n^* = g_n(\mathbf{q}^*)$. 

Uniqueness of $\mu(\cdot \mid \mathbf{q}^*)$ determines $e_n(\mathbf{q}^*)$, the admitted $(A, Y, S)$-composition, and the corresponding enrollment-welfare measures. 
\end{proof}

\end{document}